\documentclass[11pt,english]{article}

\newcommand{\pd}{\partial}

\usepackage{amsthm}
\usepackage{xcolor}
\usepackage{pgfplots}
\usepackage{authblk}
\pgfplotsset{compat=1.18}
\usepgfplotslibrary{fillbetween}

\makeatletter
\newcommand*{\rom}[1]{\expandafter\@slowromancap\romannumeral #1@}
\makeatother
\newcommand{\ket}[1]{\bigl| #1 \bigr\rangle}
\newcommand{\bra}[1]{\bigl\langle #1 \bigr|}

\usepackage[latin9]{inputenc}
\usepackage{geometry}
\usepackage{verbatim}
\usepackage{prettyref}
\usepackage[numbers,sort&compress]{natbib}
\usepackage{amsmath}
\usepackage{amssymb}
\usepackage{tikz-cd}
\tikzset{commutative diagrams/row sep/huge=4cm}
\tikzset{commutative diagrams/column sep/huge=4cm}
\tikzcdset{scale cd/.style={every label/.append style={scale=#1},
    cells={nodes={scale=#1}}}}
\usetikzlibrary{arrows.meta,calc,positioning,decorations.markings}
\usepackage{lmodern}
\usepackage{tcolorbox}
\usepackage{cases}
\usepackage{bbold}
\usepackage{bm}
\usepackage{ytableau}
\usepackage{youngtab}
\usepackage{mathtools}
\usepackage{graphicx}
\usepackage[nottoc]{tocbibind}
\usepackage{mathrsfs}
\usepackage{caption}
\usepackage{subcaption}
\usepackage{cancel}
\usepackage{float}
\usepackage{tikz}
\tikzset{
    Witten diagram/.style={
        execute at begin picture={
            \draw[blue, line width=1.5pt] circle[radius=\pgfkeysvalueof{/tikz/Witten/radius}];
            \path node (X){\phantom{X}};
        },
        baseline={(X.base)}
    },
    vertex/.style={circle,fill,inner sep=1.5pt,node contents={}},
    Witten/.cd,
    radius/.initial=3cm
}
\usetikzlibrary{patterns}
\usepackage{lipsum}
\usepackage{framed}
\usepackage{adjustbox}
\usepackage{mathtools}
\usepackage{braket}

\usepackage{slashed}
\usepackage{esvect}
\usepackage{dsfont}

\usepackage{color}
\definecolor{darkgreen}{rgb}{0,0.5,0}
\definecolor{darkblue}{rgb}{0,0,0.6}
\definecolor{purple}{rgb}{0.4,.2,0.7}
\usepackage[colorlinks=true,citecolor=darkgreen,linkcolor=purple,urlcolor=purple]{hyperref}

\usepackage{amsmath}
\usepackage{esint} 
\usepackage{upgreek}

\numberwithin{equation}{section}

\def\tr{\,{\rm tr}\,}
\newcommand{\prd}[2]{\left\langle #1 | #2 \right\rangle}

\DeclareMathOperator{\arccoth}{arccoth}

\DeclareFontShape{OT1}{cmr}{mx}{n}{<->cmr10}{}

\begin{document}
\title{'t Hooft meets tHeta: Solving QCD$_2$ in an electric field}
\author[$\alpha$]{Aleksandr Artemev}
\author[$\theta$]{Andrei Katsevich}
\author[$\theta$]{Pavel Meshcheriakov}
\affil[$\alpha$]{Institute for Theoretical Physics, University of Amsterdam, Science Park 904, \mbox{1098 XH Amsterdam}, The Netherlands}
\affil[$\theta$]{Joseph Henry Laboratories and Leinweber Forum for Theoretical Physics, \mbox{Princeton University}, Princeton, NJ 08544, USA}

\date{\today}
\maketitle

\begin{abstract}
We study large-$N$ two-dimensional QCD ('t Hooft model) in the presence of an additional non-dynamical constant electric field. We find that, just as in the ordinary 't Hooft model, it is solvable in the sense of Fateev, Lukyanov, and Zamolodchikov (FLZ) integrability \cite{Fateev:2009jf}: exact formulas exist relating spectral data to the solutions of an associated TQ-type difference equation. The solutions can be constructed systematically, allowing for precise computations of the excitation spectrum. Several interesting physical effects in this model can be described quantitatively, including the deconfinement transition at a critical field with the emergence of half-asymptotic particles, as well as the instability of the translation-invariant vacuum and the associated critical behavior. The method and obtained results might also have applications in other two-dimensional gauge theories, including the massive Schwinger model with $\vartheta$-term and adjoint QCD$_2$. 
\end{abstract}

\newpage

\tableofcontents{}
\newpage
\section{Introduction and summary}
Strongly coupled non-supersymmetric $SU(N)$ gauge theories, such as Yang-Mills (YM) or Quantum Chromodynamics (QCD), are still poorly understood. It is expected that at low energies, quark and gluon degrees of freedom, in terms of which the Quantum Field Theory (QFT) is formulated, reorganize themselves into composite hadronic particles --- mesons and baryons, which make up the matter surrounding us in the real world. This constitutes the phenomenon of confinement. A qualitative understanding of how that happens can be obtained by considering the $N \to \infty$ ``planar'' limit of these theories \cite{tHooft:1973alw, Witten:1979kh}. However, in the physical case of four spacetime dimensions, this limit is still not enough to completely solve the theory. 

This is in contrast to the case of two dimensions, where the planar limit was first considered by 't Hooft \cite{tHooft:1974pnl}. He found that in the leading approximation for $N \to \infty$, the theory contains an infinite number of stable, non-interacting particles, which are the bound states of quark and antiquark (``mesons''). Moreover, the masses of these particles are determined from a single integral equation:
\begin{equation}\label{tHooft-eq}
    2\pi^2\lambda\,\phi(x)=\left(\frac{\alpha_1}{x}+\frac{\alpha_2}{1-x}\right) \phi(x)-\fint\limits_0^1dy\,\frac{\phi(y)}{(x-y)^2}\ .
\end{equation}
This is an eigenproblem: the equation has normalizable solutions only for a discrete set of $\lambda$, proportional to the mass squared of the mesons. Parameters $\alpha_i$ are determined by the masses of the quark constituents of the bound state\footnote{\label{foot1}'t Hooft model can be solved with arbitrary finite number of fermion species (flavors) $N_f$, which can have different masses. Meson bound states can be constructed from an arbitrary quark-antiquark combination.}.

The 't Hooft equation is amenable to precise numerical studies but is not straightforwardly solvable --- eigenvalues and eigenfunctions are not known in closed form. However, it has certain non-obvious integrable properties, which were first noticed in the paper of Fateev, Lukyanov, and Zamolodchikov (FLZ) \cite{Fateev:2009jf} for special values of parameters $\alpha_1 = \alpha_2 = 0$. In the following, we will refer to it as ``FLZ integrability''. The FLZ framework consists of two steps. First, the equation is reduced to a second-order difference equation resembling Baxter's TQ equation from the theory of integrable systems \cite{Baxter:1972hz}; one needs to construct the Baxter $Q$-functions --- the solution to this equation that has good analytic properties, which can be done systematically. Then, special exact relations between the solutions of this equation and ``spectral determinants'' (functions that encode the spectrum with their zeroes) can be exploited to get information about the eigenvalues. These relations had conjectural status for a while, being based on convincing numerical evidence, but were not fully proven. In subsequent works, it was found that FLZ integrability survives in different contexts relevant for other two-dimensional models with similar physics, where modifications of the 't Hooft equation appear. This includes the 't Hooft model with arbitrary quark masses \cite{Litvinov:2024riz,Artemev:2025cev}, as well as Ising field theory \cite{Litvinov:2025geb} in the two-particle approximation and large-$N$ QCD$_2$ with scalar quarks \cite{Meshcheriakov:2025lsx}. More recently, these relations were proven for more general spectral problems by two groups \cite{Litvinov:2026axc, Boldis:2026eiv} independently.

The physics of two-dimensional models becomes richer if we consider them in nontrivial backgrounds, where they can exhibit novel and interesting phenomena. One option is to introduce nonzero temperature or chemical potential (see e.g. \cite{Fischler:1978ms, McLerran:1985uh}). Another possibility is to introduce background fields. In two dimensions, this can be realized in theories where the gauge group has an Abelian factor by introducing the standard topological $\vartheta$-term. Its physical interpretation is particularly simple in two dimensions, where it amounts to introducing a constant background electric field. The $2\pi$-periodicity of the vacuum angle follows from the quantization of electric flux and the corresponding rearrangement of flux sectors under $\vartheta\to\vartheta+2\pi$. Of particular interest in this context is the massive Schwinger model --- a theory of massive fermions interacting with an Abelian gauge field (QED$_2$), see e.g. \cite{Coleman:1975pw,Coleman:1976uz,Cuomo:2026kmy}. For certain choices of matter content, ``non-Abelian $\vartheta$-vacua'' also exist \cite{Witten:1978ka}. For instance, in $SU(N)$ gauge theory with adjoint matter, the vacuum angle is discrete and labels $N$ distinct electric flux sectors (``universes'') \cite{Komargodski:2020mxz}.

We consider a two-dimensional $SU(N)$ gauge theory with massive fundamental quarks carrying an additional $U(1)$ charge $e$ in a uniform external Abelian electric field $\mathcal E$. The model combines the non-Abelian confinement of the 't Hooft model \cite{tHooft:1974pnl} with the dependence on an electric background familiar from the massive Schwinger model \cite{Coleman:1976uz}. The background field exerts opposite forces on the quark and antiquark, allowing us to study how it competes with color confinement and changes the meson spectrum. The vacuum structure of a related massive $U(N)$ theory with an Abelian topological term has been studied using bosonization in \cite{Lawrence:2012ua}. We treat the Abelian field as nondynamical and work in the planar limit \cite{tHooft:1973alw}, keeping the electric force $e\mathcal E$ fixed. The resulting background is characterized by a continuous, nonperiodic parameter $\theta$, proportional to the external field\footnote{We distinguish it from the periodic parameter, which we always denote as $\vartheta$, but use similar notation to emphasize similarities to theories with genuine theta-angle.}. Remarkably, the effect of the external electric field amounts to adding a single term $i\theta\phi'(x)$ to the right-hand side of the 't Hooft equation \eqref{tHooft-eq}. The resulting bound-state equation \eqref{tHooft-with-tHeta} is exact in the planar limit and nonperturbative in the field strength.
A closely related equation was previously obtained in the two-particle approximation to the massive Schwinger model \cite{Burkardt:1997bw}.

An electric background affects both the quark--antiquark interaction and the vacuum in which mesons propagate. The connection between the vacuum and the spectrum is particularly direct at small quark mass, where the Gell-Mann--Oakes--Renner (GMOR) relation \cite{Gell-Mann:1968hlm} relates the scalar condensate to the mass squared of the lightest meson. Exact zero-field results for the condensate are known in the chiral limit \cite{Zhitnitsky:1985um} and at finite quark mass \cite{Burkardt:1995eb}. Following these observables as the background varies can reveal how changes in the vacuum are reflected in the spectrum and whether a light meson signals the approach to a loss of local stability. The bosonized low-energy description of QCD$_2$ \cite{Frishman:1992mr} provides a complementary interpretation in terms of fluctuations about an effective potential.

The competition between the electric force and color confinement also raises the question of how a discrete meson spectrum gives way to scattering. The disappearance of long-range binding need not close the mass gap, and it is interesting to understand how the bound-state levels approach a continuum and what information they retain about the interactions of the liberated constituents. In adjoint QCD$_2$, screening of fundamental probes by massless adjoint fermions was argued for through an analysis of Wilson loops, current algebra, and fermion zero modes \cite{Gross:1995bp}. The role of zero modes and anomalies was later reconsidered in \cite{Cherman:2019hbq}, while deconfinement for arbitrary $N$ was established using non-invertible symmetries \cite{Komargodski:2020mxz}. Numerical studies of planar adjoint QCD$_2$ provided evidence that a continuum develops above a finite two-particle threshold as the adjoint fermion becomes massless \cite{Gross:1997mx}. This picture was further investigated at finite $N$ \cite{Antonuccio:1998uz} and through the identification of single-particle and multiparticle states \cite{Trittmann:2000uj,Trittmann:2001dk}. More recently, the emergence of a continuum was also demonstrated numerically for mesons containing massive fundamental quarks coupled to massless adjoint fermions \cite{Dempsey:2021xpf}. A related phenomenon is the half-asymptotic behavior of charges in the weak-coupling regime of the massive Schwinger model at $\vartheta=\pi$ \cite{Coleman:1976uz}. Particles can separate arbitrarily far, but their asymptotic spatial ordering is preserved. The dependence of the low-energy spectrum on the background electric field has also been investigated numerically using matrix product states \cite{Buyens2017,Dempsey:2025wia}. In particular, the accumulation of bound states as $\vartheta\to\pi$ and the emergence of a two-soliton continuum at $\vartheta=\pi$ were observed in \cite{Dempsey:2025wia}. Related reflection dynamics also occurs for excitations of a confining flux tube in massive adjoint QCD$_2$ \cite{Dubovsky:2018dlk}. An analytically tractable model would allow us to follow the change from binding to scattering quantitatively.

Spectral determinants and their associated spectral sums provide nonperturbative information about such changes without requiring closed-form expressions for individual energy levels. Inverse-power sums are particularly sensitive to the low-lying spectrum: they can become singular when a state approaches zero mass, but also when an increasing number of levels accumulates in a finite mass interval. Their parameter dependence can therefore reveal different mechanisms behind a singular spectral limit. Exact spectral relations of this kind have been studied for anharmonic oscillators \cite{Voros:1983TheRO,Dorey:1998pt}, while explicit spectral traces are also available for quantum operators associated with topological strings \cite{Kashaev:2015kha}. In supersymmetric field theories, related zeta functions and determinants encode spectral information complementary to supersymmetric indices \cite{Nakayama:2025hzr}. For the present problem, a further question is whether the FLZ description remains applicable when the electric background breaks the parity symmetry that separates the undeformed spectrum into even and odd levels.

We summarize the key findings of our work and the organization of the paper below:
\begin{enumerate}
    \item \textit{FLZ integrability and exact spectral data.} In Section \ref{sec:setup}, we define our model and derive its exact planar bound-state equation \eqref{tHooft-with-tHeta}, which generalizes the 't Hooft equation to a nonzero external electric field. In Section \ref{sec:FLZintegrability}, we show that the planar theory remains integrable in the FLZ sense despite the loss of parity symmetry. We derive the Baxter TQ equation \eqref{FLZ-TQ} and establish the exact identity \eqref{FLZ-logD-logQ}, relating the total spectral determinant to the Baxter $Q$-functions and allowing spectral sums \eqref{spectral-sums-answer} and the smooth large-excitation expansion \eqref{FLZ-WKB-eigenvalues} to be calculated systematically. The underlying small- and large-$\lambda$ expansions of the $Q$-functions are constructed in Appendix \ref{app:Baxter-Q}, and the determinant identity is proved in Appendix \ref{app:logD-logQ-proof}.
    \item \textit{Quark condensates.} In Section \ref{sec:quark-condensate}, we derive the exact planar expression for the scalar condensate \eqref{condensate-scalar} in the electric background by expressing its spectral representation through the Baxter $Q$-function. The pseudoscalar condensate \eqref{condensate-pseudoscalar} is fixed by the axial anomaly.
    \item \textit{Critical field and the GMOR relation.} In Section \ref{sec:critical-curve} we determine the boundary of local vacuum stability for $-1<\alpha<0$, described by the critical curve \eqref{critical-curve}, and obtain the exact wavefunction of the meson that becomes massless at this boundary. In Section \ref{sec:crit-behavior-expl}, we use the exact spectral sums to derive the systematic near-critical expansion \eqref{pion-expansion} of the lightest meson mass squared. At leading order in the quark mass, we recover the pion mass and both condensates from the bosonized effective theory and show that the GMOR-like relation remains valid about the vacuum shifted by the electric field. In this description, the vacuum is metastable against baryon-antibaryon pair production. The pion becomes massless when a local minimum of the tilted sine-Gordon potential merges with the neighboring maximum, suggesting an interpretation of the critical curve as a spinodal line.
    \item \textit{Deconfinement and scattering.} In Section \ref{sec:deconfinement}, we study the transition at $\theta=\pi$, where the constituents become half-asymptotic. For fixed $\alpha>0$, we derive the quantization condition \eqref{quant-delta} and determine the leading density of the emerging gapped continuum. In \eqref{phase-from-determinant}, we relate the reflection phase to the finite part of the spectral determinant, obtain its high-energy behavior \eqref{high-energy-phase}, and derive integral constraints on its energy dependence from the finite parts of the spectral sums. At $\alpha=0$, where the continuum threshold reaches zero, we determine the asymptotic behavior of the low-lying meson masses and the leading divergences of the spectral sums as $\theta\to\pi^-$.
    \item \textit{Non-perturbative corrections to FLZ.} In Section \ref{sec:WKB-spectrum}, we give an independent WKB derivation of the leading terms in the smooth expansion of the meson spectrum at large excitation number $n$ and obtain the oscillatory correction of order $n^{-2}$, which is not captured by the available FLZ relations. While FLZ distinguishes two Regge trajectories in the ordinary 't Hooft model, at nonzero $\theta$ the spectrum forms a single trajectory with a field-dependent oscillatory modulation \eqref{FLZ-WKB-full-spectrum}, whose phase \eqref{FLZ-WKB-phase} we determine explicitly. Remarkably, for moderate quark masses and background fields, the resulting asymptotic formula achieves subpercent accuracy already for the first excited state.
    \item \textit{Dynamical Abelian field and adjoint QCD$_2$.} We also consider two related settings in which the modified two-parton bound-state equation is only approximate. In Appendix \ref{app:dynamicalU1}, we derive the additional projector interaction generated by a dynamical Abelian field and calculate the leading weak-field correction to the background force from  intermediate mesons with small lightcone momenta. In Appendix \ref{app:adjoint}, we obtain an approximate two-parton equation for excitations of a fundamental flux tube in adjoint QCD$_2$ and identify the parton-number-changing interactions that must be retained in the full problem.
\end{enumerate}
Finally, in Section \ref{sec:discussion}, we discuss parallels with higher-dimensional gauge theories and outline directions for future research. The extra Appendix \ref{app:notation} provides a catalog of special functions and their definitions used throughout the main text for ease of reference.
\section{'t Hooft model with background electric field}\label{sec:setup}
\subsection{Setup}
Let us first introduce our model. We study the two-dimensional $SU(N)$ gauge theory with a fundamental fermion of mass $m$ in a uniform, prescribed Abelian electric field. The Lagrangian density reads
\begin{equation}
    \mathcal{L}_{\rm el}=-\frac{1}{2}\tr F_{\mu\nu}^2+\bar\psi(i\cancel{D}-m)\psi\ ,\qquad D_\mu=\partial_\mu-ig_{\rm YM}A_\mu-iea_\mu\ .
\end{equation}
Here $A_\mu=A_\mu^at_a$, with $\tr t^at^b=\frac{\delta^{ab}}{2}$, and $a_\mu$ is a fixed potential with $f_{01}=\partial_0a_1-\partial_1a_0=\mathcal{E}$. We use a single flavor in the formulas below but the equation that we derive is easily generalized to arbitrary finite $N_f$, see footnote \ref{foot1}. In the planar 't Hooft limit we take $N\to\infty$ while keeping
\begin{equation}
    g^2 \equiv \frac{g_{\mathrm{YM}}^2 N}{2}\ , \qquad  \theta \equiv \frac{2\pi e \mathcal{E}}{g^2}
\end{equation}
fixed. The parameter $\theta$ labels the strength and orientation of the prescribed field.

We have a diagonal metric $\eta_{\mu\nu}=\mathrm{diag}(1,-1)$ and Levi-Civita tensor $\epsilon^{01}=1$. Our choice of basis is $\gamma^0=\sigma_2$, $\gamma^1=i\sigma_1$, so that $\gamma^5=\gamma^0\gamma^1=\sigma_3$. At fixed $a_\mu$, the rotation $\psi\to i\gamma^5\psi$ reverses the sign of $m$. Its anomalous Jacobian is an overall phase that depends on the prescribed source. The meson spectrum, therefore, depends on the mass through $m^2$.

In these conventions spatial parity ($P$), charge conjugation ($C$) and time reversal ($T$) act on the fields as
\begin{equation}\label{discrete-transformations}
    \begin{aligned}
        &(A_\mu,a_\mu,\psi)(t,z)\xrightarrow{\ C\ }(-A_\mu^{\mathrm T},-a_\mu,\psi^*)(t,z)\ ,\\
        &(A_\mu,a_\mu,\psi)(t,z)\xrightarrow{\ P\ }(\eta_{\mu\mu}A_\mu,\eta_{\mu\mu}a_\mu,\gamma^0\psi)(t,-z)\ ,\\
        &(A_\mu,a_\mu,\psi)(t,z)\xrightarrow{\ T\ }(\eta_{\mu\mu}A_\mu^{\mathrm T},\eta_{\mu\mu}a_\mu,\sigma_1\psi)(-t,z)\ .
    \end{aligned}
\end{equation}
There is no sum over $\mu$. The transpose acts on color indices, and $T$ is antiunitary. For real $m$, the kinetic and mass terms are covariant under these transformations. The electric field is odd under $P$ and $C$, and even under $T$. Thus $P$ and $C$ each send $\theta$ to $-\theta$, while $T$, $CP$ and $CPT$ preserve each fixed background. Unlike the vacuum angle of the Schwinger model, the dimensionless external-field parameter $\theta$ is nonperiodic. In particular, the backgrounds at $\theta=\pi$ and $\theta=-\pi$ are distinct and are exchanged by either $P$ or $C$. 
\paragraph{Dynamical $U(1)$ extension.} The compact $SU(N)\times U(1)$ theory is obtained by integrating over $a_\mu$ and adding its Maxwell and topological terms,
\begin{equation}
    \mathcal{L}_{\rm dyn}=\mathcal{L}_{\rm el}- \frac{1}{4} f_{\mu\nu}^2 - \frac{\mathcal{E}}{2} \epsilon_{\mu\nu} f^{\mu\nu}\ . 
\end{equation}
Its planar limit holds $\gamma=e^2N/g^2$ fixed along with $g^2$ and the bare coefficient $\theta = 2\pi e\mathcal{E}/g^2$. For the compact theory the microscopic angle is $\vartheta = 2\pi\mathcal{E}/e$, so $\theta = \gamma\vartheta/N$. The discrete axial rotation shifts $\vartheta$ by $N\pi$ modulo $2\pi$ and relates $(m,\theta)$ to $(-m,\theta+\pi\gamma)$ with the inherited periodic identification. Summing over flux sectors makes $C$ and $P$ separate symmetries at $\vartheta=0,\pi$ modulo $2\pi$.

Vacuum stability in a related dynamical $U(N)$ theory with an Abelian $\vartheta$-term was studied in \cite{Lawrence:2012ua}. We discuss the effects of a dynamical Abelian field on the meson equation in Appendix \ref{app:dynamicalU1}.
\paragraph{Lightcone Hamiltonian.}
We now derive a 't Hooft-type bound-state equation for mesons in a background electric field by projecting the lightcone Hamiltonian onto color-singlet quark--antiquark states. We retain the Abelian Coulomb interaction to identify its contribution at nonzero $\gamma$.

The derivation follows that of the ordinary 't Hooft model, see e.g. \cite{Lenz:1991sa}. We choose the lightcone gauge $A_-^a=a_-=0$ and lightcone coordinates $x^\pm=(t\pm z)/\sqrt{2}$. We construct the Hamiltonian $P^-$ generating translations in $x^+$. Rewriting the fermions in components $\psi=(\psi_+,i\psi_-)^{T}$, we find that only $\psi_+$ is dynamical with respect to lightcone time; the fermion part of the Lagrangian takes the form
\begin{equation}
    \sqrt{2}\psi_+^\dagger iD_+\psi_++\sqrt{2}\psi_-^\dagger i\partial_-\psi_--m\left(\psi^\dagger_+\psi_-+\psi_-^\dagger\psi_+\right)\ .
\end{equation}
The gauge part does not contain $x^+$ derivatives at all. Both $A_+$ and $\psi_-$ can then be integrated out, or, on the level of lightcone Hamiltonian, expressed using the equations of motion. Their solutions read
\begin{equation*}
    \psi_-=-\frac{im}{\sqrt{2}}\frac{1}{\pd_-}\psi_+\ ,\qquad A_+^a=\frac{g_{\rm YM}}{\pd_-^2}(\chi^\dagger t^a\chi)\ ,\qquad a_+=\frac{e}{\pd_-^2}(\chi^\dagger\chi)+\mathcal{E}x^-\ ,
\end{equation*}
where $\chi\equiv 2^{1/4}\psi_+$. To make the variational problem well-defined, we impose boundary conditions
\begin{equation}
    F^a_{+-}\delta A^a_++(f_{+-}+\mathcal{E})\delta a_+=0\ .
\end{equation}
The external field term in $a_+$ comes from the necessity to satisfy them. All of this leads to the total lightcone Hamiltonian
\begin{equation}\label{Pminus-diag}
\begin{aligned}
    P^-&=\frac{m^2}{2}\int dx^-\chi^\dagger\frac{1}{i\partial_-}\chi-\frac{g_{\rm YM}^2}{4}\int d x^- d y^-(\chi^\dagger t^a\chi)(x)|x^--y^-|(\chi^\dagger t^a\chi)(y)-\\
    &-e\mathcal{E}\int d x^-\,x^-(\chi^\dagger\chi)-\frac{e^2}{4} \int d x^- d y^-(\chi^\dagger\chi)(x)|x^--y^-|(\chi^\dagger\chi)(y)\ ,
\end{aligned}
\end{equation}
where $\chi$ is canonically normalized, with an equal-time anticommutator $\{\chi_i(x^-),\chi^\dagger_j(y^-)\}=\delta_{ij}\delta(x^--y^-)$. Fermion density $\chi^\dagger \chi$ can be put normal-ordered.
\paragraph{Action on meson states. } We can now decompose $\chi$ in modes
\begin{equation}
    \chi_i=\int\limits_0^\infty\frac{ d k}{\sqrt{2\pi}}\left(b_{i}(k) e^{-ikx^-}+d^\dagger_{i}(k)e^{ikx^-}\right)\ ,
\end{equation}
rewrite the lightcone Hamiltonian in these terms and try to diagonalize it in the subspace of quark-antiquark (1-meson) states of fixed momentum $P^+$, which are parametrized by the wavefunction $\phi(x)$
\begin{equation} \label{mesonic-state}
    \ket{\phi,P^+}=(NP^+)^{-1/2}\int\limits_0^{P^+} d k\,\phi(k/P^+) b_i^\dagger(k)d_i^\dagger(P^+-k)\ket{0}\ .
\end{equation}
The free Hamiltonian and the non-Abelian interaction terms act on meson states in the same way as for ordinary 't Hooft model; the terms that produce states with higher particle number are suppressed in $1/N$, so in the planar limit they do not take us away from the meson sector. Contributions from the Abelian component need to be analyzed separately.

First of all, the fermion density in Fourier space reads
\begin{equation}\label{j-fourier}
    j(q)=\int\limits_{-\infty}^\infty d x^-\,e^{-iq x^-}(\chi^\dagger\chi)(x^-)\ ,\qquad j=j_{\mathrm{diag}}+j_{\mathrm{rest}}\ , 
\end{equation}
where
\begin{equation}
\begin{aligned}
    j_{\mathrm{diag}}&=\sum\limits_i\int\limits_0^\infty dk\,\left(b_i^\dagger(k+q)b_i(k)-d_i^\dagger(k+q)d_i(k)\right)\ ,\\
    j_{\mathrm{rest}}&= 
    \begin{cases}
        \sum\limits_i\int\limits_0^q d k\, b_i^{\dagger}(k)d_i^{\dagger}(q-k)\ ,\quad &q>0\ , \\
        \sum\limits_i\int\limits_0^{|q|} d k\, d_i(k)b_i(|q|-k)\ ,\quad &q<0\ .
    \end{cases}
\end{aligned}
\end{equation}
The external field contribution to \eqref{Pminus-diag}, linear in the fermion density, is just the derivative of $j(q)$ at $q=0$. We will take care of $j_{\mathrm{rest}}$ later. The diagonal term reads
\begin{equation}
\begin{aligned}
    -ie\mathcal{E}\frac{\pd}{\pd q}j_{\mathrm{diag}}(q)\Big|_{q=0}=e\mathcal{E}\int\limits_0^\infty d k\,\left(b_i^\dagger(k)(i\overset{\leftrightarrow}{\partial_k}/2)b_i(k)-d_i^\dagger(k)(i\overset{\leftrightarrow}{\partial_k}/2)d_i(k)\right)\ .
\end{aligned}
\end{equation}
This acts on the meson state by differentiating the wavefunction:
\begin{equation}
    -ie\mathcal{E}\frac{\pd}{\pd q}j_{\mathrm{diag}}(0)\ket{\phi,P^+} = (NP^+)^{-1/2}\frac{ie\mathcal E}{P^+}\int\limits_0^{P^+} d k\,\phi'(k/P^+)b_i^\dagger(k)d_i^\dagger(P^+-k)\ket{0}\ .
\end{equation}
The term bilinear in fermion density in Fourier space is written as
\begin{equation}
    -\frac{e^2}{4}\int d x^- d y^-(\chi^\dagger\chi)(x)|x^--y^-|(\chi^\dagger\chi)(y)=\frac{e^2}{2}\int\limits_{-\infty}^{\infty} \frac{dq}{2\pi}\frac{j(q)j(-q)}{q^2}\ .
\end{equation}
The contribution with two diagonal currents gives the Abelian Coulomb interaction, shifting $g^2\to g^2+e^2$. Since $e^2/g^2=\gamma/N$, this correction is suppressed in the planar limit.

For nonzero $\gamma$, the Abelian field is dynamical. We first restrict the Hamiltonian to the one-meson sector, which in general gives an approximation to the full bound-state problem. The pair-annihilation and pair-creation terms in $j_{\mathrm{rest}}$ enter this projection through the Abelian Coulomb interaction. Their contribution is enhanced by the sum over colors and survives the planar limit at fixed $\gamma$. Including this term and using $M^2=2P^+P^-$, we obtain
\begin{equation}
\begin{aligned}
    M^2\phi(x)=\left(m^2-\frac{g^2}{\pi}\right)\left(\frac{1}{x}+\frac{1}{1-x}\right)\phi(x)+2ie\mathcal E\,\phi'(x)-\frac{g^2}{\pi}\fint_0^1\limits dy\,\frac{\phi(y)}{(x-y)^2}+\frac{Ne^2}{\pi}\int_0^1\limits dy\,\phi(y)\ .
\end{aligned}
\end{equation}
Dividing by $g^2/\pi$ and introducing the FLZ notation $\lambda=\frac{M^2}{2\pi g^2}$ and $\alpha=\frac{\pi m^2}{g^2}-1$, we obtain
\begin{equation}\label{tHooft-with-tHeta-gamma}
\begin{aligned}
    2\pi^2\lambda\,\phi(x)=\alpha\left(\frac{1}{x}+\frac{1}{1-x}\right)\phi(x)+i\theta\phi'(x)-\fint_0^1\limits dy\,\frac{\phi(y)}{(x-y)^2}+\gamma\int_0^1\limits dy\,\phi(y)\ .
\end{aligned}
\end{equation}
The last term is the rank-one operator $\gamma\ket{\mathbf{1}}\bra{\mathbf{1}}$, where $\langle x|\mathbf{1}\rangle=1$, i.e. $\ket{\mathbf{1}}$ is a state with unit wavefunction. It describes annihilation and recreation of the color-singlet quark--antiquark pair through the Abelian current. For $\gamma=1$, this equation has the same form as the two-particle bound-state equation obtained in the massive Schwinger model \cite{Burkardt:1997bw}.

In a nonzero background, the terms omitted by this projection also allow transitions through states containing additional mesons with small lightcone momentum. Their contributions can survive the planar limit and modify the effective background force. Thus, \eqref{tHooft-with-tHeta-gamma} alone does not generally give the exact spectrum of the dynamical $U(1)$ theory. The derivation of the projector term and the effects of these additional processes are discussed in Appendix \ref{app:dynamicalU1}.

We now return to our original model by taking the limit $\gamma\to0$ at fixed $\theta$. In this limit, the Abelian field becomes a nondynamical background. The projector term and the connected corrections from multi-meson states vanish. As explained in Appendix \ref{app:dynamicalU1}, the remaining source contribution shifts the vacuum and meson energies by the same amount. After subtracting this common shift, we obtain
\begin{equation}\label{tHooft-with-tHeta}
    2\pi^2\lambda\,\phi(x)=\alpha\left(\frac{1}{x}+\frac{1}{1-x}\right)\phi(x)+i\theta\phi'(x)-\fint_0^1\limits dy\,\frac{\phi(y)}{(x-y)^2}\ .
\end{equation}
Thus, \eqref{tHooft-with-tHeta} is the \emph{exact planar bound-state equation} of our model with an external electric field. This is the equation we analyze in the following sections.
\subsection{Properties of the bound-state equation}
\subsubsection{Endpoint behavior and the critical line}\label{sec:critical-curve}
We first study for which values of parameters the spectral problem \eqref{tHooft-with-tHeta} is well posed. Without the background field, eigenfunctions of the 't Hooft operator should be normalizable and vanish at the boundary endpoints $x=0,1$. The behavior of the meson wavefunctions near $x=0$ and $x=1$ is determined by the singular terms of the bound-state equation, and boundary conditions can be satisfied only for $\alpha \geq -1$. Now, in \eqref{tHooft-with-tHeta}, the background-field term $i\theta\phi'(x)$ enters the same leading balance as the mass term and the Coulomb integral; therefore,  the endpoint behavior also depends on $\theta$.

For real $\alpha$ and $\theta$, reflection and complex conjugation relate the two endpoints, so we write
\begin{equation}\label{endpoint-behavior}
    \phi(x)\sim
    \begin{cases}
        x^\beta\ , &x\to 0\ , \\   
        (1-x)^{\beta^*}\ , &x\to1\ .
    \end{cases}
\end{equation}
The complex conjugation follows from the opposite signs of the derivative term at the two endpoints. Substituting the first expression into \eqref{tHooft-with-tHeta} and canceling the terms of order $x^{\beta-1}$ gives
\begin{equation}\label{endpoint-indicial-equation}
    \alpha+\pi\beta\cot\pi\beta+i\theta\beta=0\ .
\end{equation}
The eigenvalue term is less singular and does not enter this relation, so the leading endpoint exponent is common to all meson levels. The physical branch is obtained by continuing the real root $0<\beta<1$ of the ordinary 't Hooft equation at $\theta=0$. The same transcendental equation, with $\theta$ replaced by the screened electric field, appeared in the analysis of the massive Schwinger model in \cite{Burkardt:1997bw}.

\begin{figure}[t]
\centering
\begin{tikzpicture}
\begin{axis}[
    width=0.86\textwidth,
    height=0.55\textwidth,
    xmin=-1.10, xmax=1.58,
    ymin=-1.10, ymax=1.10,
    axis lines=middle,
    axis on top,
    x axis line style={black,thin,->},
    y axis line style={black,thin,->},
    xlabel={},
    ylabel={},
    xtick={-1,0},
    xticklabels={$-1$,$0$},
    ytick=\empty,
    tick style={black,thin},
    tick label style={font=\small,inner sep=1pt},
    clip=false
]


\path[fill=red!6,draw=none]
    (axis cs:-1,1)
    --
    (axis cs:0,1)
    --
    (axis cs:-0.00000494,0.9999995)
    --
    (axis cs:-0.0000288,0.9999966)
    --
    (axis cs:-0.000163,0.999978)
    --
    (axis cs:-0.000885,0.999865)
    --
    (axis cs:-0.004540,0.999183)
    --
    (axis cs:-0.009999,0.998025)
    --
    (axis cs:-0.021484,0.995300)
    --
    (axis cs:-0.044764,0.989036)
    --
    (axis cs:-0.089679,0.975077)
    --
    (axis cs:-0.170742,0.945271)
    --
    (axis cs:-0.304087,0.885271)
    --
    (axis cs:-0.446077,0.806164)
    --
    (axis cs:-0.615185,0.686675)
    --
    (axis cs:-0.732284,0.580676)
    --
    (axis cs:-0.840885,0.453068)
    --
    (axis cs:-0.920674,0.322606)
    --
    (axis cs:-0.973149,0.188703)
    --
    (axis cs:-1,0)
    -- cycle;


\path[fill=red!6,draw=none]
    (axis cs:-1,-1)
    --
    (axis cs:0,-1)
    --
    (axis cs:-0.00000494,-0.9999995)
    --
    (axis cs:-0.0000288,-0.9999966)
    --
    (axis cs:-0.000163,-0.999978)
    --
    (axis cs:-0.000885,-0.999865)
    --
    (axis cs:-0.004540,-0.999183)
    --
    (axis cs:-0.009999,-0.998025)
    --
    (axis cs:-0.021484,-0.995300)
    --
    (axis cs:-0.044764,-0.989036)
    --
    (axis cs:-0.089679,-0.975077)
    --
    (axis cs:-0.170742,-0.945271)
    --
    (axis cs:-0.304087,-0.885271)
    --
    (axis cs:-0.446077,-0.806164)
    --
    (axis cs:-0.615185,-0.686675)
    --
    (axis cs:-0.732284,-0.580676)
    --
    (axis cs:-0.840885,-0.453068)
    --
    (axis cs:-0.920674,-0.322606)
    --
    (axis cs:-0.973149,-0.188703)
    --
    (axis cs:-1,0)
    -- cycle;


\path[fill=blue!7,draw=none]
    (axis cs:0,-1)
    --
    (axis cs:1.54,-1)
    --
    (axis cs:1.54,1)
    --
    (axis cs:0,1)
    -- cycle;


\path[fill=blue!7,draw=none]
    (axis cs:-1.000000, 0.000000)
    --
    (axis cs:-0.998260, 0.048157)
    --
    (axis cs:-0.993157, 0.095452)
    --
    (axis cs:-0.984753, 0.142362)
    --
    (axis cs:-0.973149, 0.188703)
    --
    (axis cs:-0.958481, 0.234300)
    --
    (axis cs:-0.940923, 0.278985)
    --
    (axis cs:-0.920674, 0.322606)
    --
    (axis cs:-0.888170, 0.381742)
    --
    (axis cs:-0.840885, 0.453068)
    --
    (axis cs:-0.788399, 0.519499)
    --
    (axis cs:-0.732284, 0.580676)
    --
    (axis cs:-0.674072, 0.636412)
    --
    (axis cs:-0.615185, 0.686675)
    --
    (axis cs:-0.556883, 0.731566)
    --
    (axis cs:-0.500229, 0.771297)
    --
    (axis cs:-0.446077, 0.806164)
    --
    (axis cs:-0.395071, 0.836519)
    --
    (axis cs:-0.347653, 0.862753)
    --
    (axis cs:-0.304087, 0.885271)
    --
    (axis cs:-0.230040, 0.920228)
    --
    (axis cs:-0.170742, 0.945271)
    --
    (axis cs:-0.124642, 0.962883)
    --
    (axis cs:-0.089679, 0.975077)
    --
    (axis cs:-0.063712, 0.983408)
    --
    (axis cs:-0.044764, 0.989036)
    --
    (axis cs:-0.031145, 0.992801)
    --
    (axis cs:-0.021484, 0.995300)
    --
    (axis cs:-0.014707, 0.996947)
    --
    (axis cs:-0.009999, 0.998025)
    --
    (axis cs:-0.006756, 0.998727)
    --
    (axis cs:-0.004540, 0.999183)
    --
    (axis cs:-0.000885, 0.999865)
    --
    (axis cs:-0.000163, 0.999978)
    --
    (axis cs:-0.0000288,0.9999966)
    --
    (axis cs:-0.00000494,0.9999995)
    --
    (axis cs:0,1)
    --
    (axis cs:0,-1)
    --
    (axis cs:-0.00000494,-0.9999995)
    --
    (axis cs:-0.0000288,-0.9999966)
    --
    (axis cs:-0.000163,-0.999978)
    --
    (axis cs:-0.000885,-0.999865)
    --
    (axis cs:-0.004540,-0.999183)
    --
    (axis cs:-0.006756,-0.998727)
    --
    (axis cs:-0.009999,-0.998025)
    --
    (axis cs:-0.014707,-0.996947)
    --
    (axis cs:-0.021484,-0.995300)
    --
    (axis cs:-0.031145,-0.992801)
    --
    (axis cs:-0.044764,-0.989036)
    --
    (axis cs:-0.063712,-0.983408)
    --
    (axis cs:-0.089679,-0.975077)
    --
    (axis cs:-0.124642,-0.962883)
    --
    (axis cs:-0.170742,-0.945271)
    --
    (axis cs:-0.230040,-0.920228)
    --
    (axis cs:-0.304087,-0.885271)
    --
    (axis cs:-0.347653,-0.862753)
    --
    (axis cs:-0.395071,-0.836519)
    --
    (axis cs:-0.446077,-0.806164)
    --
    (axis cs:-0.500229,-0.771297)
    --
    (axis cs:-0.556883,-0.731566)
    --
    (axis cs:-0.615185,-0.686675)
    --
    (axis cs:-0.674072,-0.636412)
    --
    (axis cs:-0.732284,-0.580676)
    --
    (axis cs:-0.788399,-0.519499)
    --
    (axis cs:-0.840885,-0.453068)
    --
    (axis cs:-0.888170,-0.381742)
    --
    (axis cs:-0.920674,-0.322606)
    --
    (axis cs:-0.940923,-0.278985)
    --
    (axis cs:-0.958481,-0.234300)
    --
    (axis cs:-0.973149,-0.188703)
    --
    (axis cs:-0.984753,-0.142362)
    --
    (axis cs:-0.993157,-0.095452)
    --
    (axis cs:-0.998260,-0.048157)
    -- cycle;


\addplot[
    blue!80!black,
    line width=1.25pt,
    line cap=round,
    line join=round
]
coordinates {
    (-1.000000,0.000000)
    (-0.998260,0.048157)
    (-0.993157,0.095452)
    (-0.984753,0.142362)
    (-0.973149,0.188703)
    (-0.958481,0.234300)
    (-0.940923,0.278985)
    (-0.920674,0.322606)
    (-0.888170,0.381742)
    (-0.840885,0.453068)
    (-0.788399,0.519499)
    (-0.732284,0.580676)
    (-0.674072,0.636412)
    (-0.615185,0.686675)
    (-0.556883,0.731566)
    (-0.500229,0.771297)
    (-0.446077,0.806164)
    (-0.395071,0.836519)
    (-0.347653,0.862753)
    (-0.304087,0.885271)
    (-0.230040,0.920228)
    (-0.170742,0.945271)
    (-0.124642,0.962883)
    (-0.089679,0.975077)
    (-0.063712,0.983408)
    (-0.044764,0.989036)
    (-0.031145,0.992801)
    (-0.021484,0.995300)
    (-0.014707,0.996947)
    (-0.009999,0.998025)
    (-0.006756,0.998727)
    (-0.004540,0.999183)
    (-0.000885,0.999865)
    (-0.000163,0.999978)
    (-0.0000288,0.9999966)
    (-0.00000494,0.9999995)
};

\addplot[
    blue!80!black,
    line width=1.25pt,
    line cap=round,
    line join=round
]
coordinates {
    (-1.000000,0.000000)
    (-0.998260,-0.048157)
    (-0.993157,-0.095452)
    (-0.984753,-0.142362)
    (-0.973149,-0.188703)
    (-0.958481,-0.234300)
    (-0.940923,-0.278985)
    (-0.920674,-0.322606)
    (-0.888170,-0.381742)
    (-0.840885,-0.453068)
    (-0.788399,-0.519499)
    (-0.732284,-0.580676)
    (-0.674072,-0.636412)
    (-0.615185,-0.686675)
    (-0.556883,-0.731566)
    (-0.500229,-0.771297)
    (-0.446077,-0.806164)
    (-0.395071,-0.836519)
    (-0.347653,-0.862753)
    (-0.304087,-0.885271)
    (-0.230040,-0.920228)
    (-0.170742,-0.945271)
    (-0.124642,-0.962883)
    (-0.089679,-0.975077)
    (-0.063712,-0.983408)
    (-0.044764,-0.989036)
    (-0.031145,-0.992801)
    (-0.021484,-0.995300)
    (-0.014707,-0.996947)
    (-0.009999,-0.998025)
    (-0.006756,-0.998727)
    (-0.004540,-0.999183)
    (-0.000885,-0.999865)
    (-0.000163,-0.999978)
    (-0.0000288,-0.9999966)
    (-0.00000494,-0.9999995)
};


\addplot[
    blue!70!black,
    dashed,
    line width=0.9pt
]
coordinates {(-1,1) (0,1)};

\addplot[
    blue!70!black,
    dashed,
    line width=0.9pt
]
coordinates {(-1,-1) (0,-1)};

\addplot[
    blue!80!black,
    line width=1.25pt
]
coordinates {(0,1) (1.54,1)};

\addplot[
    blue!80!black,
    line width=1.25pt
]
coordinates {(0,-1) (1.54,-1)};

%

\addplot[
    only marks,
    mark=diamond*,
    mark size=3.5pt,
    black
]
coordinates {
    (-1,0)
};

\addplot[
    only marks,
    mark=*,
    mark size=3.0pt,
    black
]
coordinates {
    (0,1)
    (0,-1)
};


\node[
    anchor=west,
    font=\normalsize
]
at (axis cs:1.53,0.055)
{
    $\alpha$
};

\node[
    anchor=south west,
    font=\normalsize
]
at (axis cs:0.0,1.055)
{
    $\theta$
};


\node[
    anchor=south east,
    font=\small
]
at (axis cs:0.0,1.018)
{
    $\pi$
};

\node[
    anchor=north east,
    font=\small
]
at (axis cs:0.0,-1.018)
{
    $-\pi$
};


\node[
    blue!80!black,
    font=\normalsize
]
at (axis cs:0.63,0.12)
{
    discrete meson spectrum
};


\node[
    align=center,
    font=\small,
    text=red!55!black
]
at (axis cs:-0.80,0.78)
{
    vacuum\\[-1pt]
    instability
};

\node[
    align=center,
    font=\small,
    text=red!55!black
]
at (axis cs:-0.80,-0.78)
{
    vacuum\\[-1pt]
    instability
};


\node[
    blue!80!black,
    font=\small,
    rotate=37,
    anchor=north
]
at (axis cs:-0.69,0.575)
{
    $\theta=\theta_{\rm crit}(\alpha)$
};

\node[
    blue!80!black,
    font=\small,
    rotate=-37,
    anchor=south
]
at (axis cs:-0.69,-0.575)
{
    $\theta=-\theta_{\rm crit}(\alpha)$
};


\node[
    blue!75!black,
    anchor=south west,
    font=\small
]
at (axis cs:-0.95,1.018)
{
    $\theta=\pi$
};

\node[
    blue!75!black,
    anchor=north west,
    font=\small
]
at (axis cs:-0.95,-1.018)
{
    $\theta=-\pi$
};


\node[
    blue!80!black,
    anchor=south,
    align=center,
    font=\small
]
at (axis cs:0.88,1.018)
{
    continuous spectrum \;{\itshape (deconfinement)}
};

\node[
    blue!80!black,
    anchor=north,
    align=center,
    font=\small
]
at (axis cs:0.88,-1.018)
{
    continuous spectrum \;{\itshape (deconfinement)}
};


\addplot[
    only marks,
    mark=diamond*,
    mark size=3.2pt,
    black
]
coordinates {
    (-0.15,-1.3)
};

\node[
    anchor=west,
    font=\small
]
at (axis cs:-0.1,-1.3)
{
    chiral point
};

\addplot[
    only marks,
    mark=*,
    mark size=2.8pt,
    black
]
coordinates {
    (0.45,-1.3)
};

\node[
    anchor=west,
    font=\small
]
at (axis cs:0.5,-1.3)
{
    gapless point
};

\end{axis}
\end{tikzpicture}

\caption{
Stability diagram in the $(\alpha,\theta)$ plane, with $\alpha=\pi m^2/g^2-1$. The light-blue region corresponds to a discrete spectrum of mesonic bound states. For $-1<\alpha<0$, crossing the critical curves $\theta=\pm\theta_{\rm crit}(\alpha)$ leads to an instability of the homogeneous vacuum, shown in light red. The dashed lines indicate $\theta=\pm\pi$. For $\alpha\ge0$, these lines mark the deconfinement boundaries, where the discrete spectrum turns into a continuum. For $|\theta|>\pi$, the external force exceeds the confining force, resulting in the two-parton Hamiltonian becoming unbounded from below for any $\alpha$. The black dots mark distinguished limiting points: $(-1,0)$ is the chiral point, while at $(0,\pm\pi)$ the continuum threshold vanishes.
}
\label{fig:phase-diagram-alpha-theta}
\end{figure}
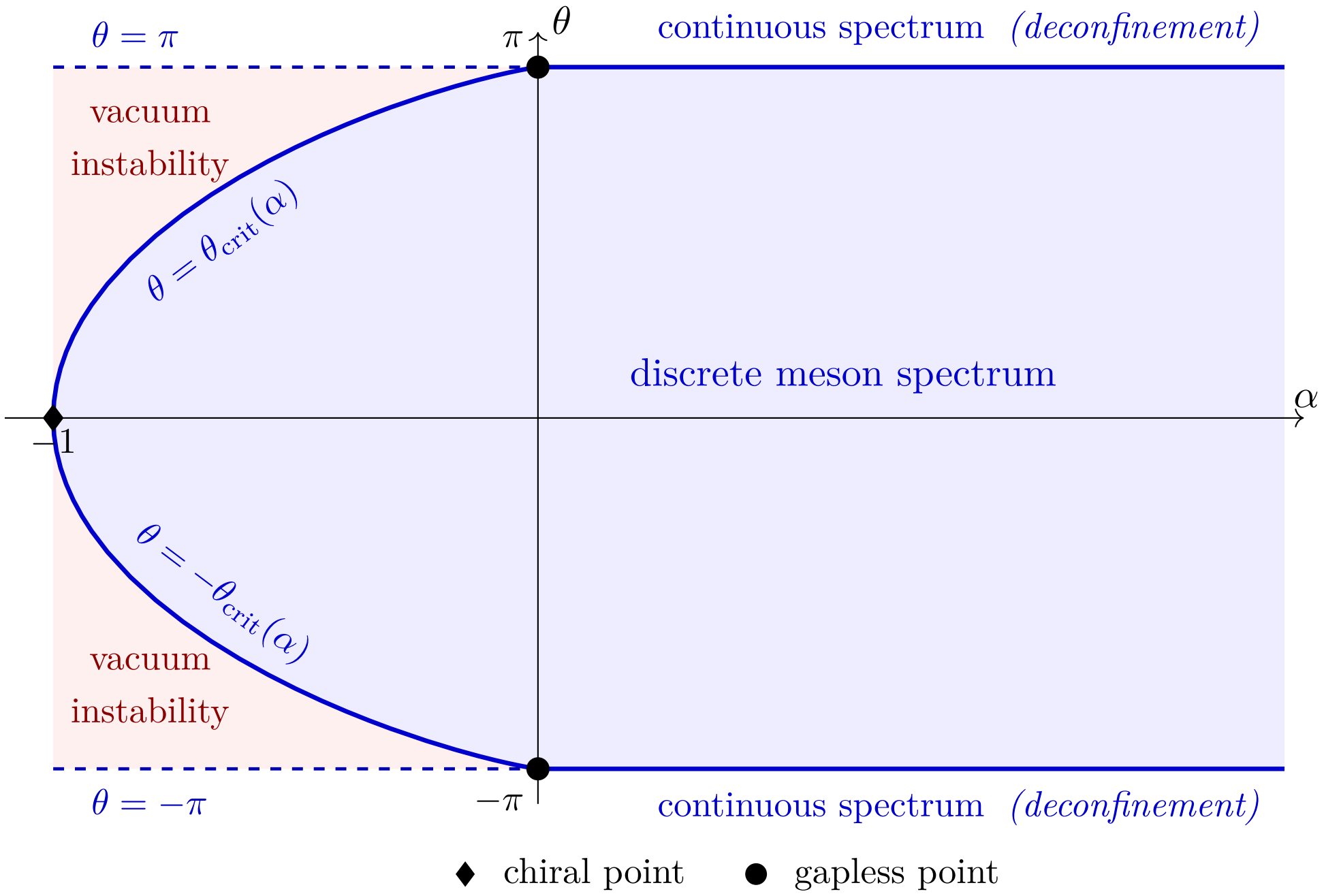

We first take $\theta\geq0$. The negative-field case follows by complex conjugation. For $-1<\alpha<0$, the physical root has $\operatorname{Re}\beta>0$ at sufficiently small $\theta$. As the field increases, the two roots $\beta$ and $-\beta^*$ of \eqref{endpoint-indicial-equation} meet on the imaginary axis. A purely imaginary root $\beta=ib$, with $b>0$, satisfies
\begin{equation}
    \theta=\pi\coth\pi b+\frac{\alpha}{b}\ .
\end{equation}
The first collision, therefore, occurs at
\begin{equation}
    \theta_{\mathrm{crit}}(\alpha)=\min_{b>0}\left[\pi\coth\pi b+\frac{\alpha}{b}\right]\ .
\end{equation}
At the minimum, the indicial equation has a double root. The stationarity condition provides the parametric representation of the critical curve:
\begin{equation}\label{critical-curve}
    \alpha(b)=-\left(\frac{\pi b}{\sinh\pi b}\right)^2\ , \qquad \theta_{\mathrm{crit}}(b)=\pi\left[\coth\pi b-\frac{\pi b}{\sinh^2\pi b}\right]\ , \qquad \beta_{\mathrm{crit}}=ib\ .
\end{equation}
Together with its reflection under $\theta\to-\theta$, this gives the instability boundary shown in Fig. \ref{fig:phase-diagram-alpha-theta}. Equivalently, at fixed $|\theta|<\pi$, the same curve defines $\alpha_{\mathrm{crit}}(\theta)$, with the stable region lying at $\alpha>\alpha_{\mathrm{crit}}(\theta)$.

Below the critical field, the positive real part of $\beta$ suppresses the wavefunction at the endpoints, while its imaginary part produces oscillations in $\log x$ and $\log(1-x)$. At criticality, the endpoint decay disappears, and the zero-mode wavefunction can be found explicitly:
\begin{equation}\label{endpoint-critical-zero-mode}
    \phi(x)=\left(\frac{x}{1-x}\right)^{ib}\ .
\end{equation}
This follows from direct substitution into \eqref{tHooft-with-tHeta}, using \eqref{endpoint-indicial-equation}. Since $|\phi(x)|=1$, the state remains square-integrable and already has unit norm. The lightest meson (``pion'') therefore becomes massless on the critical curve. In the limit $b\to0$, corresponding to the chiral point $(\alpha,\theta)=(-1,0)$, we recover the familiar constant pion wavefunction $\phi(x)=1$ of the ordinary 't Hooft model \cite{tHooft:1974pnl}.

The critical curve runs from $(\alpha,\theta)=(-1,0)$ as $b\to0$ to $(0,\pi)$ as $b\to\infty$. In the small-mass limit, $1+\alpha\to0^+$, its expansion is
\begin{equation}\label{thetacrit-expansion}
    \theta_{\mathrm{crit}}(\alpha)=2\pi\sqrt{\frac{1+\alpha}{3}}\left[1-\frac{1+\alpha}{10}+\mathcal{O}\!\left((1+\alpha)^2\right)\right]\ .
\end{equation}
At the other end of the curve,
\begin{equation}\label{thetacrit-alpha-zero}
    \pi-\theta_{\mathrm{crit}}(\alpha)=\frac{2\pi|\alpha|}{\log(1/|\alpha|)}+\mathcal{O}\!\left(\frac{|\alpha|\log\log(1/|\alpha|)}{\log^2(1/|\alpha|)}\right)\ , \qquad \alpha\to0^-\ .
\end{equation}
Thus the instability curve approaches $\theta=\pi$ with vanishing slope.

For $\alpha\geq0$, the situation is different:
\begin{equation}
    \pi\coth\pi b+\frac{\alpha}{b}>\pi\ , \qquad b>0\ .
\end{equation}
The infimum is $\pi$ and is not attained at finite $b$. There is therefore no collision at a finite imaginary endpoint exponent for $|\theta|\leq\pi$. The boundary of the discrete-spectrum region is instead $|\theta|=\pi$. For $\alpha>0$, this is the deconfinement limit in which the discrete meson levels condense into a continuum, as discussed in Section \ref{sec:deconfinement}.

In the following, we will always consider the region $|\theta|<\pi$ and $\alpha\geq\alpha_{\rm crit}(\theta)$ shown in Fig. \ref{fig:phase-diagram-alpha-theta}. In this region the Hamiltonian in \eqref{tHooft-with-tHeta} is Hermitian under the physical endpoint conditions. Eigenfunctions with distinct eigenvalues are therefore orthogonal, and we normalize each meson wavefunction to unity. They form a complete orthonormal basis in $L^2(0,1)$,
\begin{equation}\label{complete-orhonormal}
    \int_0^1\limits dx\,\phi_m^*(x)\phi_n(x)=\delta_{mn}\ , \qquad \sum_{n=0}^{\infty}\phi_n(x)\phi_n^*(y)=\delta(x-y)\ .
\end{equation}
Here $n=0,1,2,\ldots$ labels the meson levels in increasing order of $\lambda_n$. In particular, on the critical curve, $\lambda_0=0$ and $\phi_0(x)$ is given by \eqref{endpoint-critical-zero-mode}. 

\begin{figure}[t]
    \centering
    \includegraphics[width=0.9\textwidth]{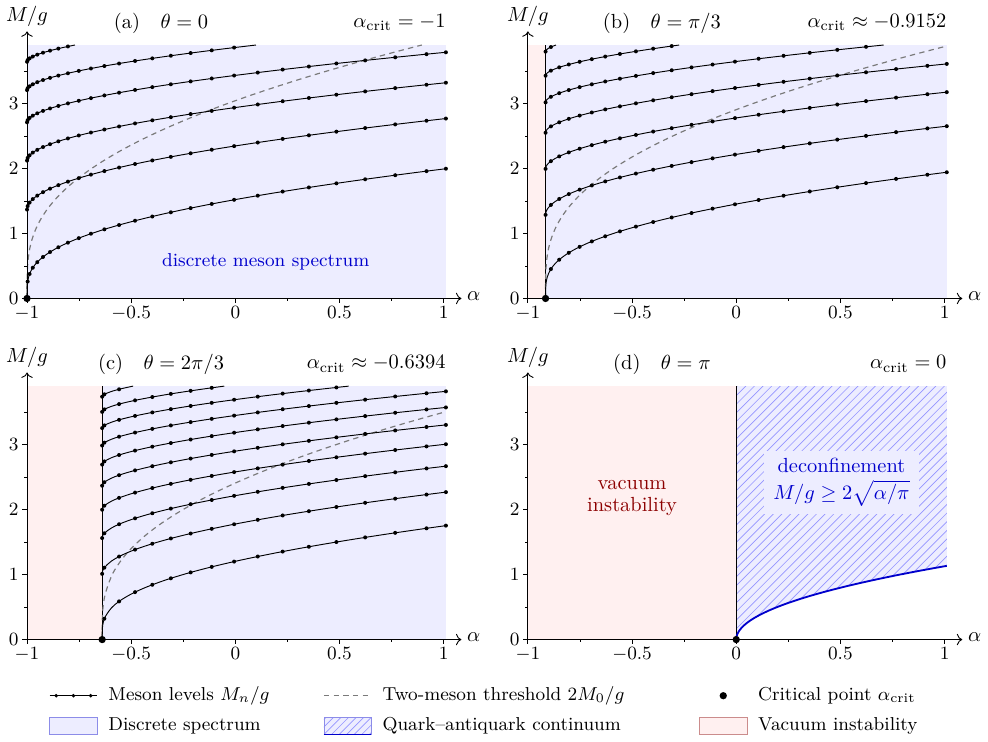}
    \caption{Meson spectra at fixed background field. \textit{(a)--(c)}: the lowest meson masses $M_n/g$ as functions of $\alpha$ for $\theta=0,\pi/3,2\pi/3$. The lightest meson becomes massless at $\alpha=\alpha_{\mathrm{crit}}(\theta)$, marked by a black dot, while the excited masses remain finite. The dashed curves show the kinematic two-meson threshold $2M_0/g$. This threshold is shown for comparison; the single-meson states remain stable in the planar limit. \textit{(d)}: at $\theta=\pi$, the spectrum for $\alpha\geq0$ is a quark--antiquark continuum beginning at $M/g=2\sqrt{\alpha/\pi}$; its gap closes at $\alpha=0$. The red region denotes instability of the homogeneous vacuum. 
    }
    \label{fig:spectrum-alpha}
\end{figure}

In Fig. \ref{fig:spectrum-alpha} we show the meson spectra along several fixed-$\theta$ slices of Fig. \ref{fig:phase-diagram-alpha-theta}. The points in panels (a)--(c) were obtained by solving \eqref{tHooft-with-tHeta} numerically for different values of $\alpha$. A comparison of the discretization method in $\nu$-space and the expansion in Chebyshev polynomials, including their respective advantages and limitations, can be found in Section 3.3 of \cite{Meshcheriakov:2025lsx}. As the background field increases, the spacing between successive meson levels decreases, and at $\theta=\pi$ the discrete spectrum gives way to a continuum for $\alpha\geq0$, as shown in panel (d). A very similar picture emerges in the massive Schwinger model, see Fig. 4 of \cite{Dempsey:2025wia}, where the accumulation of bound states as $\vartheta\to\pi$ was observed numerically using matrix product states. In Section \ref{sec:deconfinement} we study this phenomenon analytically in our model.

\subsubsection{Discrete symmetries and scalar--pseudoscalar mixing}\label{sec:symmetry}
We write the bound-state equation \eqref{tHooft-with-tHeta} as $\mathcal H_\theta\phi=2\pi^2\lambda\,\phi$ with
\begin{equation}
    \mathcal{H}_\theta\phi(x)=\frac{\alpha \phi(x)}{x(1-x)}-\fint\limits_0^1\frac{dy\,\phi(y)}{(x-y)^2}+i\theta\frac{d\phi(x)}{dx}\equiv\left(\mathcal{H}_0+i\theta\frac{d}{dx}\right) \phi(x)\ .
\end{equation}
Among the transformations \eqref{discrete-transformations}, only those that preserve the surface $x^+=0$ act simply on the wavefunction $\phi(x)$. Charge conjugation does. Parity and time reversal separately exchange the two light-cone directions, but their antiunitary product $PT$ maps $x^\pm\to-x^\pm$. Let $(R\phi)(x)=\phi(1-x)$ exchange the momentum fractions of the quark and antiquark. Acting on the state \eqref{mesonic-state}, we find
\begin{equation}\label{CPT-action}
    C:\ (\phi,\theta)\mapsto(-R\phi,-\theta)\ ,\qquad PT:\ (\phi,\theta)\mapsto(\phi^*,-\theta)\ ,\qquad CPT:\ (\phi,\theta)\mapsto(-R\phi^*,\theta)\ .
\end{equation}
The minus sign comes from restoring the order of $b^\dagger$ and $d^\dagger$. Since $R\mathcal H_\theta R=\mathcal H_{-\theta}$ and $(\mathcal H_\theta\phi)^*=\mathcal H_{-\theta}\phi^*$, the transformations $C$ and $PT$ relate the bound-state equations at opposite background fields, whereas $CPT$ is a symmetry at fixed $\theta$.

At $\theta=0$ the reflection $R$ commutes with $\mathcal H_0$. This ``$x$-space parity'' is induced by charge conjugation, $C=-R$ \cite{Ambrosino:2023dik}, and separates the spectrum into the two sectors of the ordinary FLZ construction. For levels ordered by increasing mass, starting with $n=0$,
\begin{equation}\label{CP-eigenvalues}
    \phi_n(1-x|0)=(-1)^n\phi_n(x|0)\ ,\qquad C_n=P_n=(-1)^{n+1}\ ,
\end{equation}
where $P_n$ is the intrinsic parity of the meson \cite{Kochergin:2024quv}, derived below. The lightest meson is thus a pseudoscalar with a symmetric wavefunction, and every meson has $(CP)_n=+1$.

At $\theta\neq0$ the background breaks $C$ and $P$ and preserves $T$, $CP$ and $CPT$. None of the remaining symmetries separates the spectrum into sectors. In the one-meson sector $CP$ equals $+1$ on every level at $\theta=0$ and, being discrete, keeps this value as the field is turned on. $T$ and $CPT$ are antiunitary and square to unity on the meson states, so their eigenphases can be changed by rephasing the states and provide no quantum number. We use this freedom to choose
\begin{equation}\label{CPT-phase-convention}
    \phi_n^*(1-x|\theta)=\phi_n(x|\theta)\ .
\end{equation}
In this convention the Fourier-transformed wavefunctions \eqref{Fourier-def} are real for real $\nu$ at any $\theta$.

Although the background field breaks spatial parity explicitly, the endpoint integrals
\begin{equation}
    A_n=\int\limits_0^1\frac{dy}{y}\,\phi_n(y)\ ,\qquad B_n=\int\limits_0^1\frac{dy}{1-y}\,\phi_n(y)
\end{equation}
still satisfy a nontrivial relation. Following \cite{Callan:1975ps}, consider the operator $\mathcal K\phi(x)=\fint_0^1\limits\frac{dy\,\phi(y)}{y-x}$. Throughout the interior of the stable region, $|\theta|<\pi$ and $\alpha>\alpha_{\rm crit}(\theta)$, the wavefunctions vanish at both endpoints, and
\begin{equation}
    [\mathcal H_0,\mathcal K]\phi_n=(1+\alpha)\left(\frac{A_n}{x}-\frac{B_n}{1-x}\right)\ ,\qquad
    \Big[\mathcal K,\frac{d}{dx}\Big]\phi_n=\frac{\phi_n(1)}{1-x}+\frac{\phi_n(0)}{x}=0\ .
\end{equation}
The background field therefore drops out of the commutator, and its diagonal matrix element\footnote{Since $\mathcal K\phi_n$ does not vanish at the endpoints, the matrix element is understood in the weak sense, $\bra{n}\mathcal H_\theta\mathcal K\ket{n}\equiv\langle\mathcal H_\theta\phi_n|\mathcal K\phi_n\rangle$. The boundary terms vanish because $\phi_n(0)=\phi_n(1)=0$.} gives, for any $\theta$,
\begin{equation}\label{phase}
    0=\bra{n}[\mathcal H_\theta,\mathcal K]\ket{n}=(1+\alpha)(|A_n|^2-|B_n|^2)\ ,\qquad\text{i.e.}\qquad A_n=e^{i\varphi_n}B_n\ .
\end{equation}
For equal masses this also follows directly from $CPT$: in the convention \eqref{CPT-phase-convention}
\begin{equation}\label{endpoint-CPT}
    B_n=A_n^*\ ,\qquad \varphi_n=2\arg A_n\quad{\rm mod}\ 2\pi\ .
\end{equation}

The phase $\varphi_n$ has a direct physical interpretation in terms of scalar-pseudoscalar mixing. Generalizing the zero-field expressions of \cite{Callan:1975ps,Mondejar:2008dt} to a nonzero background electric field, we obtain, for the relativistically normalized states $\ket{n,\theta}=i\sqrt{4\pi P^+}\ket{\phi_n,P^+}$, the following matrix elements of the scalar and pseudoscalar densities.
\begin{equation}\label{scalar-pseudoscalar-couplings}
\begin{aligned}
    f_{S,n}&\equiv\bra{0_\theta}\bar\psi\psi\ket{n,\theta}=i\sqrt{\frac N\pi}\,\frac m2\,(A_n-B_n)=-m\sqrt{\frac N\pi}\,{\rm Im}\,A_n\ ,
    \\
    f_{P,n}&\equiv\bra{0_\theta}\bar\psi i\gamma_5\psi\ket{n,\theta}=\sqrt{\frac N\pi}\,\frac m2\,(A_n+B_n)=m\sqrt{\frac N\pi}\,{\rm Re}\,A_n\ .
\end{aligned}
\end{equation}
Both couplings are real in this convention, and the relative phase $\varphi_n$ determines the scalar--pseudoscalar mixing,
\begin{equation}\label{mixing-angle}
    e^{i\varphi_n}=\frac{f_{P,n}-if_{S,n}}{f_{P,n}+if_{S,n}}\ ,\qquad \frac{f_{S,n}}{f_{P,n}}=-\tan\frac{\varphi_n}{2}\ ,
\end{equation}
i.e. the mixing angle is $-\varphi_n/2$ modulo $\pi$. At $\theta=0$ the reflection gives $B_n=(-1)^nA_n$, i.e. $\varphi_n=\pi n$: even levels couple only to $\bar\psi i\gamma_5\psi$ and odd levels only to $\bar\psi\psi$, which proves \eqref{CP-eigenvalues}. At $\theta\neq0$ we have $\varphi_n=\pi n+\delta_n(\theta)$, and a meson generically couples to both densities. The mixing can be followed explicitly in three regimes. For small quark mass it is given by the rotation of the vacuum in the effective theory, and on the critical curve the lightest meson decouples from the pseudoscalar density, see Section \ref{sec:crit-behavior-expl}. For highly excited states $\varphi_n$ is found in Section \ref{sec:WKB-spectrum}, where $\cos\varphi_n$ replaces the factor $(-1)^n$ in the alternating correction to the spectrum.

For unequal positive quark masses \eqref{phase} becomes $m_1A_n=e^{i\varphi_n}m_2B_n$. This expresses time-reversal invariance: the densities $\bar\psi_2\psi_1$ and $\bar\psi_2i\gamma_5\psi_1$ are both $T$-even, so $f_{S,n}\propto i(m_1A_n-m_2B_n)$ and $f_{P,n}\propto m_1A_n+m_2B_n$ must be relatively real. The reflection $R$ is no longer a symmetry of a given meson, since $C$ maps $q_1\bar q_2$ to $q_2\bar q_1$. However, at $\theta=0$ parity still requires $\varphi_n=\pi n$ \cite{Kochergin:2024quv} and distinguishes two families of levels \cite{Artemev:2025cev}. This relation is also used to construct solutions of the inhomogeneous 't Hooft equation expanded in only even or only odd eigenfunctions \cite{Litvinov:2026axc}.

Returning to equal quark masses, we use $C$ to relate the problems at opposite fields. We fix the relative signs of the corresponding wavefunctions by
\begin{equation}\label{symmetry-x}
    \phi_n(1-x|\theta)=(-1)^n\phi_n(x|-\theta)\ .
\end{equation}
At $\theta=0$ this is the reflection property \eqref{CP-eigenvalues}, while for $\theta\neq0$ the factor $(-1)^n$ is a convention. The relation exchanges $A_n$ and $B_n$, so that
\begin{equation}\label{couplings-theta-parity}
    f_{P,n}(-\theta)=(-1)^nf_{P,n}(\theta)\ ,\qquad f_{S,n}(-\theta)=(-1)^{n+1}f_{S,n}(\theta)\ ,\qquad \varphi_n(-\theta)=-\varphi_n(\theta)\quad{\rm mod}\ 2\pi\ .
\end{equation}
Independently of the phase convention, the equivalence of the two problems implies
\begin{equation}\label{mesons-theta-even}
    M_n(\theta)=M_n(-\theta)\ .
\end{equation}
In a weak field, the couplings forbidden at $\theta=0$ therefore appear generically at linear order in $\theta$, whereas the masses are corrected only at order $\theta^2$.
\section{FLZ integrability}\label{sec:FLZintegrability}
We now turn to the Fateev--Lukyanov--Zamolodchikov (FLZ) approach \cite{Fateev:2009jf,Litvinov:2024riz,Artemev:2025cev,Litvinov:2025geb,Meshcheriakov:2025lsx}, which allows us to study the meson spectrum through an associated Baxter TQ equation. The main idea is to reformulate the original 't Hooft integral equation as a finite-difference equation supplemented by analyticity and quantization conditions. We first introduce the Fourier-transformed wavefunction $\Psi(\nu)$ and construct two distinguished Baxter functions $Q_\pm(\nu)$. We then establish relations between an appropriate basis of Baxter functions $\mathbf{ Q}_\pm(\nu)$ and the spectral determinant $D(\lambda)$, which encodes the spectral information.

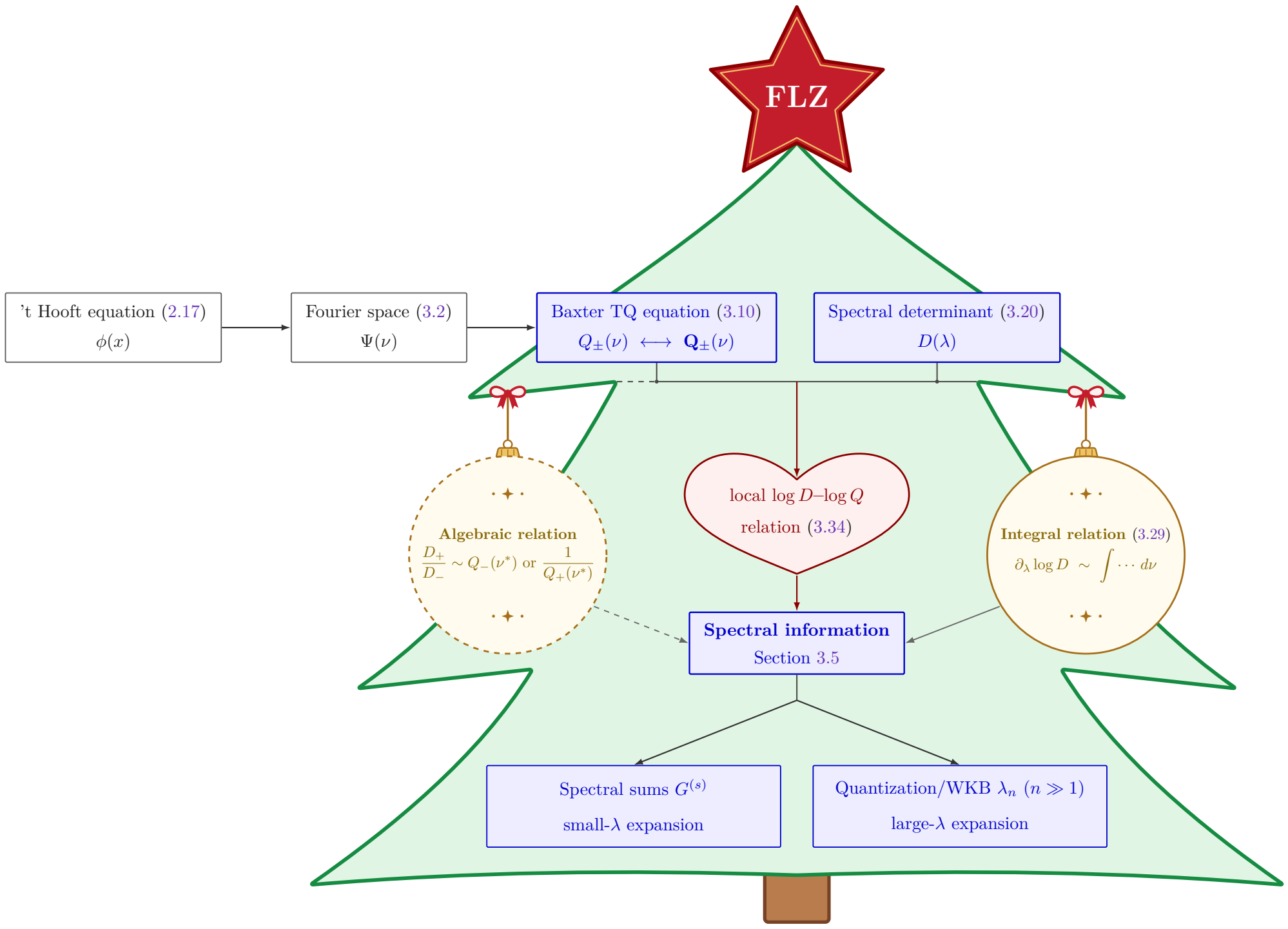
\begin{figure}[t]
\centering
\colorlet{FLZblue}{blue!80!black}
\colorlet{FLZlightblue}{blue!7}
\colorlet{FLZred}{red!55!black}
\colorlet{FLZlightred}{red!6}
\definecolor{FLZgreen}{RGB}{22,139,66}
\definecolor{FLZlightgreen}{RGB}{224,245,227}
\definecolor{FLZbark}{RGB}{119,67,37}
\definecolor{FLZwood}{RGB}{185,124,76}
\definecolor{FLZstar}{RGB}{195,29,43}
\definecolor{FLZgold}{RGB}{167,111,25}
\definecolor{FLZdarkgold}{RGB}{133,102,0}
\definecolor{FLZbrass}{RGB}{238,195,99}
\definecolor{FLZivory}{RGB}{255,251,239}

\colorlet{FLZbody}{.}

\resizebox{0.8\textwidth}{!}{%
\begin{tikzpicture}[
    font=\small,
    >={Latex[length=1.8mm,width=1.25mm]},
    block/.style={
        draw=black!65, fill=white, text=black!90,
        rounded corners=.75pt, line width=.65pt,
        align=center, inner xsep=8pt, inner ysep=6pt,
        minimum height=11mm
    },
    key/.style={
        block, draw=FLZblue, fill=FLZlightblue,
        text=FLZblue, line width=.85pt
    },
    ornament/.style={
        draw=FLZgold, fill=FLZivory, line width=1pt
    },
    ornament text/.style={
        align=center, text=FLZdarkgold,
        font=\fontsize{10pt}{12pt}\selectfont, scale=.855
    },
    output/.style={
        block, draw=FLZblue, fill=FLZlightblue, text=FLZblue,
        minimum height=1.60cm, text width=5.40cm, inner xsep=5.15pt
    },
    arrow/.style={->, draw=black!80, line width=.78pt},
    heartarrow/.style={arrow, draw=FLZred},
    faintarrow/.style={->, draw=black!60, line width=.67pt},
    network/.style={draw=black!72, line width=.73pt}
]

\path[draw=FLZbark, fill=FLZwood, line width=1.9pt, rounded corners=2pt]
    (-0.63,-6.33) rectangle (0.63,-7.63);

\path[draw=FLZgreen, fill=FLZlightgreen, line width=2.05pt,
      line join=round, rounded corners=2pt]
    (0,7.65)
    .. controls (1.68,5.84) and (4.04,4.53) .. (6.45,2.65)
    -- (3.53,2.97)
    .. controls (4.74,0.7) and (6.5,-1.56) .. (8.62,-3.05)
    -- (5.18,-2.67)
    .. controls (6.24,-4.39) and (7.95,-5.78) .. (9.55,-6.9)
    .. controls (6.42,-6.64) and (3.39,-6.6) .. (0,-6.71)
    .. controls (-3.39,-6.6) and (-6.42,-6.64) .. (-9.55,-6.9)
    .. controls (-7.95,-5.78) and (-6.24,-4.39) .. (-5.18,-2.67)
    -- (-8.62,-3.05)
    .. controls (-6.5,-1.56) and (-4.74,0.7) .. (-3.53,2.97)
    -- (-6.45,2.65)
    .. controls (-4.04,4.53) and (-1.68,5.84) .. (0,7.65)
    -- cycle;

\begin{scope}[shift={(0,8.54)}, line join=round]
    \def\FLZstarpath{%
        (90:1.78) -- (126:0.89) -- (162:1.78) -- (198:0.89)
        -- (234:1.78) -- (270:0.89) -- (306:1.78) -- (342:0.89)
        -- (18:1.78) -- (54:0.89) -- cycle}
    \path[fill=FLZstar, draw=FLZred, line width=1.9pt] \FLZstarpath;
    \draw[FLZbrass, line width=.8pt, scale=.885] \FLZstarpath;
    \node[font=\LARGE\bfseries, text=white, inner sep=0pt] at (0,0.02) {FLZ};
\end{scope}

\node[key, minimum width=3.50cm] (Q) at (-2.75,4.03)
    {Baxter TQ equation \textcolor{FLZbody}{\eqref{FLZ-TQ}}\\[1pt]
     $Q_\pm(\nu)\ \longleftrightarrow\ \mathbf{Q}_\pm(\nu)$};

\node[key, minimum width=3.50cm] (D) at (2.75,4.03)
    {Spectral determinant \textcolor{FLZbody}{\eqref{FLZ-spectral-determinant}}\\[1pt]
     $D(\lambda)$};

\node[block, minimum width=2.20cm, left=1.35cm of Q] (psi)
    {Fourier space \textcolor{FLZbody}{\eqref{FLZ-Fourier-equation}}\\[1pt]
     $\Psi(\nu)$};

\node[block, minimum width=2.55cm, left=1.35cm of psi] (phi)
    {'t Hooft equation \textcolor{FLZbody}{\eqref{tHooft-with-tHeta}}\\[1pt]
     $\phi(x)$};

\draw[arrow] (phi.east) -- (psi.west);
\draw[arrow] (psi.east) -- (Q.west);

\coordinate (leftCord)  at (-5.67,2.735);
\coordinate (rightCord) at ( 5.67,2.735);
\coordinate (alg)   at ([yshift=-3.165cm]leftCord);
\coordinate (integ) at ([yshift=-3.165cm]rightCord);
\foreach \bauble/\hook/\edge in {alg/leftCord/dashed,integ/rightCord/solid}{
    \begin{scope}[shift={(\bauble)}, scale=.80]
        \draw[FLZgold, line width=1.18pt] (\hook) -- (0,2.80);
        \draw[draw=FLZgold, fill=white, line width=.85pt]
            (0,2.71) circle [radius=.104cm];
        \path[draw=FLZgold, fill=FLZbrass, line width=.84pt, rounded corners=1pt]
            (-.29,2.38) -- (-.23,2.625) -- (.23,2.625) -- (.29,2.38) -- cycle;
        \foreach \ridge in {-.15,0,.15}{
            \draw[FLZgold, line width=.52pt] (\ridge,2.44) -- (\ridge,2.59);
        }
        \path[ornament,\edge] (0,0) circle [radius=2.42cm];
        \coordinate (\bauble-east) at (-31:2.42);
        \coordinate (\bauble-west) at (211:2.42);
        \foreach \y in {-1.50,1.50}{
            \begin{scope}[shift={(0,\y)}]
                \fill[FLZgold]
                    (0,.155) -- (.038,.038) -- (.15,0) -- (.038,-.038)
                    -- (0,-.155) -- (-.038,-.038) -- (-.15,0) -- (-.038,.038) -- cycle;
                \foreach \x in {-.35,.35}{
                    \fill[FLZgold] (\x,0) circle [radius=1pt];
                }
            \end{scope}
        }
    \end{scope}
}

\node[ornament text] at (alg)
    {\textbf{Algebraic relation}\\[3pt]
     $\displaystyle\frac{D_+}{D_-}\sim Q_-(\nu^*)
       \text{ or }\frac{1}{Q_+(\nu^*)}$};

\node[ornament text] at (integ)
    {\textbf{Integral relation \textcolor{FLZbody}{\eqref{FLZ-DQ-integral}}}\\[3pt]
     $\displaystyle\partial_\lambda\log D\ \sim\ \int\cdots\,d\nu$};

\foreach \hook in {leftCord,rightCord}{
    \begin{scope}[shift={(\hook)},line join=round]
        \foreach \side in {-1,1}{
            \begin{scope}[xscale=\side]
                \fill[FLZstar] (0,0) -- (.11,0) -- (.21,-.28)
                    -- (.13,-.235) -- (.095,-.31) -- cycle;
                \path[draw=FLZstar,fill=FLZlightred,line width=1.3pt]
                    (0,0) .. controls (.40,.40) and (.50,-.26) .. (0,0);
            \end{scope}
        }
        \fill[FLZstar] (0,0) circle [radius=.078cm];
    \end{scope}
}

\begin{scope}[shift={(0,0.45)}]
    \coordinate (heartNorth) at (0,0.60);
    \coordinate (heartSouth) at (0,-1.25);

    \path[fill=FLZlightred, draw=FLZred, line width=1pt, line join=round]
        (heartNorth)
        .. controls (-0.95,1.45) and (-2.20,1.15) .. (-2.20,0.30)
        .. controls (-2.20,-0.45) and (-0.85,-0.90) .. (heartSouth)
        .. controls (0.85,-0.90) and (2.20,-0.45) .. (2.20,0.30)
        .. controls (2.20,1.15) and (0.95,1.45) .. (heartNorth)
        -- cycle;

    \node[text=FLZred, align=center, font=\small] (flz) at (0,-0.05)
        {local \bfseries $\log D$--$\log Q$\\[2pt]
         relation \textcolor{FLZbody}{\eqref{FLZ-logD-logQ}}};
\end{scope}

\coordinate (railL) at (-3.53,2.97);
\coordinate (railQ) at (-2.75,2.97);
\coordinate (railC) at (0,2.97);
\coordinate (railD) at (2.75,2.97);
\coordinate (railR) at (3.53,2.97);

\draw[network,dashed] (railL) -- (railQ);
\draw[network] (railQ) -- (railR);
\draw[network] (Q.south) -- (railQ);
\draw[network] (D.south) -- (railD);
\fill[black!72] (railQ) circle (1.05pt);
\fill[black!72] (railD) circle (1.05pt);
\draw[heartarrow,shorten >=1pt] (railC) -- (heartNorth);

\node[key, minimum width=3.60cm] (info) at (0,-2.16)
    {\bfseries Spectral information\\
     Section \ref{sec:answers}};

\draw[heartarrow,shorten <=1pt] (heartSouth) -- (info.north);
\draw[faintarrow,dashed,shorten <=1pt]
    (alg-east) -- (info.west);
\draw[faintarrow,shorten <=1pt]
    (integ-west) -- (info.east);

\node[output]
    (sums) at (-3.20,-5.36)
    {\mbox{Spectral sums $G^{(s)}$}\\[4pt]
     {small-$\lambda$ expansion}};

\node[output]
    (wkb) at (3.20,-5.36)
    {\mbox{Quantization/WKB $\lambda_n$ $(n\gg1)$}\\[4pt]
     {large-$\lambda$ expansion}};

\coordinate (branch) at (0,-3.28);
\draw[network] (info.south) -- (branch);
\draw[arrow] (branch) -- (sums.north);
\draw[arrow] (branch) -- (wkb.north);

\end{tikzpicture}
}
\caption{Schematic overview of the FLZ approach. The integral and local relations connect the Baxter $Q$-functions to the spectral determinant $D(\lambda)$ of the complete meson spectrum. The local relation, enclosed in a heart-shaped frame, lies at the heart of the FLZ approach and provides the main tool for extracting spectral sums and the large-$n$ WKB expansion. The dashed ornament represents the complementary algebraic relation distinguishing the two spectral families in the conventional FLZ construction. Its extension to nonzero $\theta$ is not established here.}
\label{fig:FLZ-approach}
\end{figure}

The background field breaks reflection parity at fixed $\theta$, but the ordered spectrum can still be organized into even- and odd-indexed families. The FLZ relations found below connect the Baxter functions to the spectral determinant $D(\lambda)$ of the complete meson spectrum. Its small- and large-$\lambda$ expansions yield exact spectral sums and the perturbative part of the $1/n$ expansion for the eigenvalues, respectively. A schematic overview of FLZ integrability is presented in Fig. \ref{fig:FLZ-approach}.

\subsection{Fourier representation}\label{sec:FLZ-Fourier}
Following the FLZ approach \cite{Fateev:2009jf,Litvinov:2024riz}, we introduce the rapidity variable $t=\frac{1}{2}\log\frac{x}{1-x}$ and define the Fourier transform of the meson wavefunction by
\begin{equation}\label{Fourier-def}
\begin{aligned}
    &\Psi(\nu)\equiv\mathcal{F}[\phi(x)]=\int_0^1\limits\frac{ d x}{2x(1-x)}\left(\frac{x}{1-x}\right)^{-\frac{i\nu}{2}}\phi(x)\ ,\\
    &\phi(x)\equiv\mathcal{F}^{-1}[\Psi(\nu)]=\int_{-\infty}^{\infty}\limits\frac{ d\nu}{2\pi}e^{i\nu \,t(x)}\Psi(\nu)=\int_{-\infty}^{\infty}\limits\frac{ d\nu}{2\pi}\left(\frac{x}{1-x}\right)^{\frac{i\nu}{2}}\Psi(\nu)\ .
\end{aligned}
\end{equation}
Multiplying the original bound-state equation \eqref{tHooft-with-tHeta-gamma} by $\frac{2}{\pi}x(1-x)$ and applying the Fourier transform \eqref{Fourier-def}, we obtain the equation on $\Psi(\nu)$:
\begin{equation}\label{FLZ-Fourier-equation}
    \left(\frac{2\alpha}{\pi}+\nu\coth\frac{\pi\nu}{2}-\frac{\theta}{\pi}\nu\right)\Psi(\nu)=\lambda\int_{-\infty}^{\infty}\limits d\nu'\,\frac{\pi(\nu-\nu')}{2\sinh\frac{\pi(\nu-\nu')}{2}}\Psi(\nu')-\frac{\gamma}{8}\frac{\nu}{\sinh\frac{\pi\nu}{2}}\int_{-\infty}^{\infty}\limits d\nu'\,\frac{\nu'}{\sinh\frac{\pi\nu'}{2}}\Psi(\nu')\ .
\end{equation}
For comparison with theories containing a dynamical Abelian gauge field, we retain the additional term proportional to $\gamma$. The non-dynamical background considered in this paper corresponds to $\gamma=0$. In the dynamical case, $\theta$ denotes the effective parameter entering the bound-state equation and need not coincide with the microscopic theta angle.

As in the undeformed 't Hooft model \cite{Litvinov:2024riz}, the bound-state equation and the endpoint behavior \eqref{endpoint-behavior} of the meson wavefunction imply that $\Psi(\nu)$ is smooth on the real axis and decays as $|\nu|\to\infty$. Its meromorphic continuation has possible poles at
\begin{equation}\label{FLZ-Psi-poles}
    \nu= i\nu_k^*(\alpha,\theta)+2ir\ ,\qquad
    \nu=-i\nu_k^*(\alpha,-\theta)-2ir\ ,
\end{equation}
where $r\in\mathbb{Z}_{\geq0}$ and $i\nu_k^*(\alpha,\theta)$ are the roots in the upper half-plane of the transcendental equation
\begin{equation}\label{FLZ-Psi-roots}
    \frac{2\alpha}{\pi}+\nu\coth\frac{\pi\nu}{2}-\frac{\theta}{\pi}\nu=0\ .
\end{equation}
At $\theta=0$, the roots lie on the imaginary axis and the poles occur in symmetric pairs. For nonzero $\theta$, the roots generally move off the imaginary axis. The lower-half-plane poles at $\theta$ are obtained from the upper-half-plane poles at $-\theta$ by the reflection $\nu\mapsto-\nu$. The possible pole locations are independent of $\gamma$, although their residues may depend on it.

With the phase convention \eqref{symmetry-x}, the Fourier-transformed wavefunctions satisfy
\begin{equation}
    \Psi_n(-\nu|\theta)=(-1)^n\Psi_n(\nu|-\theta)\ .
\end{equation}
At $\theta=0$, it reduces to the usual parity property, whereas for nonzero $\theta$ it does not imply a separation of the spectrum into even and odd sectors.

In addition, regularity of $\Psi(\nu)$ at $\nu=\pm2i$ imposes the condition
\begin{equation}\label{FLZ-Psi-quantization}
    \Psi_n(2i)=\Psi_n(-2i)=\frac{\gamma}{8}\int_{-\infty}^{\infty}\limits d\nu'\,\frac{\nu'}{\sinh\frac{\pi\nu'}{2}}\Psi_n(\nu')\ .
\end{equation}
This follows by matching the residues of \eqref{FLZ-Fourier-equation} at these points. For $\gamma=0$, corresponding to our model with a non-dynamical background field, it reduces to $\Psi_n(\pm2i)=0$. The nonzero-$\gamma$ condition is analogous to the one encountered in the FLZ treatment of Ising field theory \cite{Litvinov:2025geb} and scalar QCD$_2$ \cite{Meshcheriakov:2025lsx}.
\subsection{Baxter \texorpdfstring{$Q$}{}-functions and TQ equation}\label{sec:FLZ-Q}
Following the FLZ construction \cite{Fateev:2009jf,Litvinov:2024riz,Artemev:2025cev,Litvinov:2025geb,Meshcheriakov:2025lsx}, we introduce the Baxter $Q$-function
\begin{equation}\label{FLZ-Q-f-definition}
    Q(\nu|\lambda)\equiv \sinh\frac{\pi\nu}{2}f(\nu)\Psi(\nu|\lambda)\ ,\qquad f(\nu)\equiv\frac{2\alpha}{\pi}+\nu\coth\frac{\pi\nu}{2}-\frac{\theta}{\pi}\nu\ .
\end{equation}

Normalizability of the meson wavefunction $\phi(x)$, together with the bound-state equation, implies the following properties of $Q(\nu)$:
\begin{enumerate}
    \item $Q(\nu)$ is analytic in the strip $|\mathrm{Im}\,\nu|\leq 2$. The zeros of $f(\nu)$ cancel the corresponding unshifted poles of $\Psi(\nu)$ ($r=0$ in \eqref{FLZ-Psi-poles}), whereas the poles generated by shifts of $2i$ generally remain outside this strip.
    \item $Q(\nu)$ grows slower than any exponential as $|\mathrm{Re}\,\nu|\to\infty$, namely
    \begin{equation}\label{FLZ-Q-asymptotics}
        Q(\nu)=\mathcal O\left(e^{\epsilon\,|\mathrm{Re}\,\nu|}\right)\ , \qquad |\mathrm{Re}\,\nu|\to\infty\ , \qquad \forall\,\epsilon>0\ .
    \end{equation}
    \item The quantization conditions follow from regularity of $\Psi(\nu)$ at $\nu=0$ and from \eqref{FLZ-Psi-quantization}:
    \begin{equation}\label{FLZ-Q-quantization}
        Q(0)=0\ ,\qquad Q(2i)=-Q(-2i)=-\frac{i\gamma}{4}\int_{-\infty}^{\infty}\limits d\nu'\,\frac{\nu'}{\sinh\frac{\pi\nu'}{2}}\frac{Q(\nu')}{\sinh\frac{\pi\nu'}{2}\,f(\nu')}\ .
    \end{equation}
\end{enumerate}
For the non-dynamical background field considered here, $\gamma=0$, and \eqref{FLZ-Q-quantization} reduces to $Q(0)=Q(\pm2i)=0$. 

The analytic continuation of \eqref{FLZ-Fourier-equation} leads to the second-order finite-difference equation
\begin{equation}\label{FLZ-TQ}
    Q(\nu+2i)+Q(\nu-2i)-2Q(\nu)=-\frac{4\pi\lambda}{f(\nu)}Q(\nu)=-\frac{2z_\theta}{\nu+\alpha x_\theta}Q(\nu)\ ,
\end{equation}
where
\begin{equation}\label{FLZ-x-z}
\begin{aligned}
    x&=\frac{2}{\pi}\tanh\frac{\pi\nu}{2}\ ,
    &\qquad
    z&=2\pi\lambda\tanh\frac{\pi\nu}{2}\ ,
    \\
    x_\theta&=\frac{x}{1-\frac{\theta}{2}x}\ ,
    &
    z_\theta&=\frac{z}{1-\frac{\theta}{2}x}\ .
\end{aligned}
\end{equation}
Equation \eqref{FLZ-TQ} is a Baxter-type TQ relation, familiar from quantum integrable systems \cite{Baxter:1972hz}.

The appearance of such a relation in the 't Hooft model was first discovered by Fateev, Lukyanov and Zamolodchikov \cite{Fateev:2009jf} for the special case $\alpha=\theta=0$. The approach was subsequently developed for general quark mass parameters \cite{Litvinov:2024riz,Artemev:2025cev,Ambrosino:2023dik} and extended to other models and settings \cite{Litvinov:2025geb,Meshcheriakov:2025lsx,Ambrosino:2024prz,Vegh:2023snc,Betzios:2026btz}. It provides an integrable formulation of the meson spectral problem, in which the original nonlocal integral equation is replaced by a finite-difference equation supplemented by analyticity and quantization conditions.

The background-field deformation preserves this structure: it changes the coefficient of the Baxter equation but leaves its finite-difference form unchanged. Moreover, after introducing $Q(\nu)$, the term proportional to $\gamma$ becomes linear in $\nu$ and is therefore annihilated by the second-order difference operator. The same TQ equation thus applies for $\gamma=0$ and $\gamma\ne0$, with the two cases distinguished by their physical quantization conditions.

To construct solutions for generic $\lambda$, we retain the analyticity and growth conditions above but relax the physical quantization conditions \eqref{FLZ-Q-quantization}. In this class, the TQ equation \eqref{FLZ-TQ} is equivalent to the inhomogeneous integral equation
\begin{equation}\label{FLZ-Q-integral-equation}
    \frac{Q(\nu)}{\sinh\frac{\pi\nu}{2}}-\lambda\int_{-\infty}^{\infty}\limits d\nu'\,\frac{\pi(\nu-\nu')}{2\sinh\frac{\pi(\nu-\nu')}{2}}\frac{Q(\nu')}{\sinh\frac{\pi\nu'}{2}\,f(\nu')}=\frac{Q(0)}{\sinh\frac{\pi\nu}{2}}+\frac{Q(2i)-Q(-2i)}{4i}\frac{\nu}{\sinh\frac{\pi\nu}{2}}\ .
\end{equation}
Following \cite{Fateev:2009jf,Litvinov:2024riz}, we use the two independent source terms on the right-hand side to define a distinguished pair of Baxter functions $Q_\pm(\nu|\alpha,\theta,\lambda)$, corresponding to the choices\footnote{For the solution associated with the singular source $e_-$, the integral in \eqref{FLZ-Q-integral-equation} is understood in the Cauchy principal-value sense at $\nu'=0$.}
\begin{equation}\label{FLZ-Q-inhomogeneous}
    e_+(\nu)=\frac{\nu}{\sinh\frac{\pi\nu}{2}}\ , \qquad e_-(\nu)=\frac{1}{\sinh\frac{\pi\nu}{2}}\ .
\end{equation}
Equivalently, these solutions satisfy the normalization conditions
\begin{equation}\label{normalization-conditions}
\begin{aligned}
    Q_+(0|\alpha,\theta,\lambda)&=0\ ,
    &\qquad
    Q_+(2i|\alpha,\theta,\lambda)-Q_+(-2i|\alpha,\theta,\lambda)&=4i\ ,
    \\
    Q_-(0|\alpha,\theta,\lambda)&=1\ ,
    &
    Q_-(2i|\alpha,\theta,\lambda)-Q_-(-2i|\alpha,\theta,\lambda)&=0\ .
\end{aligned}
\end{equation}
In particular, at $\lambda=0$,
\begin{equation}\label{FLZ-Q-zero}
    Q_+(\nu|0)=\nu\ , \qquad Q_-(\nu|0)=1\ .
\end{equation}
The combined reflection $(\nu,\theta)\mapsto(-\nu,-\theta)$ implies
\begin{equation}\label{FLZ-Q-symmetry}
    Q_\pm(-\nu|\alpha,\theta,\lambda)=\mp Q_\pm(\nu|\alpha,-\theta,\lambda)\ .
\end{equation}
At $\theta=0$, $Q_+$ and $Q_-$ are respectively odd and even functions of $\nu$ \cite{Litvinov:2024riz}. At nonzero $\theta$, the signs label the two source normalizations \eqref{FLZ-Q-inhomogeneous}; they do not by themselves identify the even- and odd-indexed subsequences of the physical spectrum.

Another important property of the Baxter functions is the constancy of their quantum Wronskian,
\begin{equation}\label{quantum-Wronskian}
    W(\nu|\lambda)\equiv Q_+(\nu+i|\lambda)Q_-(\nu-i|\lambda)-Q_+(\nu-i|\lambda)Q_-(\nu+i|\lambda)\ .
\end{equation}
It follows directly from the TQ equation \eqref{FLZ-TQ} that the quantum Wronskian is a $2i$-periodic function,
\begin{equation}
    W(\nu+2i|\lambda)=W(\nu|\lambda)\ .
\end{equation}
Together with the analyticity and subexponential growth of the Baxter functions, this implies that $W(\nu|\lambda)$ is independent of $\nu$. Its value is fixed by the normalization conditions \eqref{normalization-conditions},
\begin{equation}\label{quantum-Wronskian-constant}
    W(\nu|\lambda)=\frac{1}{2}\Big(W(i|\lambda)+W(-i|\lambda)\Big)=2i\ .
\end{equation}

The construction of the small- and large-$\lambda$ expansions of $Q_\pm$ requires a careful analysis of their analytic structure and the cancellation of apparent singularities. The details of this procedure are presented in Appendix \ref{app:Baxter-Q}.
\subsection{Spectral determinant}\label{sec:FLZ-determinants}
An important difference between the present model and previous applications of the FLZ approach concerns the organization of the spectrum. In the ordinary 't Hooft model, $x$-space parity allows one to separate the meson states into two sectors, with corresponding spectral determinants $D_\pm(\lambda)$ \cite{Fateev:2009jf,Litvinov:2024riz}. Remarkably, even for unequal quark masses, where $x \leftrightarrow 1-x$ is no longer a symmetry, the endpoint properties of the wavefunctions still allow one to distinguish two alternating families of eigenvalues \cite{Artemev:2025cev}.

In the presence of the background field, the relative phase $\varphi_n$ between the two endpoint integrals is no longer restricted to $0$ or $\pi$, but depends on $\theta$ and on the excitation number $n$, as discussed in Section \ref{sec:symmetry}. This changes the interpretation of the two spectral families, but does not prevent one from defining $D_+$ and $D_-$ through the even- and odd-indexed eigenvalues. The difficulty is instead to obtain FLZ relations that resolve the two factors separately. The relations established below concern their product, and we therefore work with the determinant $D=D_+D_-$ of the complete meson spectrum.

Let $\lambda_n$, $n=0,1,2,\ldots$, denote the eigenvalues of the bound-state equation, ordered increasingly. We define the spectral determinant of the complete meson spectrum by the regularized infinite product
\begin{equation}\label{FLZ-spectral-determinant}
    D(\lambda)\equiv\left(\frac{8\pi}{e}\right)^{2\lambda/\kappa_\theta}\prod_{n=0}^{\infty}\left(1-\frac{\lambda}{\lambda_n}\right)\exp\left[\frac{\lambda}{\kappa_\theta(\lfloor n/2\rfloor+1)}\right]\ ,\qquad\kappa_\theta=1-\frac{\theta^2}{\pi^2}\ .
\end{equation}
Here $\lfloor n/2\rfloor$ denotes the integer part of $n/2$. The exponential factors ensure convergence. Grouping the factors with even and odd $n$, and assigning half of the overall exponential prefactor to each group, defines $D_\pm(\lambda)$ and gives $D(\lambda)=D_+(\lambda)D_-(\lambda)$ for arbitrary $\theta$. At $\theta=0$, this normalization reproduces the convention of \cite{Litvinov:2024riz}.

The small-$\lambda$ expansion of the spectral determinant generates the spectral sums,
\begin{equation}\label{FLZ-D-small-lambda}
    D(\lambda)=\left(\frac{8\pi}{e}\right)^{\frac{2\lambda}{\kappa_\theta}}\exp\left[-\sum_{s=1}^{\infty}\frac{G^{(s)}(\alpha,\theta)}{s}\lambda^s\right]\ .
\end{equation}
where for $s\in\mathbb{N}$
\begin{equation}\label{spectral-sums}
    G^{(s)}(\alpha,\theta)\equiv\sum_{n=0}^{\infty}\left[\frac{1}{\lambda_n^s}-\frac{\delta_{s,1}}{\kappa_\theta(\lfloor n/2\rfloor+1)}\right]\ .
\end{equation}
In particular, the regularization is required only for the first spectral sum, while all higher spectral sums converge without regularization. Note that due to \eqref{mesons-theta-even}, the spectral sums are even functions in $\theta$.

At large negative $\lambda$, the complementary asymptotic expansion of the spectral determinant takes the following form
\begin{equation}\label{FLZ-D-large-lambda}
    D(\lambda)=d(\alpha,\theta)\left(\frac{8\pi e^{-2+\gamma_{E}}}{\kappa_\theta}\right)^{\frac{2\lambda}{\kappa_\theta}}(-\lambda)^{\frac{2\lambda}{\kappa_\theta}-\frac{1+\ell_\theta^2}{4}}\exp\left[\sum_{k=0}^{\infty}\frac{F^{(k)}(L\,|\,\alpha,\theta)}{\lambda^k}\right]\ ,
\end{equation}
where $\ell_\theta=\frac{1}{\pi}\log\frac{\pi+\theta}{\pi-\theta}$. The equality is understood in the sense of an asymptotic expansion as $\lambda\to-\infty$. The coefficients $F^{(k)}(L\,|\,\alpha,\theta)$ are polynomials in $L=\log(-2\pi\lambda)+\gamma_{E}$, while the normalization constant $d(\alpha,\theta)$ is independent of $\lambda$. We absorb the $L$-independent part of $F^{(0)}$ into $d$. The coefficients $F^{(k)}$ will be obtained from the large-$\lambda$ expansion of the Baxter functions.

For completeness consider also the projector term in \eqref{FLZ-Fourier-equation}, that would appear in the approximate description of dynamical $U(1)$ case (see appendix \ref{app:dynamicalU1}). Let $\mathcal{D}(\lambda)$ be the spectral determinant defined by \eqref{FLZ-spectral-determinant} with the eigenvalues taken at nonzero $\gamma$. As in the Ising field theory and scalar $\mathrm{QCD}_2$ \cite{Litvinov:2025geb,Meshcheriakov:2025lsx}, the rank-one structure of the perturbation allows one to express $\mathcal{D}(\lambda)$ in terms of the Baxter functions of the $\gamma=0$ theory. Using \eqref{FLZ-Q-inhomogeneous}, one finds
\begin{equation}\label{spectral-determinant-gamma}
    \mathcal{D}(\lambda)=D(\lambda)\frac{\mathcal N_\gamma(\lambda)}{\mathcal N_\gamma(0)}\ , \qquad \mathcal N_\gamma(\lambda)=1+\frac{\gamma}{2\pi^2\lambda}\left(Q_+'(0|\lambda)-1\right)\ .
\end{equation}
The value $\mathcal N_\gamma(0)$ is defined by continuity at $\lambda=0$ and ensures the normalization $\mathcal{D}(0)=1$. While at $\theta=0$ the projector term affects only the even sector, no such restriction holds in the presence of the background field.
\subsection{Relations between spectral determinant and Baxter \texorpdfstring{$Q$}{}-functions}\label{sec:FLZ-DQ-relations}
The FLZ approach provides a powerful analytic framework for determining the spectrum through exact relations between spectral determinants and solutions of the Baxter equation \cite{Fateev:2009jf,Litvinov:2024riz,Artemev:2025cev,Litvinov:2025geb,Meshcheriakov:2025lsx}. These relations take three complementary forms: algebraic identities connecting ratios of determinants to special values of the $Q$-functions; integral identities obtained from the resolvent; and local $\log D$--$\log Q$ relations expressing logarithmic derivatives of the determinants through the Baxter functions and their derivatives at distinguished points. The local relations lie at the heart of the approach: they translate local information about the Baxter functions into global spectral data, yielding exact spectral sums and the large-$n$ WKB expansion from the small- and large-$\lambda$ expansions of the $Q$-functions, respectively.

The mathematical status of these relations long remained an important open question. The integral identities were derived in the original FLZ work \cite{Fateev:2009jf} using a resolvent expansion. This construction fits into the general theory of integrable integral operators \cite{Its:1990MPhysB,Tracy:1993ah}, and the same argument extends naturally to related spectral problems. The situation was more subtle for the other two classes. Although several arguments supporting the algebraic relations were presented in both the original work and subsequent studies, a complete proof remained elusive. The local $\log D$--$\log Q$ relations, in turn, remained highly nontrivial conjectures, despite their success in reproducing spectral data. More recently, independent nonperturbative analyses \cite{Litvinov:2026axc,Boldis:2026eiv} clarified the operator mechanism underlying these identities, providing a systematic framework for their derivation and extension.

The background-field deformation considered here provides a further test of the FLZ approach, beyond the cases directly covered by \cite{Litvinov:2026axc,Boldis:2026eiv}. We derive one integral identity and, more importantly, one local $\log D$--$\log Q$ relation for the spectral determinant $D(\lambda)$ of the complete spectrum, showing that the central FLZ mechanism survives the deformation. The remaining question is how to distinguish the even- and odd-indexed spectral families within the Baxter construction. This unresolved separation limits both the integral and local relations to the full determinant and leaves the complementary algebraic identities open.
\paragraph{Integral relation.} 
We set $\gamma=0$ and first derive the integral relation from the resolvent of the Fourier-space equation \cite{Litvinov:2026axc}. Introduce
\begin{equation}
    M_\theta(\nu)\equiv \coth\frac{\pi\nu}{2}-\frac{\theta}{\pi}\ , \qquad f(\nu)=\frac{2\alpha}{\pi}+\nu M_\theta(\nu)\ .
\end{equation}
The key observation is that the integral kernel satisfies
\begin{equation}\label{FLZ-kernel-identity}
\begin{aligned}
    \frac{\pi(\nu-\nu')}{2\sinh\frac{\pi(\nu-\nu')}{2}}=-\frac{\pi}{2}\frac{e_+(\nu)e_-(\nu')-e_-(\nu)e_+(\nu')}{M_\theta(\nu)-M_\theta(\nu')}\ .
\end{aligned}
\end{equation}
Here $e_\pm(\nu)$ are the source functions introduced in \eqref{FLZ-Q-inhomogeneous}. Since the $\theta$-dependent contribution to $M_\theta(\nu)$ is constant, it drops out of the difference in the denominator on the right-hand side.

Let $K$ denote the integral operator with kernel \eqref{FLZ-kernel-identity}, and write the Fourier-space operator as $\mathcal H_\lambda=f-\lambda K$. Equation \eqref{FLZ-kernel-identity} then implies
\begin{equation}\label{FLZ-rank-two-commutator}
    [M_\theta,\mathcal H_\lambda]=\frac{\pi\lambda}{2}\Big(|e_+\rangle\langle e_-|-|e_-\rangle\langle e_+|\Big)\ .
\end{equation}
The commutator thus retains the same rank-two structure as in the undeformed theory. This property is crucial: it allows the resolvent kernel to be expressed directly in terms of the Baxter functions $Q_\pm$ introduced in the previous subsection.

The rank-two commutator \eqref{FLZ-rank-two-commutator} determines the regular part of the resolvent $\mathcal R_\lambda=\mathcal H_\lambda^{-1}$. Indeed, writing $\mathcal R_\lambda=f^{-1}+R_{\mathrm{reg}}$, we obtain
\begin{equation}\label{FLZ-resolvent-kernel}
\begin{aligned}
    R_{\mathrm{reg}}(\nu,\nu')=-\frac{\pi\lambda}{2}\frac{\Psi_+(\nu)\Psi_-(\nu')-\Psi_-(\nu)\Psi_+(\nu')}{M_\theta(\nu)-M_\theta(\nu')}\ ,
\end{aligned}
\end{equation}
where $\Psi_\pm(\nu)=Q_\pm(\nu)/ [\sinh(\pi\nu/2)f(\nu)]$. Taking the diagonal limit and using the trace identity for the spectral determinant, we arrive at
\begin{equation}\label{FLZ-DQ-integral}
\begin{aligned}
    \partial_\lambda\log D(\lambda)=\mathcal C_\theta-\int_{-\infty}^{\infty}\limits d\nu\left[\frac{Q_-(\nu)\partial_\nu Q_+(\nu)-Q_+(\nu)\partial_\nu Q_-(\nu)}{f(\nu)}-\frac{1}{\nu\coth\frac{\pi\nu}{2}-\frac{\theta}{\pi}\nu}\right]\ ,
\end{aligned}
\end{equation}
where
\begin{equation}\label{FLZ-integral-constant}
    \mathcal C_\theta=\frac{2}{\kappa_\theta}\left[1-\frac{1}{2}\log\kappa_\theta-\frac{\theta\ell_\theta}{2}+\mathrm{Re}\,\psi\left(\frac{1}{2}+\frac{i\ell_\theta}{2}\right)-\psi\left(\frac{1}{2}\right)\right]\ .
\end{equation}
Here $\psi(z)$ is the digamma function. The subtraction in \eqref{FLZ-DQ-integral} corresponds to the reference point $\alpha=\lambda=0$ at fixed $\theta$ and removes the ultraviolet divergence separately at both ends of the integration contour. The finite constant \eqref{FLZ-integral-constant} is fixed by matching this regularization to the normalization of the spectral determinant \eqref{FLZ-spectral-determinant}. It is independent of $\alpha$ and satisfies $\mathcal C_0=2$, thus reproducing the integral relation of the undeformed theory \cite{Fateev:2009jf,Litvinov:2024riz}.
\paragraph{Local $\log D$--$\log Q$ relation.}
The integral identity \eqref{FLZ-DQ-integral} provides a systematic way to compute spectral sums \eqref{spectral-sums}, but the resulting integrals become increasingly cumbersome at higher orders in $\lambda$. Extracting large-$\lambda$ asymptotics from this identity is also less direct \cite{Litvinov:2024riz}. The local relation avoids these integrals by expressing $\partial_\lambda\log D$ through the Baxter functions at a finite number of distinguished points.

For nonzero $\theta$, the points $\nu=\pm i$ entering the local $\log D$--$\log Q$ relations of the undeformed theory \cite{Fateev:2009jf,Litvinov:2024riz} are replaced by the zeros of $M_\theta(\nu)$ in the strip $|\mathrm{Im}\,\nu|\leq 2$,
\begin{equation}\label{FLZ-special-points}
    \nu_\pm^*=\ell_\theta\pm i\ , \qquad M_\theta(\nu_\pm^*)=0\ .
\end{equation}
These are precisely the points at which the auxiliary functions $x_\theta$ and $z_\theta$ \eqref{FLZ-x-z} develop poles.

To formulate the local $\log D$--$\log Q$ relation, we introduce a special basis $\bm Q_\pm(\nu|\lambda)$ as linear combinations of $Q_\pm(\nu|\lambda)$. The nonvanishing quantum Wronskian, $W=2i$ \eqref{quantum-Wronskian-constant}, ensures that this basis is uniquely determined by the following conditions at $\nu_\pm^*$:
\begin{equation}\label{FLZ-bold-Q-normalization}
    \mathbf{Q}_+(\nu_\pm^*|\lambda)=\nu_\pm^*\ , \qquad \mathbf{Q}_-(\nu_\pm^*|\lambda)=1\ .
\end{equation}

Explicitly, the corresponding change of basis is given by
\begin{equation}\label{FLZ-bold-Q-transformation}
\begin{aligned}
    \mathbf{Q}_+(\nu)&=\frac{1}{2i}\Big[\left(\nu_+^*Q_-(\nu_-^*)-\nu_-^*Q_-(\nu_+^*)\right)Q_+(\nu)-\left(\nu_+^*Q_+(\nu_-^*)-\nu_-^*Q_+(\nu_+^*)\right)Q_-(\nu)\Big]\ ,
    \\
    \mathbf{Q}_-(\nu)&=\frac{1}{2i}\Big[\left(Q_+(\nu_+^*)-Q_+(\nu_-^*)\right)Q_-(\nu)-\left(Q_-(\nu_+^*)-Q_-(\nu_-^*)\right)Q_+(\nu)\Big]\ .
\end{aligned}
\end{equation}
This transformation is unimodular, so that the quantum
Wronskian of $\mathbf{Q}_\pm$ remains equal to $2i$.

In terms of the normalized Baxter functions $\mathbf{Q}_\pm$, the local $\log D$--$\log Q$ relation generalizes to nonzero $\theta$ as follows:\footnote{Using the normalization conditions \eqref{FLZ-bold-Q-normalization}, one can equivalently write this relation in a form closer to that of \cite{Fateev:2009jf,Litvinov:2024riz},
\begin{equation*}
\begin{aligned}
    \partial_\lambda\log D(\lambda)+\mathcal B(\alpha,\theta)=\frac{2}{\kappa_\theta}\Big(\nu_+^*\partial_\nu\log\mathbf{Q}_+(\nu)-\nu_-^*\partial_\nu\log\mathbf{Q}_-(\nu)\Big)\Big|_{\nu=\nu_+^*}-\frac{2i\alpha}{\pi^2\kappa_\theta\lambda}\partial_\nu\log\mathbf{Q}_-(\nu)\Big|_{\nu=\nu_-^*}^{\nu=\nu_+^*}\ .
\end{aligned}
\end{equation*}}
\begin{equation}\label{FLZ-logD-logQ}
    \partial_\lambda\log D(\lambda)+\mathcal B(\alpha,\theta)=\frac{2}{\kappa_\theta}\left[\mathbf{Q}_+'(\nu_+^*)-\nu_-^*\mathbf{Q}_-'(\nu_+^*)-\frac{i\alpha}{\pi^2\lambda}\Big(\mathbf{Q}_-'(\nu_+^*)-\mathbf{Q}_-'(\nu_-^*)\Big)\right]\ .
\end{equation} 
Here the prime denotes differentiation with respect to $\nu$. The apparent singularity at $\lambda=0$ is removable, since $\mathbf{Q}_-(\nu|0)=1$. With the normalization of the spectral determinant adopted in \eqref{FLZ-spectral-determinant}, the $\lambda$-independent term $\mathcal B(\alpha,\theta)$ is given by
\begin{equation}\label{FLZ-local-constant}
    \mathcal B(\alpha,\theta)=\frac{2}{\kappa_\theta}-\mathcal C_\theta +\frac{4\alpha}{\pi^2}\mathtt{j}_2(\alpha,\theta)-\frac{\alpha}{\kappa_\theta}\mathtt{u}_1(\alpha,\theta)\ ,
\end{equation}
where $\mathcal C_\theta$, $\mathtt{j}_2(\alpha,\theta)$ and $\mathtt{u}_1(\alpha,\theta)$ are defined in \eqref{FLZ-integral-constant}, \eqref{j-int-def} and \eqref{deformed-u-integrals}, respectively. The derivation of \eqref{FLZ-logD-logQ} is given in Appendix \ref{app:logD-logQ-proof}. The kinematical relation \eqref{spectral-determinant-gamma} immediately extends \eqref{FLZ-logD-logQ} to the spectral problem with the projector term, with an additional contribution $\partial_\lambda\log\mathcal N_\gamma(\lambda)$ on the right-hand side.

The asymmetry between $\nu_+^*$ and $\nu_-^*$ in \eqref{FLZ-logD-logQ} is only apparent. By virtue of the quantum Wronskian identity \eqref{quantum-Wronskian-constant}, the local relation can be cast into a symmetric form
\begin{equation}\label{FLZ-logD-logQ-symmetric}
\begin{aligned}
    &\partial_\lambda\log D(\lambda)+\mathcal B(\alpha,\theta)=\frac{1}{\kappa_\theta}\Big[
    Q_+'(\nu_+^*)Q_-(\nu_-^*)+Q_+'(\nu_-^*)Q_-(\nu_+^*)-
    \\
    &-Q_-'(\nu_+^*)Q_+(\nu_-^*)-Q_-'(\nu_-^*)Q_+(\nu_+^*)+
    \frac{\alpha}{\pi^2\lambda}\left(\Delta Q_+'\Delta Q_--\Delta Q_-'\Delta Q_+\right)\Big]\ ,
\end{aligned}
\end{equation}
where $\Delta Q_\pm\equiv Q_\pm(\nu_+^*)-Q_\pm(\nu_-^*)$ and similarly for their derivatives. In this representation, the invariance of the spectral determinant under $\theta\to-\theta$ is manifest by virtue of \eqref{FLZ-Q-symmetry}.

At $\theta=0$, the change of basis \eqref{FLZ-bold-Q-transformation} becomes diagonal, so that the logarithmic derivatives of $\mathbf{Q}_\pm$ and $Q_\pm$ coincide. Taking into account that
\begin{equation}
    \mathcal B(\alpha,0)=\alpha\left[\frac{14\zeta(3)}{\pi^2}-\mathtt{u}_1(\alpha)-\alpha\mathtt{u}_3(\alpha)\right]\ ,
\end{equation}
one recovers from \eqref{FLZ-logD-logQ} the sum of the two $\log D$--$\log Q$ relations of \cite{Litvinov:2024riz}.

Thus, the present relation extends the combination governing $\log(D_+D_-)$ to nonzero $\theta$. A complementary relation governing $\log(D_+/D_-)$, which would resolve the two spectral families separately, remains to be established.
\subsection{Analytical results}\label{sec:answers}
We now present explicit analytical results for the spectral sums and the large-$n$ WKB expansion. These follow from the small- and large-$\lambda$ expansions of the Baxter $Q$-functions constructed in Appendix \ref{app:Baxter-Q}, combined with the local $\log D$--$\log Q$ relation \eqref{FLZ-logD-logQ}. Our WKB result determines the perturbative $1/n$ expansion of the eigenvalues; at order $1/n^2$ nonperturbative contributions appear, resolving which via FLZ integrability appears to not be possible. It would require other independent relations between spectral determinants and Baxter $Q$-functions.
\subsubsection{Spectral sums}
The Baxter functions of Appendix~\ref{app:small-lambda-Q} yield the spectral sums \eqref{spectral-sums} in the small-$\lambda$ expansion \eqref{FLZ-D-small-lambda}. To present the results in a compact form, we introduce the notation
\begin{equation}
    \kappa_\theta=1-\frac{\theta^2}{\pi^2}\ , \quad \ell_\theta=\frac{1}{\pi}\log\frac{\pi+\theta}{\pi-\theta}\ , \quad \rho_\theta=1+\ell_\theta^2-\frac{8\alpha}{\pi^2\kappa_\theta}\ ,
\end{equation}
and define a family of integrals
\begin{equation}\label{j-int-def}
    \mathtt{j}_n(\alpha,\theta)=\left(\frac{\pi}{2}\right)^n\fint\limits_{-\infty}^{\infty}ds\,\frac{\tanh^n s}{(1-\frac{\theta}{\pi}\tanh s)^n(\alpha+s\coth s-\frac{\theta}{\pi}s)\sinh^2s}\ ,\qquad n =0,1,2\dots\ .
\end{equation}
For $n\ge2$, these integrals converge absolutely. They can be expressed in terms of Hurwitz zeta-values and the deformed $\mathtt{u}$-integrals \eqref{deformed-u-integrals}, but the resulting expressions are less compact. Equation \eqref{j-int-def} immediately gives
\begin{equation}
    \mathtt{j}_n(\alpha,-\theta)=(-1)^n\mathtt{j}_n(\alpha,\theta)\ ,
\end{equation}
which makes the evenness of the sums in $\theta$ manifest. The first three read
\begin{equation}\label{spectral-sums-answer}
    \begin{aligned}
        G^{(1)}(\alpha,\theta)
        &=\frac{2}{\kappa_\theta}\log\frac{8\pi}{e}-\mathcal C_\theta-\frac{\alpha}{\kappa_\theta}\mathtt{u}_1(\alpha,\theta)\ ,
        \\
        G^{(2)}(\alpha,\theta)
        &=\frac{16\alpha^2}{\pi^4}\left(\mathtt{j}_2^2-2\mathtt{j}_4\right)+2\rho_\theta\mathtt{j}_2+\frac{2(1-\theta\ell_\theta-2\alpha)}{\kappa_\theta^2}+\frac{16\alpha}{3\kappa_\theta^3}\ ,
        \\
        G^{(3)}(\alpha,\theta)
        &=-\frac{64\alpha^3}{\pi^6}\left(\mathtt{j}_2^3+3\mathtt{j}_3^2-6\mathtt{j}_2\mathtt{j}_4+2\mathtt{j}_6\right)-\frac{12\alpha}{\pi^2}\rho_\theta\left(\mathtt{j}_2^2-2\mathtt{j}_4\right)+
        \\
        &+4\left[\ell_\theta\left(1+\ell_\theta^2\right)-\frac{12\ell_\theta\alpha}{\pi^2\kappa_\theta}+\frac{24\alpha^2 \theta}{\pi^4\kappa_\theta^2}\right]\mathtt{j}_3+
        \\
        &+\frac{8}{\kappa_\theta}\left[1+\frac{3\alpha(\theta\ell_\theta-1)}{\pi^2\kappa_\theta}+\frac{2\alpha^2(3\kappa_\theta-4)}{\pi^2\kappa_\theta^2}
        \right]\mathtt{j}_2+
        \\
        &+\frac{2}{9\kappa_\theta^3}\left(9\kappa_\theta\ell_\theta^2\pi^2+12\kappa_\theta\pi^2-12\ell_\theta^2\pi^2+18\theta\ell_\theta-16\pi^2-12\right)+
        \\
        &+\frac{2\alpha}{3\kappa_\theta^4}\left(3\kappa_\theta \theta\ell_\theta-9\kappa_\theta-6 \theta\ell_\theta+19\right)+\frac{4\alpha^2}{5\kappa_\theta^5}\left(5\kappa_\theta^2-20\kappa_\theta+16\right)\ .
    \end{aligned}
\end{equation}
We stress that the results \eqref{spectral-sums-answer} are nonperturbative in both $\alpha$ and $\theta$. For generic values of these parameters, the individual eigenvalues do not appear to admit closed-form expressions. Nevertheless, the FLZ integrability yields exact analytical expressions for their inverse-power sums over the entire spectrum. The existence of such explicitly calculable combinations of infinitely many levels is a particularly nontrivial feature of the approach.\footnote{This is reminiscent of the use of spectral integrals in SVZ sum rules \cite{Shifman:1978bx,Shifman:1978by}. The present sums, however, involve the eigenvalues alone, without current-dependent residues, and follow from exact spectral-determinant identities rather than an operator product expansion of current correlators.}

The FLZ procedure extends to spectral sums of arbitrary order; we restrict the explicit results to the first three because of the increasing complexity of the symbolic calculations in \textit{Wolfram Mathematica}. Their asymptotic behavior in several physically interesting regimes will be examined in Section \ref{sec:limiting-cases}.
\paragraph{$\theta=0$ case.}
In the absence of the background field, the $\mathtt{j}$-integrals reduce to combinations of zeta-values and the undeformed $\mathtt{u}$-integrals defined in \cite{Litvinov:2024riz}. By virtue of their reflection properties, $\mathtt{j}_{2n+1}=0$, while for the first few even integrals we have
\begin{equation}
    \begin{aligned}
        \mathtt{j}_2
        &=\frac{7\zeta(3)}{2}-\frac{\pi^2\alpha}{4}\mathtt{u}_3\ ,
        \\
        \mathtt{j}_4
        &=\frac{7\pi^2\zeta(3)}{12}-\frac{31\zeta(5)}{8}
        -\frac{\pi^4\alpha}{16}\left(\mathtt{u}_3-\mathtt{u}_5\right)\ ,
        \\
        \mathtt{j}_6
        &=\frac{161\pi^4\zeta(3)}{1440}-\frac{31\pi^2\zeta(5)}{24}+\frac{127\zeta(7)}{32}-\frac{\pi^6\alpha}{64}\left(\mathtt{u}_3-2\mathtt{u}_5+\mathtt{u}_7\right)\ .
    \end{aligned}
\end{equation}
Substituting these expressions and setting $\ell_\theta=0$ and $\kappa_\theta=1$, we recover precisely the sum of the even and odd spectral sums of \cite{Litvinov:2024riz}.
\paragraph{$\alpha=0$ case.}
The spectral sums simplify considerably at $\alpha=0$ with $\mathtt{j}_n=\mathtt{j}_n(0,\theta)$, even in the presence of the background field, 
\begin{equation}
    \begin{aligned}
        G^{(1)}(0,\theta)
        &=\frac{2}{\kappa_\theta}\log\frac{8\pi}{e}-\mathcal C_\theta\ ,
        \\
        G^{(2)}(0,\theta)
        &=2\left(1+\ell_\theta^2\right)\mathtt{j}_2+\frac{2(1-\theta\ell_\theta)}{\kappa_\theta^2}\ ,
        \\
        G^{(3)}(0,\theta)
        &=\frac{8}{\kappa_\theta}\mathtt{j}_2+4\ell_\theta\left(1+\ell_\theta^2\right)\mathtt{j}_3+\frac{2}{9\kappa_\theta^3}\left(9\kappa_\theta\ell_\theta^2\pi^2+12\kappa_\theta\pi^2-12\ell_\theta^2\pi^2+18\theta\ell_\theta-16\pi^2-12\right)\ .
    \end{aligned}
\end{equation}
\subsubsection{Large-\texorpdfstring{$n$}{} WKB expansion}
The coefficients $F^{(s)}(L|\alpha,\theta)$ entering the large-$\lambda$ expansion \eqref{FLZ-D-large-lambda} of the spectral determinant can be computed systematically using the asymptotic Baxter functions constructed in Appendix \ref{app:large-lambda-Q} and the local $\log D$--$\log Q$ relation \eqref{FLZ-logD-logQ}. Substituting the Baxter expansions into this relation and integrating term by term determines the expansion of $\log D$. Analytic continuation of the resulting asymptotic expansion to positive $\lambda$ yields a WKB quantization condition. Solving this condition order by order gives a systematic large-$n$ approximation to the meson spectrum, which is nonperturbative in terms of $(\alpha,\theta)$.

For example, the first two coefficients are
\begin{equation}\label{FLZ-WKB-F}
\begin{aligned}
    F^{(0)}(L|\alpha,\theta)={}&-\frac{\alpha}{\pi^2\kappa_\theta}\left(L^2+2(1-\gamma_{E}-\log2\pi+2i\,t_1(\alpha,\theta))L\right)\ ,
    \\
    F^{(1)}(L|\alpha,\theta)={}&\frac{\alpha^2}{\pi^4\kappa_\theta}\left(L+\frac{1}{2}-\gamma_{E}-\log2\pi+2i\,t_1(\alpha,\theta)\right)+\frac{\alpha\left(1+\ell_\theta^2\right)}{8\pi^2}\ .
\end{aligned}
\end{equation}
Here $t_1(\alpha,\theta)$ is given in \eqref{S0-t-odd-coefficients}. The $L$-independent part of $F^{(0)}$ is absorbed into the normalization constant $d(\alpha,\theta)$. At $\theta=0$, these coefficients reproduce the sum of the corresponding even- and odd-sector results of \cite{Litvinov:2024riz}.

The asymptotic expansion \eqref{FLZ-D-large-lambda} is constructed for $\lambda\to-\infty$, while the physical spectrum lies on the positive real axis. Following FLZ \cite{Fateev:2009jf}, we analytically continue the asymptotic expressions through the upper and lower half-planes. A single continuation does not satisfy the required asymptotic conditions on the Baxter functions; instead, one combines the two branches according to
\begin{equation}\label{FLZ-WKB-continuation}
    \mathfrak{D}(\lambda)\equiv\frac{1}{2}\left[D(-e^{-i\pi}\lambda)+D(-e^{i\pi}\lambda)\right]\ , \qquad \lambda\to+\infty\ .
\end{equation}
Here the two terms denote continuations of the asymptotic expression \eqref{FLZ-D-large-lambda} along the indicated paths; the exact determinant $D(\lambda)$ is entire. Substituting \eqref{FLZ-D-large-lambda} into \eqref{FLZ-WKB-continuation}, we obtain
\begin{equation}\label{FLZ-WKB-D-positive}
\resizebox{\textwidth}{!}{$
\begin{aligned}
    \mathfrak{D}(\lambda)=d(\alpha,\theta)\left(\frac{8\pi e^{-2+\gamma_E}}{\kappa_\theta}\right)^{\frac{2\lambda}{\kappa_\theta}}\lambda^{\frac{2\lambda}{\kappa_\theta}-\frac{1+\ell_\theta^2}{4}}\exp\left[\sum_{s=0}^{\infty}\frac{\Xi_\theta^{(s)}(l)}{\lambda^s}\right]\cos\left[\pi\left(\frac{2\lambda}{\kappa_\theta}-\frac{1+\ell_\theta^2}{4}+\frac{1}{2}\sum_{s=0}^{\infty}\frac{\Phi_\theta^{(s)}(l)}{\lambda^s}\right)\right]\ ,
\end{aligned}
$}
\end{equation}
where $l=\log(2\pi\lambda)+\gamma_E$ and
\begin{equation}\label{FLZ-WKB-Phi-definition}
\begin{aligned}
    \Xi_\theta^{(s)}(l)
    &\equiv\frac{1}{2}\left[F^{(s)}(l+i\pi|\alpha,\theta)+F^{(s)}(l-i\pi|\alpha,\theta)\right]\ ,
    \\
    \Phi_\theta^{(s)}(l)
    &\equiv\frac{i}{\pi}\left[F^{(s)}(l-i\pi|\alpha,\theta)-F^{(s)}(l+i\pi|\alpha,\theta)\right]\ .
\end{aligned}
\end{equation}
The functions $\Xi_\theta^{(s)}$ determine the amplitude of the asymptotic determinant, while $\Phi_\theta^{(s)}$ determines the oscillatory phase and hence the quantization condition. Using \eqref{FLZ-WKB-F} and the analogous expression for $F^{(2)}$, we obtain the first three phase coefficients
\begin{equation}\label{FLZ-WKB-Phi}
\begin{aligned}
    \Phi_\theta^{(0)}(l)=-\frac{4\alpha}{\pi^2\kappa_\theta}\Big(l+1-\log(2\pi e^{\gamma_E})+2i\,t_1(\alpha,\theta)\Big)\ ,\quad
    \Phi_\theta^{(1)}(l)=\frac{2\alpha^2}{\pi^4\kappa_\theta}\ ,\quad \Phi_\theta^{(2)}(l)=\frac{\alpha^3}{\pi^6\kappa_\theta}\ .
\end{aligned}
\end{equation}
At $\theta=0$, these expressions reproduce the sums of the corresponding phase coefficients of \cite{Litvinov:2024riz}. 

The zeros of the cosine in \eqref{FLZ-WKB-D-positive} give the  WKB quantization condition
\begin{equation}
    \frac{2\lambda}{\kappa_\theta}-\frac{1+\ell_\theta^2}{4}+\frac{1}{2}\sum_{s=0}^{\infty}\frac{\Phi_\theta^{(s)}(l)}{\lambda^s}=n+\frac{1}{2}\ , \qquad n=0,1,2,\ldots \ .
\label{FLZ-WKB-quantization}
\end{equation}
We organize the expansion in terms of the effective even in $\theta$ excitation number
\begin{equation}\label{FLZ-WKB-shifted-index}
    \mathfrak n_\theta\equiv\kappa_\theta\left(n+\frac{3+\ell_\theta^2}{4}\right)+\frac{2\alpha}{\pi^2}\big(1-\log\left(8\pi e^{\gamma_E}\right)+2i\,t_1(\alpha,\theta)\big)\ .
\end{equation}
At $\theta=0$, $\mathfrak n_\theta$ reduces to the shifted excitation number $\mathfrak n=n+\frac{3}{4}-\frac{\alpha^2}{2\pi^2}\mathtt{i}_2(\alpha)$ introduced in \cite{Litvinov:2024riz}. In fact, \eqref{FLZ-WKB-quantization} gives only a perturbative (smooth) part of $1/n$ expansion; there are additional oscillating terms which can not be expanded as a series in $1/\mathfrak n_\theta$ and $\log \mathfrak n_\theta$. For fixed $(\alpha,\theta)$, through order $1/\mathfrak n_\theta^2$ the corrected large-$n$ eigenvalue asymptotic takes the form
\begin{equation}\label{FLZ-WKB-full-spectrum}
    \lambda_n=\lambda_n^{\rm smooth}-\frac{\kappa_\theta(1+\alpha)}{\pi^4\mathfrak n_\theta^2}(-1)^n\cos\!\left(n\theta+\delta_\theta\right)+o\!\left(\mathfrak n_\theta^{-2}\right)\ ,
\end{equation}
where
\begin{equation}\label{FLZ-WKB-eigenvalues}
\begin{aligned}
    \lambda^{\rm smooth}_n&=\frac{\mathfrak n_\theta}{2}+\frac{\alpha}{\pi^2}\log\!\left(4\pi e^{\gamma_E}\mathfrak n_\theta\right)+\frac{\alpha^2}{\pi^4\mathfrak n_\theta}\left[2\log\!\left(4\pi e^{\gamma_E}\mathfrak n_\theta\right)-1\right]-
    \\
    &-\frac{\alpha^3}{\pi^6\mathfrak n_\theta^2}\left[2\log^2\!\left(4\pi e^{\gamma_E}\mathfrak n_\theta\right)-6\log\!\left(4\pi e^{\gamma_E}\mathfrak n_\theta\right)+3\right]+\mathcal{O}\left(\frac{\log^3\mathfrak{n}_\theta}{\mathfrak{n}^3_\theta}\right)\ ,
\end{aligned}
\end{equation}
\begin{equation}\label{FLZ-WKB-phase}
\begin{aligned}
    \delta_\theta(\alpha)&=\frac{\theta}{2}-\alpha\ell_\theta+\frac{1}{\pi}\int_0^\infty\limits dt\,\Bigg[\left(1+\frac{\theta}{\pi}\right)\log\frac{\alpha+t\coth t+\frac{\theta t}{\pi}}{(1+\frac{\theta}{\pi})t}-\left(1-\frac{\theta}{\pi}\right)\log\frac{\alpha+t\coth t-\frac{\theta t}{\pi}}{(1-\frac{\theta}{\pi})t}+
    \\&+(\coth t-1)\log\frac{\alpha+t\coth t+\frac{\theta t}{\pi}}{\alpha+t\coth t-\frac{\theta t}{\pi}}\Bigg]\ .
\end{aligned}
\end{equation}

Substituting \eqref{FLZ-WKB-Phi} into \eqref{FLZ-WKB-quantization} and solving in inverse powers of $\mathfrak n_\theta$ gives \eqref{FLZ-WKB-eigenvalues}, including all nonoscillatory terms through order $1/\mathfrak n_\theta^2$.

In the ordinary 't Hooft model \cite{tHooft:1974pnl}, the FLZ analysis \cite{Fateev:2009jf} first distinguished the two Regge trajectories associated with even and odd levels through an alternating correction of order $n^{-2}$. The large-$n$ expansion was developed further for equal and unequal quark masses \cite{Litvinov:2024riz,Artemev:2025cev}, and the method was extended to the meson spectra of Ising field theory \cite{Litvinov:2025geb} and scalar QCD$_2$ \cite{Meshcheriakov:2025lsx}.

Here the background field changes the relative phase of the two endpoint contributions, replacing $(-1)^n$ by $(-1)^n\cos(n\theta+\delta_\theta)$ in \eqref{FLZ-WKB-full-spectrum}. Recovering this oscillatory term from FLZ integrability would require additional information, such as a second local $\log D$--$\log Q$ identity. In Section \ref{sec:WKB-spectrum}, we derive this correction independently using WKB and obtain an explicit expression for the $n$-independent phase $\delta_\theta=\delta_\theta(\alpha)$.

Despite its asymptotic nature, the expansion \eqref{FLZ-WKB-full-spectrum} provides an accurate approximation to the spectrum even at relatively low excitation numbers. For instance, a numerical scan over the range $-0.5\leq\alpha\leq 1$ and $0\leq\theta\leq\pi/2$ yields relative errors in $\lambda_n$ below $0.5\%$, $0.13\%$ and $0.04\%$ for $n=1,2,3$, respectively, and below $0.01\%$ already for $n=5$. The accuracy deteriorates for the ground state and in regimes where the effective excitation number $\mathfrak{n}_\theta$ becomes small. In particular, the large-$n$ expansion is nonuniform as $\theta\to\pi$.
\section{Quark condensates}\label{sec:quark-condensate}
The quark condensate gives another nontrivial application of the FLZ approach. In the ordinary 't Hooft model, its chiral-limit value was obtained by Zhitnitsky \cite{Zhitnitsky:1985um}, and its dependence on the quark mass was subsequently found by Burkardt \cite{Burkardt:1995eb}. Here we derive its background-field dependence at leading order in $1/N$. The calculation uses the FLZ construction of $Q_+$ directly and does not require the $\log D$--$\log Q$ relation. We also determine the pseudoscalar condensate from the axial anomaly.

We consider the vacuum expectation value of the scalar density $\bar\psi\psi$ in the homogeneous state $|0_\theta\rangle$. For nonzero quark mass, this expectation value has a logarithmic ultraviolet divergence. Following \cite{Burkardt:1995eb}, we define the renormalized condensate by
\begin{equation}\label{condensate-def}
    \braket{\bar\psi\psi}_{\theta,\mathrm{ren}}\equiv\lim_{\Lambda\to\infty}\left[\bra{0_\theta}\bar\psi\psi\ket{0_\theta}_\Lambda-\braket{\bar\psi\psi}_{\mathrm{free},\Lambda}\right]\ .
\end{equation}
The free expectation value is taken at the same quark mass and zero external field, with the same invariant-mass regulator $\Lambda$ in both terms. This removes their common short-distance divergence and fixes the finite normalization of the condensate.
\paragraph{Spectral representation.}
For the orthonormal meson wavefunctions, define
\begin{equation}
    c_n=\int_0^1\limits \phi_n(x)\,dx\ , \qquad \sum_{n=0}^{\infty}|c_n|^2=1\ ,
\end{equation}
where the second identity follows from completeness \eqref{complete-orhonormal}. 
Using \eqref{scalar-pseudoscalar-couplings} and \eqref{Fourier-def}, we obtain
\begin{equation}\label{pseudoscalar-matrix-el}
    f_{P,n}=\sqrt{\frac{N}{\pi}}\,m\Psi_n(0)=\sqrt{\frac{N}{\pi}}\,\frac{M_n^2}{2m}\,c_n\ .
\end{equation}
The last equality follows by integrating \eqref{tHooft-with-tHeta}. The finite-part Coulomb integral combines with the explicit mass term to give $m^2/[x(1-x)]$, while the field term integrates to $2ie\mathcal E[\phi_n(1)-\phi_n(0)]=0$, since the wavefunctions vanish at both endpoints.

Denoting the pseudoscalar density by $J_P=\bar\psi i\gamma_5\psi$, we obtain, with $\epsilon^{01}=1$ and $f_{01}=\mathcal E$, the anomalous divergence of the singlet axial current $j_5^\mu=\bar\psi\gamma^\mu\gamma_5\psi$,
\begin{equation}\label{condensate-axial-anomaly}
    \partial_\mu j_5^\mu=2mJ_P-\frac{Ne\mathcal E}{\pi}\ .
\end{equation}
The non-Abelian field gives no contribution to the anomaly, since its field strength is traceless. Taking a connected time-ordered correlator with $J_P(0)$ gives
\begin{equation}\label{axial-Ward}
\begin{aligned}
    \partial_\mu\braket{\mathcal Tj_5^\mu(y)J_P(0)}_{\theta,c}=2m\langle \mathcal TJ_P(y)J_P(0)\rangle_{\theta,c}-2i\delta^{(2)}(y)\braket{\bar\psi\psi}_\theta\ .
\end{aligned}
\end{equation}
Here $\mathcal T$ denotes Minkowski time ordering, and the subscript $c$ denotes subtraction of the product of one-point functions. The external-field term in \eqref{condensate-axial-anomaly} is proportional to the identity and therefore has no connected insertion. The contact term follows from $\delta J_P=-2\varepsilon\bar\psi\psi$ under an axial rotation.

Below the critical field, the correlator has no massless pole, so the spacetime integral of the divergence on the left-hand side vanishes. Integrating \eqref{axial-Ward} and inserting the one-meson states therefore gives, at leading order in $1/N$,
\begin{equation}
    \langle\bar\psi\psi\rangle_\theta=-im\int d^2y\,\langle \mathcal TJ_P(y)J_P(0)\rangle_{\theta,c}=-m\sum_n\frac{|f_{P,n}|^2}{M_n^2}\ .
\end{equation}
The factors $1/M_n^2$ come from the meson propagators evaluated at zero external momentum, and an ultraviolet regulator is understood in the sum. Using \eqref{pseudoscalar-matrix-el} and implementing \eqref{condensate-def} with the invariant-mass regulator of \cite{Burkardt:1995eb}, we obtain
\begin{equation}\label{condensate-spectral-rep}
    \braket{\bar\psi\psi}_{\theta,\mathrm{ren}}=-\frac{N}{4\pi m}\lim_{\Lambda\to\infty}\left[\sum_{n=0}^{\infty}\frac{M_n^2|c_n|^2}{1+M_n^2/\Lambda^2}-\int_0^1\limits\frac{m^2\,dx}{x(1-x)+m^2/\Lambda^2}\right]\ .
\end{equation}
The integral is the free counterpart of the meson sum: the free quark-antiquark states are labelled by the momentum fraction $x$, have invariant mass squared $m^2/[x(1-x)]$, and are weighted by the same cutoff factor.

To express the meson sum through $Q_+$, consider the plus-source equation \eqref{FLZ-Q-integral-equation}. With the Fourier normalization \eqref{Fourier-def}, its source $e_+$ corresponds to a constant right-hand side $2$ in the dimensionless meson equation. Expanding in the normalized eigenfunctions, whose eigenvalues are $2\pi^2\lambda_n$, therefore gives the coefficient $c_n^*/[\pi^2(\lambda_n-\lambda)]$ for the $n$th mode. Using $\sinh(\pi\nu/2)f(\nu)=(1+\alpha)\nu+\mathcal O(\nu^2)$ in \eqref{FLZ-Q-f-definition}, together with the relation $(1+\alpha)\Psi_n(0)=\pi^2\lambda_n c_n$ following from \eqref{pseudoscalar-matrix-el}, we obtain
\begin{equation}\label{condensate-Q-spectral}
    Q_+'(0|\lambda)=\frac{1+\alpha}{\pi^2}\sum_{n=0}^{\infty}\frac{c_n^*\Psi_n(0)}{\lambda_n-\lambda}=\sum_{n=0}^{\infty}\frac{\lambda_n|c_n|^2}{\lambda_n-\lambda}\ .
\end{equation}
Here the prime denotes differentiation with respect to $\nu$.

We now take $\lambda<0$ and set $\Lambda^2=-2\pi g^2\lambda$. Since $M_n^2=2\pi g^2\lambda_n$, equation \eqref{condensate-Q-spectral} gives
\begin{equation*}
    \sum_{n=0}^{\infty}\frac{M_n^2|c_n|^2}{1+M_n^2/\Lambda^2}=-2\pi g^2\lambda\,Q_+'(0|\lambda)\ .
\end{equation*}
Substituting this identity into \eqref{condensate-spectral-rep}, and using $\pi m^2/g^2=1+\alpha$ in the free contribution, we find
\begin{equation}\label{condensate-Q-limit}
    \braket{\bar\psi\psi}_{\theta,\mathrm{ren}}=\frac{Ng^2}{2m}\lim_{\lambda\to-\infty}\lambda\left[Q_+'(0|\lambda)-\int_0^1\limits\frac{(1+\alpha)\,dx}{1+\alpha-2\pi^2\lambda x(1-x)}\right]\ .
\end{equation}
\paragraph{Evaluation from the Baxter function.}
The normalized asymptotic solutions \eqref{Q-large-final} give
\begin{equation}
    Q_+'(0|\lambda)=-\frac{1+\alpha}{\pi^2\lambda}\Big[\log(-\lambda)+i(s_1(\alpha,\theta)+s_1(\alpha,-\theta))\Big]+o\left(\lambda^{-1}\right)\ , \qquad \lambda\to-\infty\ .
\end{equation}
The logarithmic term cancels against the free subtraction in \eqref{condensate-Q-limit}. Using the expression for $s_1$ in \eqref{S0-odd-coefficients}, we obtain 
\begin{equation}
    \braket{\bar\psi\psi}_{\theta,\mathrm{ren}}=\frac{Nm}{2\pi}\left[\log\frac{\pi}{1+\alpha}-1-\gamma_E+\frac{1}{2}\log\left(1-\frac{\theta^2}{\pi^2}\right)+\frac{\alpha}{4}\mathtt i_1(\alpha,\theta)\right]\ .
\end{equation}
Here $\mathtt i_1$ is defined in \eqref{S0-i-integrals}, with the product $\alpha\mathtt i_1$ understood by continuity at $\alpha=0$.

At $\theta=0$, this reproduces (2.19) of \cite{Burkardt:1995eb}. The dimensionless parameter used there is $G^2/m^2=1/(1+\alpha)$ in our conventions, and the integral $I$ defined in (2.20) of that work satisfies
\begin{equation}
    \frac{\alpha}{1+\alpha}I\!\left(\frac{1}{1+\alpha}\right)=\log4-\frac{1}{4}\mathtt i_1(\alpha,0)\ .
\end{equation}
This relation makes the agreement explicit.

An alternative representation follows by differentiating \eqref{S0-integral-representation}:
\begin{equation}
    s_1(\alpha,\theta)=\frac{i}{4}\int_{\mathbb R-i0}\frac{ds}{\sinh^2s}\log\frac{2\pi^2}{\alpha+s\coth s-\theta s/\pi}\ ,
\end{equation}
where the contour passes below the origin. Adding the expressions at $\theta$ and $-\theta$ and subtracting the logarithm's value at the origin gives a regular integrand. Evaluating the constant contribution with $\int_{\mathbb R-i0}ds/\sinh^2s=-2$, we find the compact form
\begin{equation}\label{condensate-scalar}
    \braket{\bar\psi\psi}_{\theta,\mathrm{ren}}=-\frac{Nm}{4\pi}\int_0^\infty\limits\frac{ds}{\sinh^2s}\log\frac{(\alpha+s\coth s)^2-\theta^2s^2/\pi^2}{(1+\alpha)^2}\ .
\end{equation}
The integral is convergent and even in $\theta$. When $|\theta|<\theta_{\rm crit}(\alpha)$, $\alpha+s\coth s\pm\theta s/\pi>0$ for $s>0$, so the result is real.

The condensate sum rule thus provides an explicit example of a spectral moment of the pseudoscalar correlator, of the type entering SVZ sum rules \cite{Shifman:1978bx,Shifman:1978by}. The Baxter $Q$-functions also give access to further moments of this correlator. We leave their systematic analysis and their relation to the operator product expansion to a separate work.
\paragraph{The pseudoscalar condensate.}
In the stationary homogeneous vacuum, $\partial_\mu\braket{j_5^\mu}_\theta=0$. Taking the expectation value of \eqref{condensate-axial-anomaly} therefore gives
\begin{equation}\label{condensate-pseudoscalar}
    \braket{\bar\psi i\gamma_5\psi}_\theta=\frac{Ne\mathcal E}{2\pi m}=\frac{Ng^2\theta}{4\pi^2m}\ .
\end{equation}
The free zero-field expectation value vanishes, so the corresponding free subtraction adds no term here. The pseudoscalar condensate is linear in the background field and hence odd in $\theta$, as required by parity (see Section \ref{sec:symmetry}).
\section{Physics near criticality}\label{sec:limiting-cases}
\subsection{The lightest meson near \texorpdfstring{$\theta=\theta_{\rm crit}$}{}}\label{sec:crit-behavior-expl}
\paragraph{Pion mass from the FLZ spectral sums.}\label{sec:pion}
At $\theta=0$, the FLZ spectral sums provide a systematic chiral expansion of the pion mass \cite{Litvinov:2024riz}. Here we apply the same method near the critical line.

We consider $\theta\to\theta_{\mathrm{crit}}(\alpha)^-$ at fixed $-1<\alpha<0$. The first three spectral sums \eqref{spectral-sums-answer} determine the first three terms in the expansion of the lightest eigenvalue; for brevity, we display only the first two. In terms of the parameter $b$ introduced in the endpoint analysis, define
\begin{equation}
    C(b)=\frac{\sqrt{b(\pi b\coth\pi b-1)}}{\pi\sinh\pi b}\ .
\end{equation}

To expand \eqref{spectral-sums-answer}, we isolate the neighbourhood of $s=\pi b$, where the denominator of the integrals \eqref{j-int-def} develops a double zero at criticality. Rescaling $s-\pi b$ by $\sqrt{\theta_{\mathrm{crit}}-\theta}$ gives the leading singular terms, while the finite parts of the integrals determine the first correction. In particular,
\begin{equation}
    \mathtt j_2(\alpha,\theta)=-\frac{\pi^2}{4\alpha C\sqrt{\theta_{\mathrm{crit}}-\theta}}+J_2(b)+\mathcal O\!\left(\sqrt{\theta_{\mathrm{crit}}-\theta}\right)\ .
\end{equation}

An explicit integral representation for $J_2(b)$ is obtained by subtracting the singular part of the critical integrand. Writing
\begin{equation}\label{nearcritical-j2-integrand}
    I_b(s)=\frac{\pi^2}{4\left(\cosh s-\frac{\theta_{\mathrm{crit}}}{\pi}\sinh s\right)^2\left(\alpha+s\coth s-\frac{\theta_{\mathrm{crit}}}{\pi}s\right)}\ ,
\end{equation}
we have
\begin{equation}\label{nearcritical-J2}
    J_2(b)=\int_0^\infty\limits dt\, \left[I_b(\pi b+t)+I_b(\pi b-t)-\frac{\sinh^4\pi b}{2b^2(\pi b\coth\pi b-1)t^2}\right]\ .
\end{equation}
The symmetric combination cancels the simple pole, and the subtraction removes the double pole. The resulting integrand is finite at $t=0$ and integrable at infinity.

Substituting the integral expansions into \eqref{spectral-sums-answer}, we obtain
\begin{equation}\label{nearcritical-spectral-sums}
    \begin{aligned}
        G^{(1)}&=\frac{1}{C\sqrt{\theta_{\mathrm{crit}}-\theta}}+\mathcal O(1)\ ,
        \\
        G^{(2)}&=\frac{1}{C^2(\theta_{\mathrm{crit}}-\theta)}+\frac{2A}{C\sqrt{\theta_{\mathrm{crit}}-\theta}}+\mathcal O(1)\ ,
        \\
        G^{(3)}&=\frac{1}{C^3(\theta_{\mathrm{crit}}-\theta)^{3/2}}+\frac{3A}{C^2(\theta_{\mathrm{crit}}-\theta)}+\mathcal O\!\left((\theta_{\mathrm{crit}}-\theta)^{-1/2}\right)\ ,
    \end{aligned}
\end{equation}
where $C=C(b)$ and
\begin{equation}\label{nearcritical-A}
    A(b)=-\frac{4\alpha}{\pi^2}J_2(b)+\left[\frac{2}{\kappa_\theta}-\frac{\pi^2}{4\alpha}\left(1+\ell_\theta^2-4b^2\right)\right]_{\theta=\theta_{\mathrm{crit}}}\ .
\end{equation}
The excited states contribute a finite amount to $G^{(2)}$, so its two divergent terms provide
\begin{equation}\label{pion-expansion}
    \lambda_0=C(b)\sqrt{\theta_{\mathrm{crit}}-\theta}-C(b)^2A(b)(\theta_{\mathrm{crit}}-\theta)+\mathcal O\!\left((\theta_{\mathrm{crit}}-\theta)^{3/2}\right)\ .
\end{equation}
The coefficient of $(\theta_{\mathrm{crit}}-\theta)^{-1/2}$ in $G^{(3)}$ determines the third term in this expansion, which we omit for brevity. In the small-quark-mass limit, the leading coefficient reduces to
\begin{equation}
    C(b)=\frac{(1+\alpha)^{1/4}}{3^{1/4}\pi^{3/2}}(1+\mathcal O(1+\alpha))\ , \qquad \alpha\to-1^+\ .
\end{equation}

One may also approach the critical line at fixed $\theta$, with $\alpha\to\alpha_{\mathrm{crit}}(\theta)^+$. Since $d\theta_{\mathrm{crit}}/d\alpha=1/b$, the lightest eigenvalue then has the expansion
\begin{equation}
    \lambda_0=\frac{C(b)}{\sqrt b}\sqrt{\alpha-\alpha_{\mathrm{crit}}}-\frac{C(b)^2A(b)}{b}(\alpha-\alpha_{\mathrm{crit}})+\mathcal O\!\left((\alpha-\alpha_{\mathrm{crit}})^{3/2}\right)\ ,
\end{equation}
where $b$ parametrizes the limiting critical point. To the orders displayed, the corresponding spectral sums follow from \eqref{nearcritical-spectral-sums} by the same replacement $\theta_{\mathrm{crit}}-\theta \mapsto(\alpha-\alpha_{\mathrm{crit}})/b$.

The endpoint $\alpha=0$, where $\theta_{\mathrm{crit}}=\pi$, requires a separate analysis. In this limit $b\to\infty$, and the double zero of the critical denominator moves to $s=+\infty$, so the expansion at fixed $b$ is no longer uniform. Moreover, the exact spectral sums give
\begin{equation}
    \frac{G^{(3)}(0,\theta)}{\bigl[G^{(2)}(0,\theta)\bigr]^{3/2}}=\frac{\sqrt{6\pi}}{5\sqrt{\ell_\theta}}\left(1+\mathcal O\left(\ell_\theta^{-1}\right)\right)\longrightarrow 0\ , \qquad \theta\to\pi^-\ .
\end{equation}
For a single light meson dominating the sums, this ratio would tend to one. Its vanishing instead reflects an accumulation of meson levels at zero, which places this endpoint in the $\theta\to\pi$ regime discussed below.
\paragraph{Effective theory and vacuum instability.} The 't Hooft equation describes a spectrum of excitations around the translation-invariant vacuum. The emergence of the massless mode described above signals the loss of stability of this state.

We can see this from the effective field theory obtained by bosonization of the total quark-number current \cite{Frishman:1992mr}. At $\theta=0$ and to leading order in the quark mass, it is given by a sine-Gordon Lagrangian for the field $X$, with the coefficient of the cosine proportional to the leading zero-field pion mass squared:
\begin{equation}
    \mathcal L_X=\frac{N}{8\pi}\partial_\mu X\partial^\mu X+\frac{N M_{\pi,\mathrm{LO}}^2}{4\pi}(\cos X-1)\ .
\end{equation}
We have added $-1$ to the cosine so as to have zero classical vacuum energy.

Using the bosonization convention $j^\mu=N\epsilon^{\mu\nu}\partial_\nu X/(2\pi)$, the coupling to the prescribed background field becomes
\begin{equation}
    ea_\mu j^\mu=\frac{eN}{2\pi}a_\mu\epsilon^{\mu\nu}\partial_\nu X=\{\text{int. by parts}\}=\frac{Ne\mathcal E}{2\pi}X\ .
\end{equation}
We thus obtain a tilted sine-Gordon potential,\footnote{ For a dynamical Abelian field $a_\mu$, integrating it out would generate an additional quadratic term in $X$, see e.g. \cite{Lawrence:2012ua}.}
\begin{equation}\label{EFT-potential}
    V(X)=\frac{N}{4\pi}\left[M_{\pi,\mathrm{LO}}^2(1-\cos X)-2e\mathcal E X\right]\ .
\end{equation}
For positive electric fields below the critical value, the vacuum continuously connected to the zero-field vacuum is metastable. Indeed, $V(X+2\pi)-V(X)=-Ne\mathcal E$, so that a region of the neighboring vacuum of length $L$ lowers the bulk energy by $Ne\mathcal E L$. 

\begin{figure}[t]
\centering
\resizebox{.995\linewidth}{!}{%
\begin{tikzpicture}[font=\small,>=stealth,line cap=round,line join=round,
    ax/.style={->,line width=.4pt},
    curve/.style={line width=.90pt},
    guide/.style={densely dotted,line width=.35pt},
    markpt/.style={circle,fill=black,inner sep=1.35pt},
    refcurve/.style={line width=.55pt,dash pattern=on 2.7pt off 2.1pt}]
\begin{scope}
  \draw[ax] (0,0) -- (4.53,0) node[right] {$X$};
  \draw[ax] (0,0) -- (0,3.56) node[above] {$V$};
  \begin{scope}[shift={(.83,1.66)},x=.455cm,y=.92cm]
    \draw[guide] (0,-1.80435) -- (0,0) -- (6.28319,0)
      (6.28319,-1.80435) -- (6.28319,0)
      (2.16,-1.25664) -- (6.28319,-1.25664)
      (2.73888,1.41182) -- (5.23,1.41182);
    \draw[<->,thin] (5.05,0) -- (5.05,1.41182)
         node[midway,right=1pt] {$\Delta V_{\rm b}$};
    \draw[<->,thin] (2.36,0) -- (2.36,-1.25664)
         node[midway,left=1pt] {$Ne\mathcal E$};
    \draw[curve,domain=-1.58:7.85,samples=140,variable=\u]
      plot (\u,{.979796-cos(11.53696+deg(\u))-.2*\u});
    \node[markpt] at (0,0) {};
    \node[markpt] at (6.28319,-1.25664) {};
    \node[markpt] at (2.73888,1.41182) {};
    \node[below] at (0,-1.80435) {$X_0$};
    \node[below] at (6.28319,-1.80435) {$X_0+2\pi$};
  \end{scope}
  \node at (2.25,-.84) {metastable vacuum};
\end{scope}
\begin{scope}[shift={(5.47,0)}]
  \draw[ax] (0,0) -- (4.54,0) node[right] {$z$};
  \draw[ax] (0,0) -- (0,3.56) node[above] {$X(z)$};
  \draw[guide] (0,2.94) -- (4.39,2.94)
               (0,.78) -- (4.39,.78)
               (1.32,.30) -- (1.32,1.78)
               (3.17,.30) -- (3.17,1.78);
  \draw[curve] (.08,.78) -- (.84,.78)
     .. controls (1.67,.78) and (.97,2.94) .. (1.80,2.94)
     -- (2.69,2.94) .. controls (3.52,2.94) and (2.82,.78) .. (3.65,.78)
     -- (4.40,.78);
  \node[above] at (.44,.78) {$X_0$};
  \node[above] at (2.245,2.94) {$X_0+2\pi$};
  \draw[ax,semithick] (1.24,1.86) -- (.16,1.86)
      node[midway,above=1pt,font=\footnotesize] {$\mathsf{B}=+1$};
  \draw[ax,semithick] (3.25,1.86) -- (4.33,1.86)
      node[midway,above=1pt,font=\footnotesize] {$\mathsf{B}=-1$};
  \draw[<->,thin] (1.32,.42) -- (3.17,.42)
       node[midway,fill=white,inner sep=1.8pt] {$L$};
  \node at (2.25,-.84) {baryon--antibaryon pair};
\end{scope}
\begin{scope}[shift={(10.95,0)}]
  \draw[ax] (0,0) -- (4.53,0) node[right] {$X$};
  \draw[ax] (0,0) -- (0,3.56) node[above] {$V$};
  \begin{scope}[shift={(2.245,1.77)},x=1.19cm,y=1.82cm]
    \draw[guide] (0,-.97253) -- (0,0);
    \draw[refcurve,domain=-1.75:1.75,samples=99,variable=\u]
      plot (\u,{sin(deg(\u))-.6*\u});
    \draw[curve,domain=-1.75:1.75,samples=99,variable=\u]
      plot (\u,{sin(deg(\u))-\u});
    \foreach \s in {-1,1} {
      \draw[fill=white,thin] ({\s*.927295},{\s*.243623}) circle[radius=1.5pt];
    }
    \node[markpt] at (0,0) {};
    \node[below] at (0,-.97253) {$\pi/2$};
    \node at (.63,.775) {$V'=V''=0$};
    \draw[thin] (.35,.64) -- (.035,.061);
  \end{scope}
  \node at (2.25,-.84) {spinodal point};
\end{scope}
\end{tikzpicture}
}
\caption{Metastability and the spinodal point in the tilted sine-Gordon potential. \textit{Left:} A barrier of height $\Delta V_{\rm b}$ separates the metastable minimum at $X_0$ from the next minimum at $X_0+2\pi$, where the energy density is lower by $Ne\mathcal E$. \textit{Middle:} Spatial profile after nucleation. The baryon and antibaryon move apart as the lower-energy region expands. \textit{Right:} As the field increases from a subcritical value (dashed) to the critical value (solid), the local minimum and maximum (open circles) merge at $X=\pi/2$ (filled circle). The curves are shifted vertically to coincide at this point.}
\label{fig:baryon-pair}
\end{figure}
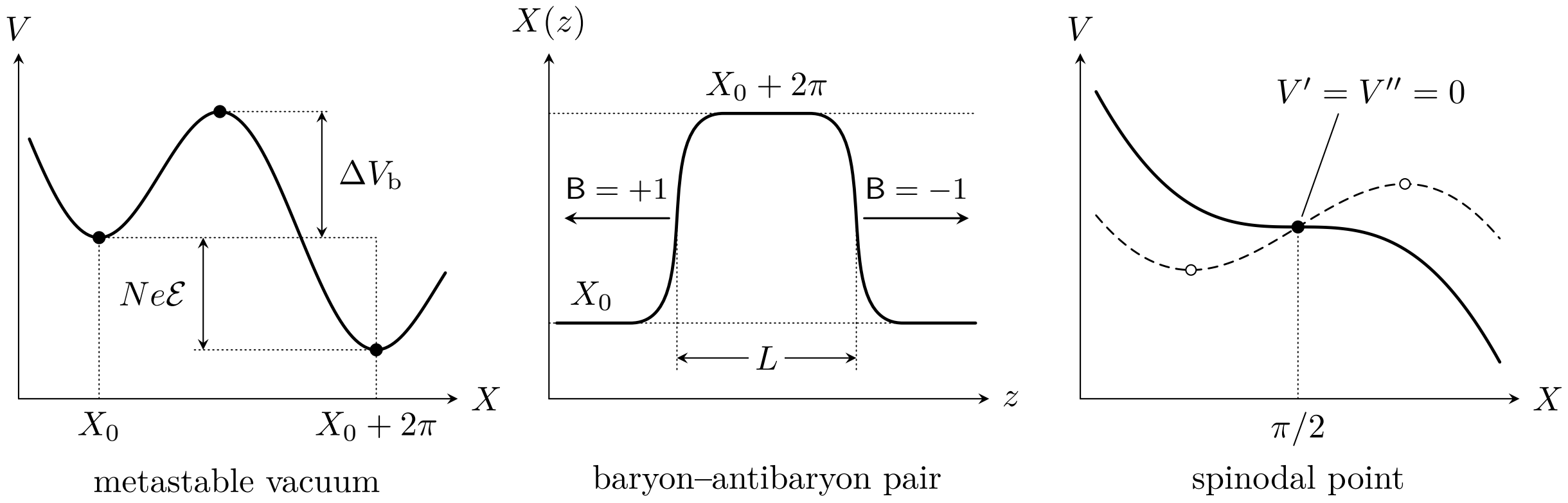

At weak fields, the decay of this metastable vacuum admits a simple semiclassical interpretation. According to our bosonization convention, the baryon number carried by a field configuration is
\begin{equation}
    \mathsf{B}=\frac{1}{N}\int dz\,j^0=\frac{\Delta X}{2\pi}\ .
\end{equation}
Thus, the kink and antikink bounding a region of the neighboring vacuum carry baryon numbers $\pm1$, respectively \cite{Frishman:1992mr}. The nucleation of such a region therefore corresponds to the creation of a baryon--antibaryon pair, whose constituents are subsequently driven apart by the external field (see Fig. \ref{fig:baryon-pair}). At fixed subcritical field, this process is exponentially suppressed at large $N$, since the Euclidean action governing quantum tunneling \cite{Coleman:1977py} is proportional to $N$.

As the electric field increases, the barrier separating neighboring minima decreases, and increasingly small, long-wavelength fluctuations of the pion field suffice to overcome it. At the critical field, the metastable minimum merges with the neighboring maximum at $X=\pi/2$, where $V'(X)=V''(X)=0$. The pion thus becomes massless precisely at the spinodal point\footnote{A similar loss of local vacuum stability occurs in four-dimensional QCD with three light quarks of equal mass \cite{Smilga:1998dh}. In the leading-order chiral description, one of the two vacua degenerate at $\vartheta=\pi$ becomes metastable as $\vartheta$ decreases and merges with a family of saddle points at $\vartheta=\pi/2$, where the curvature of the effective potential vanishes.}, where the homogeneous vacuum loses local stability. Beyond this point, the potential has no local minima. Since $V'''(\pi/2)\neq0$, both the separation of the two extrema and the curvature at the minimum vanish as the square root of the distance to the critical field.

At leading order in $m$, the pion mass in the 't Hooft model \cite{tHooft:1974pnl} obeys the two-dimensional analogue of the Gell-Mann--Oakes--Renner (GMOR) relation \cite{Gell-Mann:1968hlm},
\begin{equation}
    \frac{N}{\pi}M_{\pi,\mathrm{LO}}^2=-4m\langle\bar\psi\psi\rangle_\chi=\frac{2Ng^2}{\pi}\sqrt{\frac{1+\alpha}{3}}\ , \qquad M_\pi^2=M_{\pi,\mathrm{LO}}^2+\mathcal O\left(m^2\right)\ .
\end{equation}
Here
\begin{equation}
    \braket{\bar\psi\psi}_\chi\equiv\lim_{m\to0^+}\braket{\bar\psi\psi}_{\theta=0,\mathrm{ren}}=-\frac{Ng}{\sqrt{12\pi}}
\end{equation}
is the zero-field condensate in the chiral limit \cite{Zhitnitsky:1985um}. The critical field satisfies $2e\mathcal E_{\mathrm{crit}}^{(0)}=M_{\pi,\mathrm{LO}}^2$, and hence
\begin{equation}
    \theta_{\mathrm{crit}}^{(0)}=\frac{2\pi e\mathcal E_{\mathrm{crit}}^{(0)}}{g^2}=\frac{\pi M_{\pi,\mathrm{LO}}^2}{g^2}=2\pi\sqrt{\frac{1+\alpha}{3}}\ .
\end{equation}
The superscript $(0)$ denotes the leading small-$m$ approximation. This agrees with the leading asymptotic behavior of the exact critical line \eqref{thetacrit-expansion}.

This simple relation between the critical angle and the zero-field pion mass does not extend to higher orders in $m$. In particular, the exact critical angle receives a relative correction of order $\mathcal O\left(m^2/g^2\right)$, see \eqref{thetacrit-expansion}, while the first relative correction to the pion mass squared is of order $\mathcal O(m/g)$ \cite{Litvinov:2024riz}. Describing these corrections requires higher-order terms in the potential and the kinetic part of the effective Lagrangian.

For small $1+\alpha$ (i.e. small $m$), the effective theory also reproduces the leading behavior of $\lambda_0$ found from the spectral sums. To see this, we expand the potential to quadratic order around the shifted vacuum $X=X_0$, where
\begin{equation}
    \sin X_0=\frac{\theta}{\theta_{\mathrm{crit}}^{(0)}}\ , \qquad \cos X_0>0\ .
\end{equation}
The curvature of the potential is reduced by the factor $\cos X_0$, giving
\begin{equation}
\begin{aligned}
    \lambda_0^{(0)}=\frac{M_{\pi,\mathrm{LO}}^2}{2\pi g^2}\sqrt{1-\left(\frac{\theta}{\theta_{\mathrm{crit}}^{(0)}}\right)^2}=\frac{(1+\alpha)^{1/4}}{3^{1/4}\pi^{3/2}}\sqrt{\theta_{\mathrm{crit}}^{(0)}-\theta}+\mathcal O\!\left(\bigl(\theta_{\mathrm{crit}}^{(0)}-\theta\bigr)^{3/2}\right)\ .
\end{aligned}
\end{equation}
While the above argument relies on the small-quark-mass approximation, the exact result \eqref{pion-expansion} shows that the same square-root behavior of the pion mass squared persists along the entire critical line $-1<\alpha<0$.

The shifted vacuum also has a nonzero pseudoscalar condensate. To leading order in the quark mass, the scalar and pseudoscalar expectation values are
\begin{equation}\label{EFT-condensates}
\begin{aligned}
    \braket{\bar\psi\psi}_{\theta,\mathrm{ren}}^{(0)}
    &=\braket{\bar\psi\psi}_\chi\cos X_0\ ,
    \\
    \braket{\bar\psi i\gamma_5\psi}_{\theta}^{(0)}
    &=-\braket{\bar\psi\psi}_\chi\sin X_0=\frac{Ng^2\theta}{4\pi^2m}\ .
\end{aligned}
\end{equation}
Thus, at this order, the background field rotates the condensate in the scalar--pseudoscalar plane while preserving its magnitude. The scalar expression agrees with the small-$m$ limit of \eqref{condensate-scalar} at fixed $\theta/\theta_{\mathrm{crit}}^{(0)}$ inside $(-1,1)$. Using the shifted-vacuum condition and the leading GMOR relation, the pseudoscalar component reproduces the exact result \eqref{condensate-pseudoscalar}. The scalar component is reduced by the same factor as the lightest meson mass squared, so the leading GMOR relation continues to hold about the shifted vacuum.
\subsection{Deconfinement at \texorpdfstring{$\theta=\pi$}{}}\label{sec:deconfinement}
In this subsection, we always assume $\alpha \geq 0$. The quark mass parameter entering the 't Hooft equation after the self-energy subtraction and the mass squared of two-particle states are given by
\begin{equation}
    m_R^2\equiv m^2-\frac{g^2}{\pi}=\frac{g^2\alpha}{\pi}\ , \qquad M^2=2\pi g^2\lambda\ .
\end{equation}

\begin{figure}[t]
    \centering
    \begingroup
    \begin{tikzpicture}[
        x=1cm,y=1cm,
        font=\normalfont\fontsize{10}{12}\selectfont,
        text=black,draw=black,
        line cap=round,line join=round,
        >={Stealth[length=1.5mm,width=1.1mm]},
        axis/.style={line width=.4pt,->},
        reference/.style={black!58,line width=.6pt,
            dash pattern=on 3pt off 2.6pt},
        guide/.style={black!45,line width=.4pt},
        level/.style={line width=.65pt},
        worldline/.style={line width=.85pt},
        direction/.style={
            postaction={decorate},
            decoration={markings,
                mark=at position .12 with {\arrow{>}},
                mark=at position .88 with {\arrow{>}}}
        }
    ]
        \path[use as bounding box]
            (-.05,.05) rectangle (14.65,5.38);

        \begin{scope}[shift={(1.8,.87)},x=.7cm,y=.7cm]
            \draw[axis] (-2.78,0)--(2.85,0)
                node[right=3pt] {$s$};
            \draw[axis] (0,-.13)--(0,4.87)
                node[above=3pt] {$V_\theta$};

            \draw[reference]
                (-2.65,2.65)--(0,0)--(2.65,2.65);
            \draw[line width=1.05pt]
                (-2.65,0)--(0,0)--(2.36,4.72);

            \node[anchor=west,text=black!68]
                at (-2.58,3.13) {$\theta=0$};
            \node[anchor=east]
                at (1.90,4.50) {$\theta=\pi$};
            \node[below left=3pt] at (0,0) {$0$};
        \end{scope}
        \node at (2.10,.20) {$V_\pi(s)=|s|+s$};

        \begin{scope}[shift={(6.30,1.49)},x=.65cm,y=.62cm]
            \draw[axis] (-1.85,-1)--(1.42,-1)
                node[right=3pt] {$x$};
            \draw[axis] (-1.85,-1)--(-1.85,5.35)
                node[above=3pt] {$t$};
            \node[below=3pt] at (0,-1) {$0$};

            \draw[guide,densely dotted]
                (0,-.85)--(0,5.12);

            \draw[guide] (0,1.17)--(1.48,1.17);
            \draw[guide] (0,3.77)--(1.48,3.77);
            \node[anchor=west]
                at (1.58,1.17) {first crossing};
            \node[anchor=west]
                at (1.58,3.77) {second crossing};

            \draw[worldline,direction]
                ({-1.8*sqrt(2)*.45},0)--(0,1.17)
                plot[domain=0:1,samples=101,variable=\u]
                    ({1.8*(sqrt(2)-sqrt(1+(1-2*\u)^2))},
                     {1.17+2.6*\u})
                --({-1.8*sqrt(2)*.45},4.94);

            \draw[
                worldline,
                dash pattern=on 3pt off 2.4pt,
                direction
            ]
                ({1.8*sqrt(2)*.45},0)--(0,1.17)
                plot[domain=0:1,samples=101,variable=\u]
                    ({-1.8*(sqrt(2)-sqrt(1+(1-2*\u)^2))},
                     {1.17+2.6*\u})
                --({1.8*sqrt(2)*.45},4.94);

            \node[below=3pt]
                at ({-1.8*sqrt(2)*.45},0) {$q$};
            \node[below=3pt]
                at ({1.8*sqrt(2)*.45},0) {$\bar q$};
            \node[above=3pt]
                at ({-1.8*sqrt(2)*.45},4.94) {$q$};
            \node[above=3pt]
                at ({1.8*sqrt(2)*.45},4.94) {$\bar q$};

            \pgfmathsetmacro{\turnx}{1.8*(sqrt(2)-1)}
            \draw[guide,densely dotted]
                (-\turnx,2.47)--(1.48,2.47);
            \fill (-\turnx,2.47) circle[radius=1.2pt];
            \fill (\turnx,2.47) circle[radius=1.2pt];

            \node[above left=3pt]
                at (-\turnx,2.47) {$\bar q$};
            \node[above right=3pt]
                at (\turnx,2.47) {$q$};
            \node[anchor=west]
                at (1.58,2.47) {turning points};

            \fill (0,1.17) circle[radius=1.2pt];
            \fill (0,3.77) circle[radius=1.2pt];
        \end{scope}
        \node at (6.30,.20) {classical collision};

       \begin{scope}[xshift=.30cm]

        \draw[axis] (10.10,.68)--(10.10,4.23)
            node[above=3pt] {$M^2$};

        \draw[
            black!53,line width=.4pt,
            dash pattern=on 2.5pt off 2.5pt
        ]
            (10.10,.87)--(14.40,.87);
        \draw[line width=.4pt]
            (10.02,.87)--(10.18,.87);
        \node[anchor=east] at (9.96,.87) {$4m_R^2$};

        \foreach \h in {1.39,1.97,2.52,3.04,3.54,4.02}{
            \draw[level] (10.55,\h)--(11.15,\h);
        }
        \foreach \h in {
            1.04,1.27,1.49,1.70,1.90,2.10,2.29,2.48,
            2.66,2.84,3.02,3.19,3.36,3.53,3.69,3.85,4.01
        }{
            \draw[level] (11.80,\h)--(12.40,\h);
        }

        \path[
            pattern=north east lines,
            pattern color=black!38
        ]
            (13.34,.87) rectangle (14.24,4.03);
        \draw[line width=.75pt]
            (13.34,.87)--(14.24,.87);

        \foreach \x in {10.85,12.10,13.79}{
            \node at (\x,4.40) {$\vdots$};
        }

        \draw[line width=.4pt,->]
            (10.50,4.80)--(12.42,4.80)
            node[midway,above=3pt] {$\theta\to\pi^-$};
        \node at (13.79,4.80) {continuum};
        \node at (11.48,.20) {$\theta<\pi$};
        \node at (13.79,.20) {$\theta=\pi$};
        \end{scope}
    \end{tikzpicture}
    \endgroup
    \caption{
        Half-asymptotic particles at $\theta=\pi$. {\it Left}: the classical interquark potential $V_\pi(s)=|s|+s$ (solid), compared with $V_0(s)=|s|$ (dashed), where $s=x_q-x_{\bar q}$ is the signed quark-antiquark separation. The flat branch allows the particles to separate freely. {\it Middle}: a classical collision, with time running upwards. The quark (solid) and antiquark (dashed) cross, turn back under the confining force, and cross again, emerging in their original order. {\it Right}: as $\theta\to\pi^-$, the discrete meson levels condense into a continuum beginning at $M^2=4m_R^2$. The trajectories and spectral levels are schematic.
    }
    \label{fig:half-asymptotic-particles}
\end{figure}
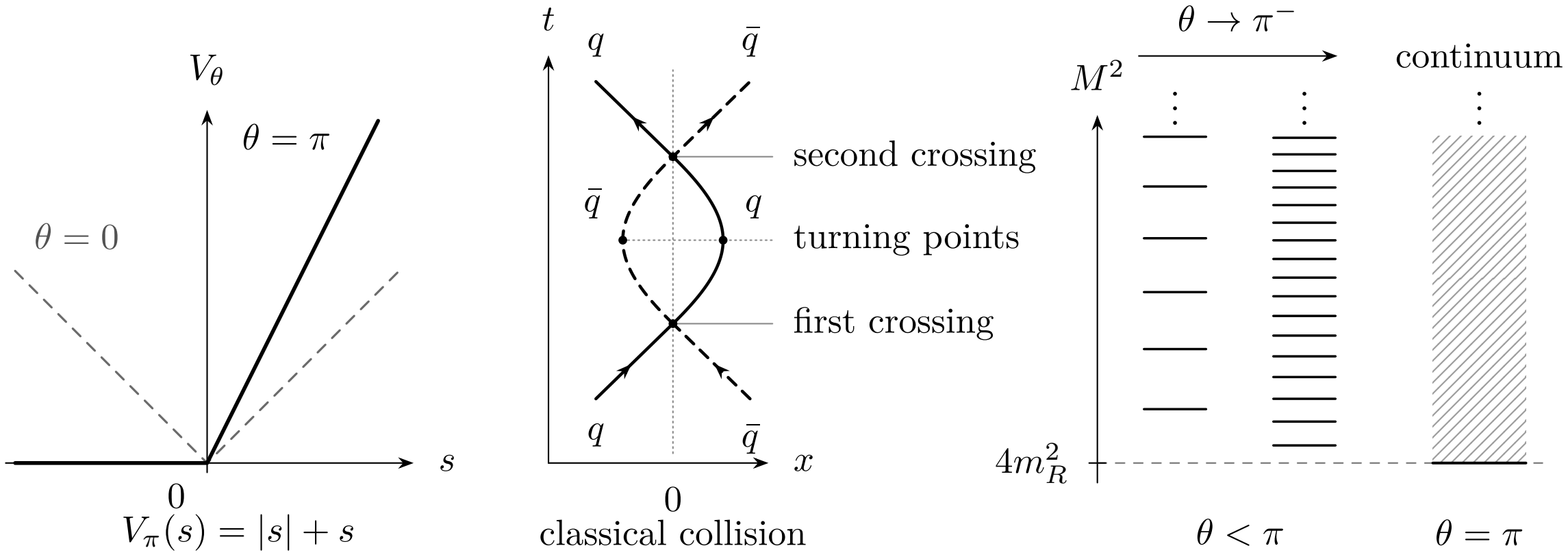

The classical interquark potential takes the form
\begin{equation}\label{classical-interquark-potential}
    V_\theta(s)=|s|+\frac{\theta}{\pi}s\ ,
\end{equation}
where $s=x_q-x_{\bar q}$ is the signed quark-antiquark separation. For $|\theta|<\pi$, the potential is confining in both spatial orderings, with different string tensions for $\theta\neq0$. For $|\theta|>\pi$, the external force exceeds the interquark attraction, and the potential becomes unbounded below in one of the two orderings. At $\theta=\pi$, the force due to the background electric field has the same magnitude as the interquark attraction, and the potential reduces to $V_\pi(s)=|s|+s$ (see the left panel of Fig. \ref{fig:half-asymptotic-particles}). We then encounter an interesting situation: depending on the spatial ordering of the quark and antiquark, the background field either cancels the confining force ($s<0$) or doubles it ($s>0$). The particles can therefore separate freely in one ordering, but reflect off each other when they collide. Classically, they first pass through each other; the confining force then turns them back, so they cross again and separate in their original order (see the middle panel of Fig. \ref{fig:half-asymptotic-particles}).

This is the ``half-asymptotic'' behavior described by Coleman in the massive Schwinger model at $\vartheta=\pi$ \cite{Coleman:1976uz}. A related scattering problem was studied in adjoint QCD$_2$ in \cite{Dubovsky:2018dlk}, where the $\vartheta$-vacuum is defined by external fundamental and antifundamental charges at spatial infinity. In an appropriate approximation, this setting leads to an equation similar to \eqref{tHooft-with-tHeta}; we discuss this connection in Appendix \ref{app:adjoint}.

In \cite{Donahue:2022jxu}, a quantization procedure for the $N$-particle relativistic quantum mechanics, interacting with piecewise linear potential, was proposed and argued to describe this scattering process in the high-energy limit. Another quantum description of this problem is provided by the equation \eqref{tHooft-with-tHeta} at $\theta=\pi$. Above the two-particle threshold $M=2m_R$, shown in the right panel of Fig. \ref{fig:half-asymptotic-particles}, its wavefunctions have incoming and reflected components whose relative phase determines the reflection amplitude. For $\theta$ slightly below $\pi$, the weak confining force at large negative $s$ quantizes this motion, and the reflection phase enters the resulting quantization condition. This provides the connection between the scattering problem at $\theta=\pi$ and the bound-state spectral data obtained above, from which we seek to extract this phase.
\paragraph{Spectral sums.}
First, let us describe the relevant limit of the spectral information we obtained. We approach $\theta=\pi$ at fixed $\alpha>0$, writing $\epsilon=1-\theta/\pi\to0^+$. The exact expressions for the spectral sums develop a common $1/\epsilon$ singularity for $s\geq2$, while the regularized first sum also contains logarithmic terms. Although the individual $\mathtt{j}$-integrals are more singular, the higher-order singularities cancel in the combinations entering the spectral sums. For the first three sums, we obtain the following asymptotic expansions:
\begin{equation}\label{sp-sums-sing-theta-pi}
\begin{aligned}
    G^{(1)}&= \frac{\log(4\pi^2\epsilon/\alpha)-2-\gamma_E}{\epsilon}+\frac{1}{2}\log\epsilon+\mathcal{O}\!\left(1\right)\ ,\\
    G^{(2)}&=\frac{\pi^2}{3\alpha\,\epsilon}+\alpha^2\left(\mathtt{f}_2^2-2\mathtt{f}_4\right)+\left(\frac{\pi^2}{6}-\alpha\right)\mathtt{f}_2+\frac{1}{16}+\frac{\alpha}{12}+\frac{6+\pi^2}{12\alpha}-\frac{7\pi^4}{720\alpha^2}+\mathcal{O}(\epsilon)\ ,\\
    G^{(3)}&=\frac{\pi^4}{15\alpha^2\epsilon}-\alpha^3\left(\mathtt{f}_2^3+3\mathtt{f}_3^2-6\mathtt{f}_2\mathtt{f}_4+2\mathtt{f}_6\right)+\left(\frac{3\alpha^2}{2}-\frac{\pi^2\alpha}{4}\right)(\mathtt{f}_2^2-2\mathtt{f}_4)+\\
    &+\left(\frac{\pi^2}{4}-\frac{3}{2}-\frac{3\alpha}{16}-\frac{\alpha^2}{4}+\frac{7\pi^4}{240\alpha}\right)\mathtt{f}_2+\left(\frac{3\alpha}{2}-\frac{3\alpha^2}{4}-3\zeta(3)\right)\mathtt{f}_3+\\
    &+\frac{\alpha^2}{80}+\frac{35\alpha}{768}+\frac{7}{54}-\frac{\pi^2}{48}+\frac{1}{\alpha}\left(\frac{27}{128}-\frac{\pi^2}{64}-\frac{3\zeta(3)}{8}\right)+\frac{1}{\alpha^2}\left(\frac{3}{2}-\frac{\pi^2}{8}+\frac{3\pi^4}{160}+\frac{3\zeta(3)}{4}\right)-\\
    &-\frac{1}{\alpha^3}\left(\frac{263\pi^6}{60480}+\frac{3\zeta(3)^2}4\right)+\mathcal{O}(\epsilon)\ .
\end{aligned} 
\end{equation}
Here $\mathtt{f}_n=\mathtt{f}_n(\alpha)$ arise from the regularization of the $\mathtt{j}$-integrals as $\theta\to\pi$ and admit the convergent representations
\begin{equation}
    \mathtt{f}_n(\alpha)=(-1)^n\left[\int_0^\infty\limits dt\,\frac{\sinh^{n-1}t\;e^{-nt}}{\alpha\sinh t+t\,e^{t}}+\frac{1}{\alpha^n}\int_0^\infty\limits dt\,\frac{t^n}{\sinh t\,\big(\alpha\sinh t+t\,e^{-t}\big)}\right]\ .
\label{eq:Fn}
\end{equation}

The common $1/\epsilon$ divergence of $G^{(2)}$ and $G^{(3)}$ reflects the condensation of meson levels into a continuum as $\theta\to\pi^-$. For fixed $\alpha>0$, the mass gap remains finite as confinement is lost.

At $\alpha=0$, the gap also closes, and the continuum extends down to zero mass. This endpoint and its counterpart at $\theta=-\pi$ are the two gapless points shown in Fig. \ref{fig:phase-diagram-alpha-theta}. The accumulation of states near zero mass produces an additional infrared enhancement, leading to stronger divergences of the higher inverse moments:
\begin{equation}\label{sums-pi-alpha0}
\begin{aligned}
    G^{(1)}
    &=\frac{1}{\epsilon}\left[-\log\log\frac{2}{\epsilon}+\log(8\pi^2)-2-\gamma_E+\mathcal{O}\!\left(\frac{1}{\log^2(1/\epsilon)}\right)\right]\ ,
    \\
    G^{(2)}
    &=\frac{2\pi^2}{3\epsilon^2\log(2/\epsilon)}\left[1+\mathcal{O}\!\left(\frac{1}{\log(1/\epsilon)}\right)\right]\ ,
    \\
    G^{(3)}
    &=\frac{4\pi^4}{15\epsilon^3\log^2(2/\epsilon)}\left[1+\mathcal{O}\!\left(\frac{1}{\log(1/\epsilon)}\right)\right]\ .
\end{aligned}
\end{equation}
\paragraph{Quantization conditions near $\theta = \pi$.}
We now seek to relate the limiting behavior of spectral data with characteristics of the scattering problem. 
For the following calculation, we write $\theta=\pi(1-\epsilon)$, with $\epsilon\to0^+$. The integral equation in $\nu$-space becomes
\begin{equation}\label{BS-eq-pi}
    \left(\frac{2\alpha}{\pi}+\nu\left(\coth\frac{\pi\nu}{2}-1\right)+ \epsilon \nu\right)\Psi(\nu)=\lambda\int_{-\infty}^\infty\limits d\nu'\frac{\pi(\nu-\nu')}{2\sinh\frac{\pi(\nu-\nu')}{2}}\Psi(\nu')\ .
\end{equation}

Consider first $\epsilon=0$ and $\alpha>0$. At large positive $\nu$, the second term in brackets is exponentially small, and the equation becomes translation invariant. Its asymptotic solutions are plane waves, since
\begin{equation}\label{kernel-FT}
    \int_{-\infty}^\infty\limits d\nu'\frac{\pi(\nu-\nu')}{2\sinh\frac{\pi(\nu-\nu')}{2}}e^{i\nu'\tau}=\frac{\pi e^{i\nu\tau}}{\cosh^2\tau}\ .
\end{equation}
It is therefore convenient to parametrize the energy by
\begin{equation*}
    \lambda=\frac{2\alpha}{\pi^2}\cosh^2\tau=\frac{2m_R^2}{\pi g^2}\cosh^2\tau\ , \qquad M=2m_R\cosh\tau\ , \qquad \tau>0\ .
\end{equation*}
Thus $\tau$ has the physical meaning of the rapidity of either particle in the center-of-mass frame.

The condition of decay at $\nu\to-\infty$ selects a superposition of the two asymptotic waves. Up to an overall normalization, its asymptotic form is
\begin{equation*}
    \Psi(\nu)\sim\cos\bigl(\nu\tau+\delta(\lambda)\bigr)\ , \qquad\nu\to+\infty\ .
\end{equation*}
Taking $e^{-i\nu\tau}$ and $e^{i\nu\tau}$ as the incoming and outgoing waves, respectively, their coefficient ratio defines the reflection amplitude $S(\lambda)=e^{2i\delta(\lambda)}$. The interaction region is therefore characterized, from the asymptotic point of view, by the single phase shift $\delta(\lambda)$.

For small $\epsilon>0$, this form of the solution is still applicable at intermediate $\nu$, where we can neglect both the exponentially suppressed term and the linear term. We must then match it to a decaying solution at large $\nu$, where the $\epsilon\nu$ term must be retained and produces a turning point at $\nu_{\mathrm{t}}=(\pi\lambda-2\alpha/\pi)/\epsilon$. This matching gives the quantization condition in the limit $\epsilon\to0^+$. To construct the large-$\nu$ solution, we neglect the exponentially suppressed term in \eqref{BS-eq-pi} and perform a Fourier transform in $\nu$,
\begin{equation*}
    \psi(t)=\int\limits_{-\infty}^\infty d\nu\,e^{i\nu t}\Psi(\nu)\ .
\end{equation*}
This reduces the large-$\nu$ equation to a first-order ODE in $t$,
\begin{equation}
    \left(\frac{2\alpha}{\pi}-i\epsilon\partial_t\right)\psi(t)=\frac{\pi\lambda}{\cosh^2t}\,\psi(t)\ .
\end{equation}
Up to an overall normalization, its exact solution is
\begin{equation}
    \psi(t)=\exp\left[\frac{2i\alpha}{\pi\epsilon}\left(-t+\cosh^2\tau\,\tanh t\right)\right]\ .
\end{equation}

For fixed $\tau>0$, the inverse Fourier integral can be evaluated by stationary phase in the overlap region $1\ll\nu\ll\epsilon^{-1/2}$. The two stationary points approach $t=\pm\tau$, and their contributions give, up to an overall normalization,
\begin{equation*}
    \Psi(\nu)\sim\cos\left(\nu\tau+\frac{\pi}{4}-\frac{\alpha}{\pi\epsilon}\bigl(\sinh2\tau-2\tau\bigr)\right)\ .
\end{equation*}
Matching this oscillatory phase to the scattering solution gives
\begin{equation}\label{quant-delta}
    \frac{\pi}{4}+\pi n-\frac{\alpha}{\pi\epsilon}\bigl(\sinh2\tau_n-2\tau_n\bigr)=\delta(\lambda_n)+o(1)\ , \qquad \lambda_n=\frac{2\alpha}{\pi^2}\cosh^2\tau_n\ .
\end{equation}
Here the remainder vanishes as $\epsilon\to0^+$ at fixed energy above threshold. The term proportional to $1/\epsilon$ represents propagation through the long, weakly confining region, while $\pi/4$ is the contribution of the smooth turning point. The reflection phase supplies the remaining shift of the quantized levels.

The lowest levels require a little more care, since the two saddle points coalesce at threshold. Expanding $\pi/\cosh^2t=\pi(1-t^2+\mathcal{O}(t^4))$ reduces the large-positive-$\nu$ equation, to leading order, to the Airy equation
\begin{equation}
    -\frac{2\alpha}{\pi}\Psi''(\nu)+\epsilon\nu\Psi(\nu)=\left(\pi\lambda-\frac{2\alpha}{\pi}\right)\Psi(\nu)\ .
\end{equation}
The solution decaying beyond the turning point is proportional to
\begin{equation*}
    \mathrm{Ai}\left[\left(\frac{\pi\epsilon}{2\alpha}\right)^{1/3}\left(\nu-\frac{\pi\lambda-\frac{2\alpha}{\pi}}{\epsilon}\right)\right]\ .
\end{equation*}
At threshold, the wavefunction selected by decay at $\nu\to-\infty$ grows linearly at large positive $\nu$. Matching the Airy solution to this linear asymptote gives, for each fixed $n=0,1,\ldots$ as $\epsilon\to0^+$,
\begin{equation}\label{eq:theta-pi-airy-spectrum}
    \lambda_n=\frac{2\alpha}{\pi^2}+\frac{1}{\pi}\left(\frac{2\alpha}{\pi}\right)^{1/3}\epsilon^{2/3}z_n+\mathcal{O}(\epsilon)\ ,\qquad \mathrm{Ai}(-z_n)=0\ ,
\end{equation}
where $0<z_0<z_1<\dots$. The corresponding meson masses are
\begin{equation}
    M_n=2m_R+\left(\frac{\epsilon^2g^4}{4m_R}\right)^{1/3}z_n+\mathcal{O}(\epsilon)\ .
\end{equation}
At these energies the constituents move nonrelativistically. 

As $\lambda\to 2\alpha/\pi^2$ from above, $S(\lambda)\to-1$, and we choose the phase branch with 
\begin{equation}\label{threshold-phase}
    \delta\left(\frac{2\alpha}{\pi ^2}\right)=-\frac{\pi}{2}\ .
\end{equation}
For fixed $\alpha>0$, the Airy formulas hold for each fixed $n$ as $\epsilon\to0^+$. Their large-$n$ limit agrees with \eqref{quant-delta} in the overlap regime $1\ll n\ll 2\alpha/\pi\epsilon$.

At $\alpha=0$, the two-particle threshold moves to zero and the expansion \eqref{eq:theta-pi-airy-spectrum} breaks down. The exponentially small term $2\nu e^{-\pi\nu}$, neglected in the above analysis, becomes comparable to $\epsilon\nu$ at $\nu\simeq\ell_\theta$, where $\ell_\theta=\frac{1}{\pi}\log\frac{2-\epsilon}{\epsilon}$. Rescaling $\nu=\ell_\theta+\ell_\theta^{1/3}y$ again leads to the Airy equation on the half-line, with the boundary condition $\Psi(0)=0$ in the rescaled variable. Thus, for fixed $n$,
\begin{equation}
    \lambda_n=\frac{\epsilon}{\pi}\left[\ell_\theta+z_n\ell_\theta^{1/3}+o\left(\ell_\theta^{1/3}\right)\right]\ ,\qquad \epsilon\to0^+\ .
\end{equation}
Thus, for every fixed $n$, $M_n^2\sim 2g^2\epsilon\ell_\theta$, with the Airy zeros $z_n$ determining the first subleading term.
\paragraph{Limiting behavior of the spectral determinant.}
We now use the quantization condition \eqref{quant-delta} to relate the reflection phase to the spectral determinant \eqref{FLZ-spectral-determinant}. Away from threshold, the smoothed density of levels is, to the order retained,
\begin{equation}
    \frac{dn}{d\lambda}=\frac{1}{\epsilon}\sqrt{1-\frac{2\alpha}{\pi^2\lambda}}+\frac{1}{\pi}\frac{d\delta}{d\lambda}\ , \qquad \lambda>\frac{2\alpha}{\pi^2}\ .
\end{equation}
The long, weakly confining region produces the $1/\epsilon$ term, while reflection shifts the density by $\delta'(\lambda)/\pi$.

We first take $\rho<0$ and set
\begin{equation*}
    g(\rho,\lambda)=\log\left(1-\frac{\rho}{\lambda}\right)+\frac{\rho}{\lambda}\ .
\end{equation*}
With the normalization \eqref{FLZ-spectral-determinant}, the convergent spectral sum is
\begin{equation}
    \log D(\rho)-\rho D'(0)=\sum_{n=0}^{\infty}g(\rho,\lambda_n)\ ,
\end{equation}
where we have used $D(0)=1$. The subtraction removes the term linear in $\rho$. Applying the Euler-Maclaurin formula and matching its lower endpoint to the Airy spectrum gives
\begin{equation}\label{theta-pi-determinant}
\resizebox{\textwidth}{!}{$
\begin{aligned}
    \log D(\rho)-\rho D'(0)=\frac{1}{\epsilon}\int_{2\alpha/\pi^2}^{\infty}\limits d\lambda\,\sqrt{1-\frac{2\alpha}{\pi^2\lambda}}\, g(\rho,\lambda)+\frac{1}{\pi}\int_{2\alpha/\pi^2}^{\infty}\limits d\lambda\,\frac{d\delta(\lambda)}{d\lambda}\, g(\rho,\lambda)-\frac{1}{4}g(\rho,2\alpha/\pi^2)+o(1)\ .
\end{aligned}
$}
\end{equation}
The last term is the threshold contribution. Its coefficient follows from the Airy offset $n+3/4$: together with the usual Euler-Maclaurin endpoint term, it gives $1/2-3/4=-1/4$.

Differentiating \eqref{theta-pi-determinant} with respect to $\rho$, we obtain
\begin{equation}\label{theta-pi-log-derivative}
\begin{aligned}
    \partial_\rho\log D(\rho)-D'(0)=\frac{\mathcal A_0(\rho)}{\epsilon}+\frac{1}{\pi}\int_{2\alpha/\pi^2}^{\infty}\limits d\lambda\,\frac{d\delta(\lambda)}{d\lambda}\,\partial_\rho g(\rho,\lambda)-\frac{1}{4}\,\partial_\rho g(\rho,2\alpha/\pi^2)+o(1)\ ,
\end{aligned}
\end{equation}
where the integral over the leading density can be evaluated explicitly:
\begin{equation}
    \mathcal A_0(\rho)=\int_{2\alpha/\pi^2}^{\infty}\limits d\lambda\,\sqrt{1-\frac{2\alpha}{\pi^2\lambda}}\,\partial_\rho g(\rho,\lambda)=2\left[\sqrt{1-\frac{2\alpha}{\pi^2\rho}}\,\arccoth\sqrt{1-\frac{2\alpha}{\pi^2\rho}}-1\right]\ .
\end{equation}
For $\rho<0$, the square root exceeds one and $\operatorname{arccoth}$ is real; this fixes the branch for analytic continuation. The apparent singularity at $\rho=0$ is removable, with $\mathcal A_0(0)=0$.

After subtracting the linear normalization term and $\mathcal A_0(\rho)/\epsilon$, the logarithmic derivative has a finite limit. Its imaginary part isolates the scattering information. Indeed,
\begin{equation}
    \mathrm{Im}\,\partial_\rho g(\rho,\lambda)\bigg|_{\rho=\rho_0+i0}=\mathrm{Im}\left(\frac{1}{\lambda}+\frac{1}{\rho_0-\lambda+i0}\right)=-\pi\delta(\lambda-\rho_0)\ .
\end{equation}
The threshold term in \eqref{theta-pi-log-derivative} is real for $\rho_0>2\alpha/\pi^2$, so it does not contribute. We therefore find
\begin{equation}\label{phase-from-determinant}
    \mathrm{Im}\left[\lim_{\epsilon\to0^+}\left(\partial_\rho\log D(\rho)-D'(0)-\frac{\mathcal A_0(\rho)}{\epsilon}\right)\right]_{\rho=\rho_0+i0}=-\frac{d\delta(\rho_0)}{d\rho_0}\ , \qquad \rho_0>\frac{2\alpha}{\pi^2}\ .
\end{equation}
Here the limit $\epsilon\to0^+$ is taken away from the cut, before approaching the real axis from above. Thus the finite part of the determinant determines the energy dependence of the reflection phase; its additive constant is fixed by the threshold value \eqref{threshold-phase}.

The divergent parts of the spectral sums with $s\geq2$ are generated by $\mathcal A_0(\rho)/\epsilon$:
\begin{equation}
    \frac{\mathcal A_0(\rho)}{\epsilon}=-\sum_{s=2}^{\infty}G^{(s)}_{\mathrm{sing}}\,\rho^{s-1}=-\frac{1}{\epsilon}\left(\frac{\pi^2\rho}{3\alpha}+\frac{\pi^4\rho^2}{15\alpha^2}+\frac{2\pi^6\rho^3}{105\alpha^3}+\dots\right)\ ,\qquad |\rho|<\frac{2\alpha}{\pi^2}\ .
\end{equation}
Their general form follows by taking inverse moments of the leading continuum density,
\begin{equation}\label{singular-sums}
\begin{aligned}
    G^{(s)}_{\mathrm{sing}}=\frac{1}{\epsilon}\int_{2\alpha/\pi^2}^{\infty}\limits\frac{d\lambda}{\lambda^s}\sqrt{1-\frac{2\alpha}{\pi^2\lambda}}=\frac{\sqrt{\pi}}{2\epsilon}\left(\frac{\pi^2}{2\alpha}\right)^{s-1}\frac{\Gamma(s-1)}{\Gamma(s+\tfrac{1}{2})}\ , \qquad s\geq2\ .
\end{aligned}
\end{equation}
For $s=2,3$, this reproduces the leading terms in \eqref{sp-sums-sing-theta-pi} and extends the result to all higher spectral sums. The regularized first sum enters through $D'(0)$, whose contribution was separated above.

At $\alpha=0$, the integral in \eqref{singular-sums} diverges at the lower limit. In terms of the integral operator $\hat K$ defined in Appendix \ref{app:logD-logQ-proof}, we have $G^{(s)}=(\pi/2)^s\mathrm{Tr}\,\hat K^s$. Since the kernel decays exponentially, the integration variables in the trace differ by amounts of order unity, whereas the dominant contribution comes from $\nu\gtrsim\ell_\theta$, where $f(\nu)\simeq\epsilon\nu$. We may therefore replace all arguments of $f$ by a common $\nu$ and use \eqref{kernel-FT} to perform the convolutions.
\begin{equation}
    G^{(s)}(0,\theta)\sim\int_{\ell_\theta}^{\infty}\limits\frac{d\nu}{(\epsilon\nu)^s}\int_{-\infty}^{\infty}\limits\frac{dt}{2\pi}\left(\frac{\pi}{\cosh^2 t}\right)^s=\frac{\sqrt{\pi}}{2\epsilon}\left(\frac{\pi}{\epsilon\ell_\theta}\right)^{s-1}\frac{\Gamma(s-1)}{\Gamma(s+\tfrac12)}\ ,\qquad s\geq2\ .
\end{equation}
For $s=2,3$, this reproduces the leading terms in the expansions of the exact spectral sums \eqref{sums-pi-alpha0}.
\paragraph{Scattering phase from spectral data.}
The relation \eqref{FLZ-logD-logQ} expresses the logarithmic derivative of the spectral determinant in terms of the $Q$-functions and allows us to study the scattering phase systematically. Consider first the high-energy expansion \eqref{FLZ-D-large-lambda}. At large negative $\rho$, we have
\begin{equation}
    \partial_\rho\log D(\rho)=\frac{2}{\kappa_\theta}\left[L+\log\frac{4}{\kappa_\theta}-1\right]-\frac{1+\ell_\theta^2}{4\rho}+\partial_\rho\sum_{k=0}^{\infty}\frac{F^{(k)}(L)}{\rho^k}\ , \qquad L=\log(-2\pi e^{\gamma_E}\rho)\ .
\end{equation}
Here $\kappa_\theta=\epsilon(2-\epsilon)$, and the series is understood asymptotically.

To extract the asymptotic series for the phase at large $\rho$, we continue this expansion through the upper half-plane. For $\rho>0$, this replaces $\log(-\rho)$ by $\log\rho-i\pi$ and $L$ by $l-i\pi$, where $l=\log(2\pi e^{\gamma_E}\rho)$. The leading logarithmic term therefore contributes $-2\pi/\kappa_\theta$ to the imaginary part. Since $F^{(k)}$ have real coefficients, the remaining terms can be expressed through the WKB phase polynomials defined in \eqref{FLZ-WKB-Phi-definition}:
\begin{equation}
    \mathrm{Im}\,\partial_\rho\sum_{k=0}^{\infty}\frac{F^{(k)}(l-i\pi)}{\rho^k}=-\frac{\pi}{2}\,\partial_\rho\sum_{k=0}^{\infty}\frac{\Phi_\theta^{(k)}(l)}{\rho^k}\ .
\end{equation}

Combining the divergent terms with the continuum subtraction in \eqref{phase-from-determinant} and taking $\epsilon\to0^+$, we obtain the high-energy behavior 
\begin{equation}\label{high-energy-phase}
    \delta(\rho)=\frac{\pi\rho}{2}-\frac{\alpha}{2\pi}\log\rho+\mathcal{O}(1)\ , \qquad \rho\to+\infty\ .
\end{equation}
With $M^2=2\pi g^2\rho$ and $S=e^{2i\delta}$, the reflection time delay is
\begin{equation}
    \Delta t(M)=2\frac{d\delta}{dM}=\frac{2M}{\pi g^2}\frac{d\delta}{d\rho}=\frac{M}{g^2}-\frac{2m_R^2}{g^2M}+\mathcal{O}\left(\frac{g^2}{M^3}\right)\ .
\end{equation}
Its linear growth agrees with the classical scattering picture: a more energetic pair penetrates farther into the confining branch of the potential and takes longer to return to the asymptotically free region. Further smooth corrections follow from the inverse-power expansion. Note that, just as for WKB-expansion \eqref{FLZ-WKB-full-spectrum}, we expect that expressions for the phase obtained in this way are missing non-perturbative in $1/\lambda$ oscillatory terms. Restoring them would require more detailed analysis, like the one of Section \ref{sec:WKB-spectrum}.

The small-$\lambda$ solutions of the Baxter equation provide complementary information through the spectral sums. Returning to the quantization condition \eqref{quant-delta} and applying the Euler-Maclaurin formula, we obtain for $s\geq2$, as $\epsilon\to0^+$,
\begin{equation}
    G^{(s)}=\sum_{n=0}^{\infty}\lambda_n^{-s}=-\frac{1}{4}\left(\frac{2\alpha}{\pi^2}\right)^{-s}+\frac{1}{\pi}\int_{2\alpha/\pi^2}^{\infty}\limits\frac{d\lambda}{\lambda^s}\,\frac{d\delta(\lambda)}{d\lambda}+\frac{1}{\epsilon}\int_{2\alpha/\pi^2}^{\infty}\limits\frac{d\lambda}{\lambda^s}\,\sqrt{1-\frac{2\alpha}{\pi^2\lambda}}+o(1)\ .
\end{equation}
The first term combines the Euler--Maclaurin boundary contribution with the correction from extending the continuum integral down to threshold. Its coefficient $-1/4$ is fixed by the same Airy matching as in the determinant calculation above. The last integral reproduces the divergent contribution $G^{(s)}_{\mathrm{sing}}$ given in \eqref{singular-sums}.

The finite part, therefore, determines an inverse moment of the phase derivative,
\begin{equation}
    \frac{1}{\pi}\int_{2\alpha/\pi^2}^{\infty}\limits\frac{d\lambda}{\lambda^s}\,\frac{d\delta(\lambda)}{d\lambda}=\lim_{\epsilon\to0^+}\left[G^{(s)}-G^{(s)}_{\mathrm{sing}}\right]+\frac{1}{4}\left(\frac{2\alpha}{\pi^2}\right)^{-s}\ ,\qquad s\geq2\ .
\end{equation}

In particular, the finite terms of $G^{(2)}$ and $G^{(3)}$ in \eqref{sp-sums-sing-theta-pi} give two explicit moments of the full phase derivative. The weight $\lambda^{-s}$ increasingly emphasizes the two-particle threshold as $s$ grows, so these relations constrain the phase at energies where the high-energy expansion is not applicable. The upshot is that the exact results obtained using the FLZ integrability of our equation allow us to study both the bound-state spectrum at generic $\theta$ and the scattering problem at $\theta=\pi$.
\section{Non-perturbative corrections for WKB spectrum}\label{sec:WKB-spectrum}
In this section we explain the leading terms in the large-$n$ expansion of the eigenvalues from a more conventional WKB perspective and derive the oscillating (non-perturbative in $1/n$) corrections, mentioned in \eqref{FLZ-WKB-full-spectrum}. The parameters $(\alpha,\theta)$ are held fixed 
on Fig. \ref{fig:phase-diagram-alpha-theta}.
\paragraph{Leading order for smooth terms.}
For highly excited states, the wavefunction $\phi(x)$ is highly oscillatory, with a local wavelength of order $1/\lambda$. Let us look for a solution of the form
\begin{equation*}
    \phi(x)=\exp\left(i\int^x dt\,p(t,\lambda)\right)\ , \qquad p(x,\lambda)=\sum_{j=-1}^{\infty}\lambda^{-j}p_j(x)\ .
\end{equation*}
Assuming that the coefficients $p_j$ do not grow too fast at complex infinity, one can compute the leading bulk action of the integral operator in \eqref{tHooft-with-tHeta} by closing the contour in the half-plane selected by the sign of the local momentum. Picking up the residue at $y=x$ gives the local WKB approximation
\begin{equation}
\begin{aligned}
    -\fint_{-\infty}^{\infty}\limits dy\,\frac{\exp\left(i\int^y dt\,p(t,\lambda)\right)}{(x-y)^2}
    &=\pi|p(x,\lambda)|\,\exp\left(i\int^x dt\,p(t,\lambda)\right)\ ,
    \\
    i\theta\frac{d}{dx}\exp\left(i\int^x dt\,p(t,\lambda)\right)
    &=-\theta p(x,\lambda)\,\exp\left(i\int^x dt\,p(t,\lambda)\right)\ .
\end{aligned}
\end{equation}
Endpoint contributions are omitted at this stage and will be included by matching below. We thus find that in the bulk the solution is approximated by a linear combination of two WKB solutions with
\begin{equation}\label{wkbmomenta}
    p_+(x,\lambda)=\frac{2\pi^2\lambda-\dfrac{\alpha}{x(1-x)}}{\pi-\theta}\ , \qquad p_-(x,\lambda)=-\frac{2\pi^2\lambda-\dfrac{\alpha}{x(1-x)}}{\pi+\theta}\ .
\end{equation}
The background field gives different local wavelengths to the two WKB branches. Reversing $\theta$ exchanges the branches, so their total contribution to the semiclassical phase volume is even in $\theta$.

The integrated density of states at large $\lambda$ is determined by the usual semiclassical Weyl law and is proportional to the available phase-space volume, up to $\mathcal{O}(1)$ corrections that depend on the boundary conditions. To count the states below $\lambda$, we sum over both propagation directions and exclude endpoint regions of width $x_*$, chosen proportional to $\lambda^{-1}$:
\begin{equation}
    n(\lambda)=\frac{1}{2\pi}\sum_{\pm}\int_{x_*}^{1-x_*}\limits dx\int_0^{|p_\pm(x,\lambda)|}\limits dp+\mathcal O(1)=\frac{2\pi^2\lambda}{\pi^2-\theta^2}-\frac{\alpha}{\pi^2-\theta^2}\int_{x_*}^{1-x_*}\limits\frac{dx}{x(1-x)}+\mathcal O(1)\ .
\end{equation}
The integral diverges if the cutoff is removed, precisely where the bulk WKB approximation fails. Since the endpoint regions have width of order $\lambda^{-1}$,
\begin{equation*}
    \int_{x_*}^{1-x_*}\limits\frac{dx}{x(1-x)}=2\log\frac{1-x_*}{x_*}=2\log\lambda+\mathcal O(1)\ .
\end{equation*}
Inverting the relation between $n$ and $\lambda$, we obtain
\begin{equation}\label{lambda-n}
    \lambda_n=\frac{\kappa_\theta n}{2}+\frac{\alpha}{\pi^2}\log n+\mathcal O(1)\ , \qquad \kappa_\theta=1-\frac{\theta^2}{\pi^2}\ .
\end{equation}
This reproduces the first terms of the expansion \eqref{FLZ-WKB-eigenvalues} obtained from the logarithmic-derivative relation \eqref{FLZ-logD-logQ}. The phase-volume estimate fixes the leading level spacing and the logarithmic correction. The constant term is determined by the endpoint reflection phases, which we calculate below. Retaining subleading contributions, including the coupling between the endpoints, also gives access to other corrections. Thus, as $|\theta|\to\pi$, the asymptotic level spacing vanishes despite the persistence of a nonzero color string tension.

The leading term in \eqref{lambda-n} admits a simple physical interpretation. Introducing the effective string tensions corresponding to the two spatial orderings of the quark and antiquark
\begin{equation}
    \sigma_\pm=\frac{g^2}{2}\left(1\pm\frac{\theta}{\pi}\right)\ ,
\end{equation}
we observe that the asymptotic slope of the meson Regge trajectory is determined by their harmonic mean,
\begin{equation}
    \frac{M_n^2}{2\pi n}\rightarrow\frac{2\sigma_+\sigma_-}{\sigma_++\sigma_-}=\frac{g^2}{2}\kappa_\theta,\qquad n\rightarrow\infty\ .
\end{equation}
Their arithmetic mean, on the other hand, coincides with the fundamental non-Abelian string tension, $(\sigma_++\sigma_-)/2=g^2/2$, which remains independent of the external field. Interestingly, the ratio of the harmonic to the arithmetic mean, $\kappa_\theta=1-\theta^2/\pi^2$, exhibits precisely the same field dependence as the ratio of the effective to the fundamental string tension for open strings attached to a D-brane in a constant electric field, $T_{\rm eff}/T_{\rm F}=1-(\mathcal{E}/\mathcal{E}_{\rm crit})^2$ \cite{Gukov:1997tt}\footnote{We thank Igor R. Klebanov for bringing our attention to this problem.}. We return to this analogy in the Discussion \ref{sec:discussion}.

The expansion is taken at fixed $\alpha$ and $\theta$. For heavy quarks, $\alpha\gg1$, the low-lying mesons admit a weak-coupling expansion in the vicinity of the two-particle threshold. At sufficiently high excitation, the linear term $\kappa_\theta n/2$ again dominates; a sufficient condition is $\alpha\log n\ll\kappa_\theta n$. The relation between the weak-coupling and semiclassical expansions at $\theta=0$ was studied in \cite{Ziyatdinov:2010vg}.
\paragraph{Endpoint matching and quantization.}
We first determine the $\mathcal O(1)$ contribution to the quantization law. This requires matching the bulk WKB solution to the solutions near the endpoints.

There one can consider an approximate equation retaining the singular mass term and the constant term from the opposite endpoint. For example, near $x=0$,
\begin{equation*}
    \frac{\alpha}{x(1-x)}=\frac{\alpha}{x}+\alpha+\alpha x+\mathcal O\left(x^2\right)\ .
\end{equation*}
One can show that terms starting with $\alpha x$ will only contribute to the smooth $1/n^2$ part of the dispersion law, obtained from FLZ integrability; since our primary goal is to reproduce the oscillations, we will not need it.

Defining
\begin{equation*}
    \widetilde\lambda=\lambda-\frac{\alpha}{2\pi^2}\ , \qquad u=2\pi^2\widetilde\lambda\,x\ ,
\end{equation*}
we obtain the approximate equation
\begin{equation}\label{one-endpoint}
    F(u)=\frac{\alpha}{u}F(u)+i\theta F'(u)-\fint_0^\infty\limits dv\,\frac{F(v)}{(u-v)^2}\ .
\end{equation}
We have extended the integration range from $2\pi^2\widetilde\lambda$ to infinity. This equation describes the endpoint layer $x=\mathcal O\left(\lambda^{-1}\right)$; its large-$u$ expansion will be matched to the bulk in the overlap $1\ll u\ll\lambda$.

For the Mellin transform
\begin{equation*}
    \widehat F(s)=\int_0^\infty\limits du\,u^{s-1}F(u)\ ,
\end{equation*}
a first-order difference equation follows from \eqref{one-endpoint}:
\begin{equation}
    \widehat F\left(-\frac{i(\nu+2i)}{2}\right)=\frac{\pi}{2}f(\nu)\widehat F\left(-\frac{i\nu}{2}\right)\ ,
\end{equation}
where $f$ is defined in \eqref{FLZ-Q-f-definition}. Up to the coefficient and the inverse, this is \eqref{shift-eq-forS}.\footnote{The fact that the large-$\lambda$ $S$-function solves the one-endpoint problem was also noted in \cite{Fateev:2009jf} in the special case considered there.} We can therefore write the solution, with a convenient overall normalization, as
\begin{equation}
\resizebox{\textwidth}{!}{$
\begin{aligned}
    \widehat F\left(\frac{1+i\nu}{2}\right)=\frac{(2\pi^2)^{\frac{1+i\nu}{2}}}{S_{0,\theta}(-\nu+i)}=(2\pi^2)^{\frac{1+i\nu}{2}}\exp\Bigg[-\frac{i}{4}\int_{\mathbb{R}-i0} dt\,\log\frac{4\pi}{f(t)}\left(\tanh\frac{\pi(t+\nu)}2-\tanh\frac{\pi t}2\right)\Bigg]\ .
\end{aligned}
$}
\end{equation}
The contour prescription is inherited from the integral representation of $S_{0,\theta}$ \eqref{S0-integral-representation}. The inverse Mellin transform reads
\begin{equation*}
    F(u)=\frac{1}{4\pi}\int_{-\infty}^{\infty}\limits d\nu\, u^{-\frac{1+i\nu}{2}} \widehat F\left(\frac{1+i\nu}{2}\right)\ .
\end{equation*}
To match to the bulk WKB asymptotics, we need the solution at $u\gg1$. It can be evaluated by the saddle-point method. The stationarity condition is
\begin{equation}
    -\log\frac{u}{2\pi^2}+\int_{\mathbb R-i0}dt\,\frac{\pi}{4\cosh^2\!\frac{\pi(t+\nu)}2}\log\frac{f(t)}{4\pi}=0\ .
\end{equation}
At large $|\nu|$, the kernel localizes the integral near $t=-\nu$. Evaluating the logarithm there and replacing $\coth(\pi t/2)$ by $-\mathrm{sgn}\,\nu$ gives
\begin{equation}
    \int_{-\infty}^{\infty}\limits dt\,\frac{\pi}{4\cosh^2\!\frac{\pi(t+\nu)}2}\log\frac{f(t)}{4\pi}=
    \begin{cases}
        \log\frac{\nu(\pi+\theta)+2\alpha}{4\pi^2}+\mathcal O\left(\nu^{-2}\right)\ , & \nu\to+\infty\ ,\\
        \log\frac{-\nu(\pi-\theta)+2\alpha}{4\pi^2}+\mathcal O\left(\nu^{-2}\right)\ , & \nu\to-\infty\ .
    \end{cases}
\end{equation}
For large $u$, there are therefore two saddle points,
\begin{equation}
    \nu_p=\frac{2(u-\alpha)}{\pi+\theta}+\mathcal O\left(\frac{1}{u}\right)\ , \qquad \nu_n=-\frac{2(u-\alpha)}{\pi-\theta}+\mathcal O\left(\frac{1}{u}\right)\ .
\end{equation}
The saddle positions determine the two WKB branches. Their relative phase also depends on the constant terms in the exponent, which do not enter the stationarity condition. We now evaluate these terms.

For real $\nu$, the $t$ contour can be brought to the real axis. To evaluate the integrand at the saddles, we first write
\begin{equation*}
\begin{aligned}
    \int_{-\infty}^{\infty}\limits dt\,\log\frac{4\pi}{f(t)}\left(\tanh\frac{\pi(t+\nu)}2-\tanh\frac{\pi t}2\right)=2\int_{-\nu}^{0}\limits dt\,\log\frac{4\pi}{f(t)}+J(\nu)-J(0)\ ,
\end{aligned}
\end{equation*}
where
\begin{equation*}
    J(\nu)=\int_{-\infty}^{\infty}\limits dt\,\log\frac{4\pi}{f(t)}\left(\tanh\frac{\pi(t+\nu)}2-\mathrm{sgn}(t+\nu)\right)\ .
\end{equation*}
Since $J(\nu)=\mathcal O(|\nu|^{-1})$, we only need the remaining integral through constant order
\begin{equation*}
\begin{aligned}
    \int_{-\nu}^{0}\limits dt\,\log\frac{4\pi}{f(t)}
    &=
    \mathrm{sgn}\,\nu\int_0^{|\nu|}\limits dt\,
    \left[\log\frac{\left|\left(1+\tfrac{\mathrm{sgn}\,\nu\,\theta}{\pi}\right)t+\tfrac{2\alpha}{\pi}\right|}{f(-\mathrm{sgn}\,\nu\, t)}+\log\frac{4\pi}{\left|\left(1+\tfrac{\mathrm{sgn}\,\nu\,\theta}{\pi}\right)t+\tfrac{2\alpha}{\pi}\right|}\right]=
    \\
    &=
    \mathrm{sgn}\,\nu\int_0^\infty\limits dt\,\log\frac{\left|\left(1+\tfrac{\mathrm{sgn}\,\nu\,\theta}{\pi}\right)t+\tfrac{2\alpha}{\pi}\right|}{f(-\mathrm{sgn}\,\nu\, t)}-\nu\left[\log\frac{(\pi+\mathrm{sgn}\,\nu\,\theta)|\nu|}{4\pi^2}-1\right]-
    \\
    &-\frac{2\mathrm{sgn}\,\nu\,\alpha}{\pi+\mathrm{sgn}\,\nu\,\theta}\left[\log\frac{(\pi+\mathrm{sgn}\,\nu\,\theta)|\nu|}{2|\alpha|}+1\right]+\mathcal O\left(\frac{1}{|\nu|}\right)\ .
\end{aligned}
\end{equation*}
The absolute values keep the comparison integrals real for negative $\alpha$; their logarithmic singularities are integrable. Terms containing $\alpha\log|\alpha|$ are understood by continuity at $\alpha=0$.

The term $J(0)$ is a common constant for both saddles. Define the real endpoint phases by
\begin{equation}\label{wkb-eta-definition}
\begin{aligned}
    \eta_\pm=\frac{J(0)}4\pm\frac{1}{2}\int_0^\infty\limits dt\,\log\frac{\left|\left(1\mp\tfrac{\theta}{\pi}\right)t+\tfrac{2\alpha}{\pi}\right|}{f(\pm t)}\mp\frac{\alpha(1-\log|\alpha|)}{\pi\mp\theta}\ .
\end{aligned}
\end{equation}
The exponents of the Mellin integrand at the two saddles then read
\begin{equation*}
\begin{aligned}
    \nu=\nu_p:\quad&\frac{1}{2}\log\frac{2\pi^2}{u}-\frac{i(u-\alpha\log u)}{\pi+\theta}+i\eta_-+\mathcal O\left(\frac{1}{u}\right)\ ,
    \\
    \nu=\nu_n:\quad&\frac{1}{2}\log\frac{2\pi^2}{u}+\frac{i(u-\alpha\log u)}{\pi-\theta}+i\eta_++\mathcal O\left(\frac{1}{u}\right)\ .
\end{aligned}
\end{equation*}
Their leading oscillating parts coincide with the integrals of the bulk momenta $p_{\mp}$ in \eqref{wkbmomenta}. Evaluating the inverse Mellin transform by stationary phase, we obtain
\begin{equation}
\resizebox{\textwidth}{!}{$
\begin{aligned}
    F(u)=\frac{1}{\sqrt{1+\tfrac{\theta}{\pi}}}\exp\left[\frac{i\pi}{4}-\frac{i(u-\alpha\log u)}{\pi+\theta}+i\eta_-\right]+\frac{1}{\sqrt{1-\tfrac{\theta}{\pi}}}\exp\left[-\frac{i\pi}{4}+\frac{i(u-\alpha\log u)}{\pi-\theta}+i\eta_+\right]+\mathcal O\left(\frac{1}{u}\right)\ .
\end{aligned}
$}
\end{equation}
The Gaussian saddle factors combine with $\sqrt{2\pi^2/u}$ to give the displayed amplitudes. These compensate for the different group velocities, giving equal incoming and reflected fluxes. Near the right endpoint, the solution is $\bar F(U)=F(U)^*$, where $U=2\pi^2\widetilde\lambda(1-x)$.

We match $AF\left(2\pi^2\widetilde\lambda x\right)$ and $B\bar F\left(2\pi^2\widetilde\lambda(1-x)\right)$ to the same bulk solution in their respective overlap regions. The bulk actions are
\begin{equation*}
    \int^x dt\,p_\pm(t,\lambda)=\pm\frac{2\pi^2\lambda x-\alpha\log[x/(1-x)]}{\pi\mp\theta}+\mathrm{const}\ .
\end{equation*}
In particular, the propagation across the interval retains $2\pi^2\lambda$, whereas the local endpoint scale is $2\pi^2\widetilde\lambda$. Matching gives the quantization law including the constant term,
\begin{equation}
    \frac{2\pi^2\lambda_n-2\alpha\log\left(2\pi^2\widetilde\lambda_n\right)}{\pi^2-\theta^2}=n+\frac{1}{2}+\frac{\eta_--\eta_+}{\pi}+o(1)\ .
\end{equation}
Equivalently,
\begin{equation}
    \lambda_n=\frac{\kappa_\theta}{2}\left(n+\frac{1}{2}+\frac{\eta_--\eta_+}{\pi}\right)+\frac{\alpha}{\pi^2}\log\left(\pi^2\kappa_\theta n\right)+o(1)\ .
\end{equation}
This independently fixes the constant left undetermined by the phase-volume estimate. In the FLZ notation, the endpoint phase difference satisfies
\begin{equation}
    \eta_--\eta_+=\frac{\pi}{4}\left(1+\ell_\theta^2\right)+\frac{2\alpha}{\pi\kappa_\theta}\left[1-\log(2\pi^2)+2it_1(\alpha,\theta)\right]\ ,
\end{equation}
which follows by integration by parts in \eqref{wkb-eta-definition} and the integral representation of $t_1$ \eqref{S0-t-odd-coefficients}. Substitution reproduces the shifted excitation number $\mathfrak n_\theta$ \eqref{FLZ-WKB-shifted-index} in \eqref{FLZ-WKB-eigenvalues}.
\paragraph{Oscillating terms.}
The oscillating terms announced in \eqref{FLZ-WKB-full-spectrum} first appear at order $1/n^2$ and are not recovered by the inverse-power expansion used in the logarithmic-derivative formulas. They arise from the direct coupling between the two endpoint regions, omitted in the one-endpoint problem \eqref{one-endpoint}.

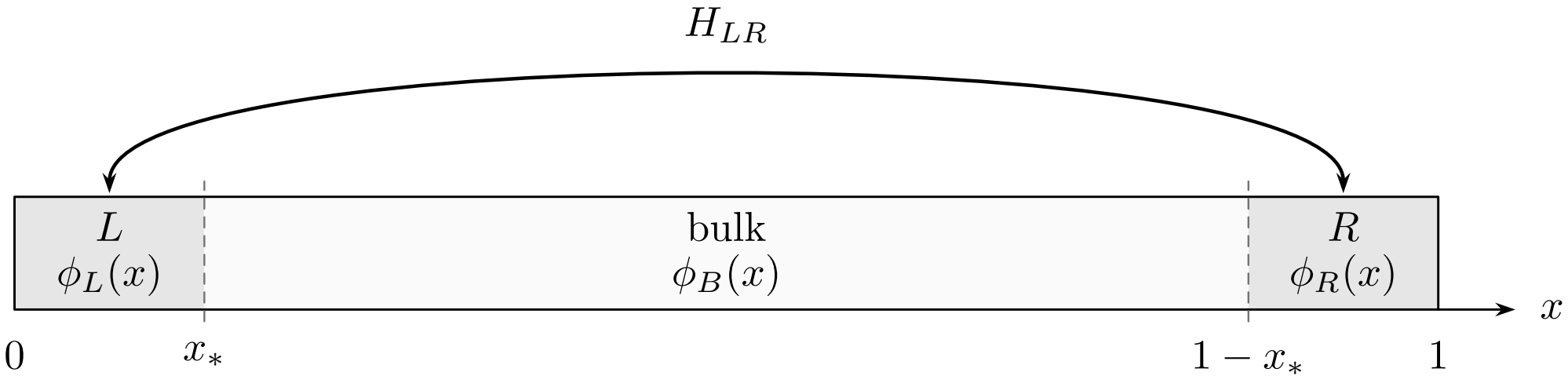
\begin{figure}[t]
    \centering
    \begin{tikzpicture}[
        x=1cm,y=1cm,
        font=\small,
        line cap=round,line join=round,
        >={Stealth[length=1.7mm,width=1.15mm]},
        cutoff/.style={
            black!55,line width=.45pt,
            dash pattern=on 2.5pt off 2pt
        }
    ]
        \fill[black!10] (0,0) rectangle (1.6,.95);
        \fill[black!2] (1.6,0) rectangle (10.4,.95);
        \fill[black!10] (10.4,0) rectangle (12,.95);
        \draw[line width=.55pt] (0,0) rectangle (12,.95);

        \draw[cutoff] (1.6,-.10)--(1.6,1.08);
        \draw[cutoff] (10.4,-.10)--(10.4,1.08);

        \node at (.8,.70) {$L$};
        \node at (6,.70) {bulk};
        \node at (11.2,.70) {$R$};

        \node at (.8,.29) {$\phi_L(x)$};
        \node at (6,.29) {$\phi_B(x)$};
        \node at (11.2,.29) {$\phi_R(x)$};

        \draw[line width=.55pt,->] (12,0)--(12.65,0)
            node[right=2pt] {$x$};

        \node[below=4pt] at (0,0) {$0$};
        \node[below=4pt] at (1.6,0) {$x_*$};
        \node[below=4pt] at (10.4,0) {$1-x_*$};
        \node[below=4pt] at (12,0) {$1$};

        \draw[<->,line width=.85pt]
            (.8,.98)
            .. controls (.8,2.30) and (11.2,2.30) ..
            (11.2,.98)
            node[pos=.5,above=4pt] {$H_{LR}$};
    \end{tikzpicture}
    \caption{
        Decomposition of the momentum-fraction interval into the endpoint regions $L,R$ and the bulk. The dashed lines mark the matching cutoffs. The arc represents the direct coupling $H_{LR}$ between the endpoint regions, which produces the leading oscillating correction to the spectrum. The endpoint regions are enlarged for clarity.
    }
    \label{fig:endpoint-coupling}
\end{figure}

The matching fixes the relative phase between the endpoint solutions:
\begin{equation}\label{B-over-A}
    \frac{B}{A}=\exp\left(i\left[n(\pi+\theta)+\frac{\theta}{2}+\eta_-+\eta_++\frac{\theta}{\pi}(\eta_--\eta_+)\right]\right)[1+o(1)]\ .
\end{equation}
To evaluate the coupling, we divide the interval $(0,1)$ into two endpoint regions $L,R$ and the bulk, as shown in Fig. \ref{fig:endpoint-coupling}, and write
\begin{equation*}
    \phi(x)=\phi_L(x)+\phi_R(x)+\phi_B(x)\ .
\end{equation*}

In this decomposition, the Hamiltonian is a $3\times3$ block matrix. The preceding construction accounts for bulk propagation and the separate endpoint reflections. The leading direct coupling between the two endpoint regions comes from the $LR$ and $RL$ blocks of the integral operator. For $x\in L$ and $y\in R$, we may replace $(x-y)^2$ by $1$, giving the contribution $-\int_Rdy\,\phi(y)$ to the equation in $L$; the reverse contribution is its Hermitian conjugate. Introducing the indicator functions $\chi_L,\chi_R$ of the endpoint intervals, the retained coupling is
\begin{equation}
    H_{LR}=-\ket{\chi_L}\bra{\chi_R}-\ket{\chi_R}\bra{\chi_L}\ .
\end{equation}
The endpoint layers have width of order $\lambda^{-1}$, and each endpoint overlap contributes one inverse power of $\lambda$. Their direct coupling therefore first shifts the eigenvalues at order $\lambda^{-2}$. Treating it in first-order perturbation theory gives
\begin{equation}\label{1storderPTcorrection}
\begin{aligned}
    2\pi^2\delta\lambda_n=-\frac{1}{\|\phi_n\|^2}\left(\prd{\phi_n}{\chi_L}\prd{\chi_R}{\phi_n}+\mathrm{c.c.}\right)=-2\mathrm{Re}\frac{\prd{\phi_n}{\chi_L}\prd{\chi_R}{\phi_n}}{\|\phi_n\|^2}\ .
\end{aligned}
\end{equation}
The scalar products can be evaluated from the explicit endpoint solutions:
\begin{equation}
\begin{aligned}
    \prd{\chi_L}{\phi_n}&=\int_Ldx\,\phi_n(x)\simeq\frac{A}{2\pi^2\widetilde\lambda_n}\int_0^\infty\limits du\,F(u)\ ,
    \\
    \prd{\chi_R}{\phi_n}&=\int_Rdx\,\phi_n(x)\simeq\frac{B}{2\pi^2\widetilde\lambda_n}\int_0^\infty\limits dU\,\bar F(U)\ .
\end{aligned}
\end{equation}
The terms depending on the cutoff cancel against the bulk contribution. We define the oscillatory integral by continuing $\widehat F(s)$ to $s=1$:
\begin{equation*}
    \int_0^\infty\limits du\,F(u)\equiv\lim_{r\to0^+}\int_0^\infty\limits du\,e^{-ru}F(u)=\widehat F(1)\ .
\end{equation*}
The Mellin transform at $s=1$ is fixed by \eqref{S0-even-coefficients} and the shift relation for $S_{0,\theta}$ \eqref{shift-eq-forS}:
\begin{equation}
\resizebox{\textwidth}{!}{$
\begin{aligned}
    \int_0^\infty\limits du\,F(u)=\frac{2\pi^2}{S_{0,\theta}(2i)}=(1+\alpha)e^{-s_0(\alpha,\theta)}=\sqrt{2\pi^2(1+\alpha)}\exp\left[-\frac{i}{\pi}\int_0^\infty\limits\frac{dt}{\sinh2t}\log\frac{\alpha+t\coth t+\theta t/\pi}{\alpha+t\coth t-\theta t/\pi}\right]\ .
\end{aligned}
$}
\end{equation}
The integral of $\bar F$ contains the complex conjugate of this phase factor. The norm is determined at leading order by the bulk solution:
\begin{equation*}
    \|\phi_n\|^2=\frac{2|A|^2}{\kappa_\theta}[1+o(1)]\ .
\end{equation*}
The real part in \eqref{1storderPTcorrection} depends on $B/A$, given in \eqref{B-over-A}. Collecting the factors, we obtain
\begin{equation}
    \delta\lambda_n=-\frac{\kappa_\theta(1+\alpha)}{(2\pi^2\lambda_n)^2}(-1)^n\cos\bigl(n\theta+\delta_\theta(\alpha)\bigr)+o\left(\lambda_n^{-2}\right)\ ,
\end{equation}
where the phase announced in \eqref{FLZ-WKB-phase} is
\begin{equation*}
\begin{aligned}
    \delta_\theta(\alpha)=\frac\theta2+\left(1+\frac\theta\pi\right)\eta_-+\left(1-\frac\theta\pi\right)\eta_++\frac2\pi\int_0^\infty\limits\frac{dt}{\sinh2t}\log\frac{\alpha+t\coth t+\theta t/\pi}{\alpha+t\coth t-\theta t/\pi}\ .
\end{aligned}
\end{equation*}
Replacing $\lambda_n$ in the leading prefactor by $\mathfrak n_\theta/2$ gives
\begin{equation}
    \delta\lambda_n=-\frac{\kappa_\theta(1+\alpha)}{\pi^4\mathfrak n_\theta^2}(-1)^n\cos\bigl(n\theta+\delta_\theta(\alpha)\bigr)+o\left(\mathfrak n_\theta^{-2}\right)\ ,
\end{equation}
reproducing \eqref{FLZ-WKB-full-spectrum}. The oscillation is an interference effect between the two endpoint contributions. The background field changes their relative phase, producing the modulation $\cos(n\theta+\delta_\theta)$. At $\theta=0$, $\delta_0(\alpha)=0$ and the usual alternating correction of \cite{Litvinov:2024riz} is recovered. Moreover, $\delta_{-\theta}(\alpha)=-\delta_\theta(\alpha)$ on the branch continuous from $\theta=0$, so this correction respects the evenness of the spectrum in $\theta$.
\section{Discussion}\label{sec:discussion}
An external electric field considerably enriches the physics of the 't Hooft model while preserving its integrability in the FLZ sense. Remarkably, despite the loss of parity symmetry, central to the original FLZ construction, the identity \eqref{FLZ-logD-logQ} still relates the entire meson spectrum to the local behavior of the Baxter $Q$-functions near a few distinguished points in the complex $\nu$-plane.

Considerable progress towards understanding the origin of such identities has recently been made independently in \cite{Litvinov:2026axc,Boldis:2026eiv}. These works clarified the connection with the theory of completely integrable Fredholm operators and established sufficient conditions for the existence of local relations between spectral determinants and Baxter $Q$-functions. The full range of applicability of such relations is still poorly understood.

Solvability of two-dimensional gauge theories in the planar limit relies heavily on the absence of propagating gluons in two dimensions. Therefore, physics of our model, which we were able to analyze using the FLZ approach, is very different from higher-dimensional QCD. However, formal structures, similar to the ones that appear in the context of FLZ integrability also arise when studying different questions in three- and four-dimensional gauge theories.

One example is provided by the three-dimensional ABJM theory. In its Fermi gas formulation \cite{Marino:2011eh}, the grand canonical partition function is given by a Fredholm determinant (see also \cite{Ambrosino:2023dik}). As already observed in \cite{Kallen:2013qla}, the corresponding spectral problem leads to a Baxter equation closely resembling that of the 't Hooft model. In terms of the off-shell wavefunctions constructed in \cite{Marino:2016rsq}, the results of \cite{Hatsuda:2012hm,Hatsuda:2012dt} admit a particularly simple interpretation. The ratio of the spectral determinants at opposite values of the fugacity is simply the ratio of the corresponding Baxter wavefunctions evaluated at the origin.

A somewhat different example arises in four-dimensional pure $\mathcal N=2$ supersymmetric Yang--Mills theory with gauge group $SU(2)$. In the Nekrasov--Shatashvili limit, the quantum Seiberg--Witten curve can be written in the form of the modified Mathieu equation \cite{Grassi:2019coc}. The spectral determinant of the corresponding Schr\"odinger operator is proportional to the Wronskian of the two canonically normalized solutions decaying at opposite ends of the real axis. Within the ODE/IM correspondence, this Wronskian is identified with the Baxter $Q$-function of Liouville theory at the self-dual point $b=1$ (i.e. with the central charge $c=25$) \cite{Fioravanti:2019vxi}.

Let us finally mention several directions in which the present work could be extended.
\begin{itemize}
    \item Computing the oscillating corrections to the eigenvalues studied in Section \ref{sec:WKB-spectrum} required a nontrivial analysis. Unlike the case without the external field, where they can be found by analyzing odd and even parts of the spectrum separately, we were not able to obtain them using the formulas from FLZ integrability; it would be nice to find a more direct and systematic approach. In fact their appearance can be traced to continuation prescription \eqref{FLZ-WKB-continuation}: exponential corrections are characteristic of Stokes phenomena that appear when one analytically continues the asymptotic series. These are typically associated with singularities of the Borel-resummed series, which can be determined by large-order behaviour of $1/\lambda$ series. Preliminary numerical analysis indeed indicates that there are branch cuts in the Borel plane, starting at the point $\frac{2\pi i}{1+\theta/\pi}$. The corresponding non-perturbative terms then behave as $\frac{2\pi i \lambda_n}{1+\theta/\pi} \approx i(\pi-\theta)n$, which matches the frequency $(\pi-\theta)$ of the oscillating corrections we found. It would be interesting to develop this perspective further and reproduce the results of Section \ref{sec:WKB-spectrum} in more detail.
    \item There might be a way to develop an exact description for the problem with dynamical $U(1)$ gauge factor. The complications that we encountered in our analysis were mostly related to trying to account for effects localized at small lightcone momenta in lightcone quantization. One might expect that there is a way to circumvent these difficulties, for example, treating it in the axial gauge and standard equal-time quantization.
    \item 
    
    It would be interesting to understand whether FLZ integrability has any implications beyond the planar bound-state problem. Even in the absence of an external field, the calculation of $1/N$ corrections to the planar limit, such as meson scattering amplitudes (see \cite{Kochergin:2024quv}), requires knowledge of the meson wavefunctions. A natural question is whether the Baxter equation can be used to develop efficient numerical approximations to the 't Hooft wavefunctions. Some preliminary results in this direction were presented in \cite{Fateev:2009jf,Ambrosino:2023dik}, but a systematic approach is still lacking. 
    \item A phenomenon similar to our $\theta=\pi$ regime  was studied in open string theory in \cite{Gukov:1997tt, Klebanov:2000pp}. When introducing the electric flux in the worldvolume of a D-brane, above a critical value, an instability appears in the spectrum of open strings that are attached to it, related to the fact that their endpoints are of opposite charge and the electric field tears them apart. A specific limiting procedure, when string tension goes to infinity while the field approaches critical, produces ``non-commutative open string theory'' \cite{Seiberg:2000ms, Klebanov:2000pp, Gopakumar:2000na}, where the open strings have finite renormalized tension and a discrete spectrum. This might be analogous to a certain double scaling limit of our problem in which $\alpha\to 0$ and $\theta\to\pi$ simultaneously, approaching the endpoint of the critical line $\alpha_{\rm crit}(\theta)$. It would be interesting to explore this connection further.
\end{itemize}
\section*{Acknowledgements}
We thank Sergei Dubovsky, Victor Gorbenko, Igor R. Klebanov, Ilia Kochergin, Alexey Litvinov, Egor Shestopalov, and Andrei V. Smilga for fruitful discussions. We are especially grateful to Alexey Litvinov for his keen interest in this work and to Igor R. Klebanov and Andrei V. Smilga for their helpful comments on the draft. We also acknowledge the use of AI models from Anthropic (Claude Opus 5.5-5.6, Fable 5-5.2) and OpenAI (ChatGPT Astra 6.0-6.3) in the preparation of this work for literature analysis, producing figures for the paper, cross-checking calculations, and helping to develop some of the analytic arguments. AK and PM thank OpenAI for providing access to ChatGPT through its ChatGPT for Academic Researchers program. AA was supported by the European Research Council (ERC) under the European Union's Horizon 2020 research and innovation programme (grant agreement No 101115511). AK and PM are supported in part by the National Science Foundation grant PHY-2609862, Simons Foundation grant 917464 and Simons Foundation International grant SFI-MPS-QCD-00014867-01 (Simons Collaboration on Confinement and QCD Strings). 
\appendix
\section{Comments on dynamical \texorpdfstring{$U(1)$}{} case}\label{app:dynamicalU1}
We showed in the main text that, at leading order, discarding certain parton-number changing corrections, we have a theory of non-interacting mesons. It means that the lightcone Hamiltonian can be written as 
\begin{equation}
    \mathcal{P}_+(\theta)=\int\limits_0^\infty\frac{dq}{2q}\sum\limits_{n}M_n^2A_n^\dagger(q)A_n(q)\ ,
\end{equation}
where $M_n^2=2\pi g^2\lambda_n$ is expressed in terms of the eigenvalues of the problem \eqref{tHooft-with-tHeta} and $A_n^\dagger,\,A_n$ are meson creation/annihilation operators; $q$ takes all possible values for lightcone momentum $\mathcal{P}_-$ of each meson. The eigenstates will be denoted as $A^\dagger_n(k)\ket{0}=\ket{n;k}$; if it is clear from the context, lightcone momentum $k$ will be omitted.

Now we discuss contributions to the lightcone Hamiltonian of $SU(N) \times U(1)$ theory, which include $j_{\rm{rest}}$, defined in \eqref{j-fourier}. The external field term reads
\begin{equation}\label{ext-cor}
    e\mathcal{E}\int\limits_{-\infty}^{\infty}dq\,i\delta'(q)j_{\rm{rest}}(q)\ ,
\end{equation}
while from the Coulomb interaction we have
\begin{equation}\label{coulomb-cor}
    \frac{e^2}{2}\int\limits_0^\infty\frac{dq}{2\pi}\,q^{-2}\left(j_{\rm{diag}}(q)j_{\rm{rest}}^\dagger(q)+j_{\rm{rest}}(q)j_{\rm{diag}}^\dagger(q)\right)+\frac{e^2}{2}\int\limits_0^\infty\frac{dq}{2\pi}\,q^{-2}j_{\rm{rest}}(q)j_{\rm{rest}}^\dagger(q)\ .
\end{equation}
Operator $j_{\rm{rest}} (q)$ takes us away from the one-meson sector, but in a controlled way. To leading order in $N$, it creates/annihilates a quark-antiquark state with momentum $q$ and unit wavefunction. One can check by comparing the matrix elements that at leading order in $1/N$ (for $q>0$; for $q<0$, it is a conjugate operator)
\begin{equation}
    j_{\rm{rest}}(q)=\sqrt{Nq}\sum\limits_n\underbrace{\left(\int\limits_0^1dx\,\phi^*_n(x)\right)}_{\equiv c_n^*}A^\dagger_{n}(q)\ .
\end{equation}
Similarly, $j_{\rm{diag}}$ is quadratic in meson operators; it takes the form
\begin{equation}
    j_{\rm{diag}}(q)=\sum\limits_{m,n}\int\limits dk\,h_{mn}(k,q)A_m^\dagger(k+q) A_n(k)
\end{equation}
with some function $h$ that we do not write explicitly. The last term in \eqref{coulomb-cor} is the simplest to understand. It acts on one-meson states by projection onto a state with fixed lightcone momentum and unit wavefunction (which we denote as $\ket{\mathbf{1};k}$):
\begin{equation}
    \frac{e^2}{2\pi}\int dq\,q^{-2}j_{\rm{rest}}(q) j_{\rm{rest}}^\dagger(q)\ket{l;k}=\frac{e^2N}{2\pi k}\prd{\mathbf{1}}{l}\left(\sum\limits_n\ket{n} \bra{n}\right)\ket{\mathbf{1};k}\ .
\end{equation}
Note that it survives in the planar limit with fixed $e^2N$. So it simply adds the ``projector term'' $\gamma \int  d x\,\phi(x)$ to the equation \eqref{tHooft-with-tHeta}.  The lightcone Hamiltonian, accounting for this projector term, will be denoted by $\mathcal{P}_+^\text{proj}(\theta)$ in what follows. The total Hamiltonian then reads
\begin{equation}\label{meson-ham}
    \mathcal{P}^{\rm tot}_+=\mathcal{P}_+^{\rm proj}(\theta)+\frac{1}{\sqrt{N}} \mathcal{P}^{(3)}_{+,\rm{Coulomb}}+\sqrt{N}  \mathcal{P}^{(1)}_{+,\rm{ext}}
\end{equation}
with $(3),(1)$ denoting the order in meson creation/annihilation operators. $\mathcal{P}^{(3)}$ comes from the first term in \eqref{coulomb-cor}, and $\mathcal{P}^{(1)}$ from \eqref{ext-cor}.

Decompose the space of states into one-meson states and the complement: $V=V_{1}\oplus W$. The lightcone Hamiltonian is then a $2\times2$ matrix:
\begin{equation*}
\mathcal{P}^{\rm tot}_{+} = 
\begin{pmatrix}
   \mathcal{P}_{(1,1)}^{\rm proj} & \mathcal{P}_{(1,W)}\\
   \mathcal{P}_{(W,1)} & \mathcal{P}_{(W,W)} \\
\end{pmatrix}\ .
\end{equation*}
By writing down the eigenvalue equation $\mathcal{P}_+^{\rm tot} \ket{\phi} = E \ket{\phi}$ and eliminating the component along $W$, we can obtain the effective Hamiltonian in 1-meson sector
\begin{equation}\label{eff-ham}
    \mathcal{P}_{(1,1)}(E)=\mathcal{P}_{(1,1)}^{\rm{proj}}(\theta)+\mathcal{P}_{(1,W)}(E-\mathcal{P}_{(W,W)})^{-1}\mathcal{P}_{(W,1)}\ .
\end{equation}
$\mathcal{P}_{(W,W)}$ has a term $\mathcal{P}^{\rm proj}_{(W,W)}$, diagonal in the mesonic basis, and the term changing the number of mesons by $1$ (the same structure as \eqref{meson-ham}). We can expand in the off-diagonal part to get the usual series for the ``resolvent''
\begin{equation}\label{buterbrod-series}
   (E-\mathcal{P}_{(W,W)})^{-1}=(E-\mathcal{P}^{\rm proj}_{(W,W)})^{-1}+(E-\mathcal{P}^{\rm proj}_{(W,W)})^{-1}(\sqrt{N}\mathcal{P}^{(1)}_{(W,W)}+\frac{1}{\sqrt{N}}\mathcal{P}^{(3)}_{(W,W)})(E-\mathcal{P}^{\rm proj}_{(W,W)})^{-1}+\dots
\end{equation}
Meson number changing operator $\mathcal{P}^{(3)}$ is suppressed at large $N$.  On the other hand, $\mathcal{P}^{(1)}$ is enhanced in $N$, but it creates/annihilates a meson with very small (lightcone) momentum since the external field has support at $q = 0$. 

In order to avoid $1/N$ suppression, the intermediate states contributing to the sum should only have additional mesons with lightcone momenta $q<\Lambda$, for small cutoff $\Lambda$. In particular, the diagonal part of the lightcone Hamiltonian acts on such states by a large number $\geq \frac{M_n^2}{2\Lambda}$, where $M_n$ are meson masses in the external field. This means that we can neglect $E$ in the series above (we consider corrections to the energies of mesons, which have finite lightcone momenta), and the effective Hamiltonian becomes $E$-independent\footnote{Since vacuum energy receives large corrections, it is true if we measure all energies with respect to the vacuum.}.

Let us start with the first correction to $\mathcal{P}_{(1,1)}$. It involves intermediate states with 1 additional meson. If we take $\mathcal{P}^{(3)}$ in both factors $\mathcal{P}_{(1,W)}$ in \eqref{eff-ham}, it is suppressed in $1/N$. If we take $\mathcal{P}^{(1)}$ in both off-diagonal blocks of \eqref{eff-ham}, it acts on meson states as
\begin{equation}
\begin{aligned}
    &\sim(e\mathcal{E})^2N\int\limits_{0}^{\infty}dq\,i\delta'(q)\int\limits_{0}^{\infty}dk\,i\delta'(k)\sqrt{kq}\sum\limits_{l,m}A_l(k)\frac{2q}{M_m^2}A_m^\dagger(q)c_lc_m^*\ket{n}= 
    \\
    &=\sum\limits_m(e \mathcal{E})^2N\int\limits_{0}^{\infty}dq\,i\delta'(q)\int\limits_{0}^{\infty}dk\,i\delta'(k)\sqrt{kq}\frac{2q|c_m|^2}{M_m^2}\delta(q-k)\ket{n}\ .
\end{aligned}
\end{equation}
It thus shifts all meson energies, as well as the vacuum, by the same amount (``vacuum polarization''). If we take $\mathcal{P}^{(1)}$ and $\mathcal{P}^{(3)}$, we get
\begin{multline}
  e\mathcal{E}\cdot e^2N\int\limits dk\,k^{-2}j_{\mathrm{diag}}(k)\sum\limits_lc_l\sqrt{k}A_l(k)\int\limits dq\,i\delta'(q)\sum\limits_m\sqrt{q}c_m^*A_m^\dagger(q) \frac{2q}{M_m^2}\ket{n}=
  \\
  =e\mathcal{E}\cdot e^2N\sum\limits_m\int dq\,q^{-2}\,j_{\mathrm{diag}}(q)\,c^*_mc_m\, q\,i\delta'(q)\frac{2q}{M_m^2}\ket{n}=e\mathcal{E} \cdot e^2N\sum\limits_m\frac{|c_m|^2}{M_m^2}\int dq\,i\delta'(q)j_{\mathrm{diag}}(q)\ket{n}\ .
\end{multline}
In the terms we wrote down, the singular Coulomb kernel $k^{-2}$ cancels with $q$-factors. If we commuted $A_l$ with $A_n^\dagger$ instead of $A_m^\dagger(k)$, we would not get rid of the small $q$-suppression.

Note that this has the same form as the external field contribution to the one-meson Hamiltonian. Thus, it simply renormalizes the $\theta$-parameter according to
\begin{equation}
    \theta\to\theta\left(1-\gamma\sum\limits_m\frac{|c_m|^2}{2\pi^2\lambda_m}\right)\ .
\end{equation}
This is the same renormalization considered by \cite{Burkardt:1997bw} in the Schwinger model. Note that the eigenvalues and matrix elements $c_m$ need to be computed from the 't Hooft operator $\mathcal{H}^{\rm{proj}}_\theta=\mathcal{H}_\theta+\gamma\ket{\mathbf{1}}\bra{\mathbf{1}}$ with the background field and the projector term included. It can also be expressed in terms of an analogous sum for the external field problem \eqref{tHooft-with-tHeta} (without the projector): we have
\begin{equation}
    \sum\frac{|c_m|^2}{2\pi^2\lambda_m}=\bra{\mathbf{1}}\frac{1}{\mathcal{H}^{\rm{proj}}_\theta}\ket{\mathbf{1}}=\frac{\bra{\mathbf{1}}\mathcal{H}_\theta^{-1}\ket{\mathbf{1}}}{1+\gamma\bra{\mathbf{1}}\mathcal{H}_\theta^{-1}\ket{\mathbf{1}}}=\frac{\sum\frac{|c^{(0)}_m|^2}{2\pi^2\lambda^{(0)}_m}}{1+\gamma\sum\frac{|c^{(0)}_m|^2}{2\pi^2\lambda^{(0)}_m}}\ .
\end{equation}
Moreover, these can actually be written explicitly as an integral
\begin{equation}
    \sum\frac{|c^{(0)}_m|^2}{2\pi^2\lambda^{(0)}_m}=\frac{1}{8}\int d\nu\left(\frac{\nu}{\sinh\frac{\pi\nu}{2}}\right)^2\frac{1}{\left(\frac{2\alpha}{\pi}+\nu\coth\frac{\pi\nu}{2}-\frac{\theta}{\pi}\nu\right)}\ .
\end{equation}
so, it is not necessary to solve explicitly for the spectrum in an external field, as suggested in \cite{Burkardt:1997bw}. 

Multi-soft-meson contributions in \eqref{buterbrod-series} that have equal number of $\mathcal{P}^{(1)}$ and $\mathcal{P}^{(3)}$ terms are of the same order as the one we considered --- they are not suppressed in small momenta of the mesons or $1/N$. In principle one needs to sum over all these contributions. Restriction to intermediate states with one additional meson (truncation of \eqref{buterbrod-series}) can be done only when $\theta$ is small. 

What this calculation demonstrates to all orders is that without the dynamical field $(\gamma=0)$, both the projector term and the corrections from soft mesons vanish --- they require Abelian Coulomb interaction terms. Non-Abelian Coulomb terms, which we discarded from the very beginning, are further suppressed in $1/N$ or soft momenta, so they can not bring these corrections. This supports the statement near \eqref{tHooft-with-tHeta}.
\section{Expansions of the Baxter \texorpdfstring{$Q$}{}-functions}\label{app:Baxter-Q}
In this appendix, we construct the small- and large-$\lambda$ expansions of the Baxter $Q$-functions, extending the approach of \cite{Fateev:2009jf,Litvinov:2024riz} to nonzero $\theta$. We work in the stable discrete-spectrum region $|\theta|<\pi$ and $\alpha>\alpha_{\mathrm{crit}}(\theta)$. We impose the analyticity and growth conditions of Section \ref{sec:FLZ-Q} and the normalization conditions \eqref{normalization-conditions}.

Near $\lambda=0$, the Baxter $Q$-functions admit the Taylor expansions
\begin{equation*}
    Q_\pm(\nu|\lambda)=\sum_{k=0}^{\infty}Q_\pm^{(k)}(\nu)\lambda^k\ , \qquad Q_+^{(0)}(\nu)=\nu\ ,\qquad Q_-^{(0)}(\nu)=1\ .
\end{equation*}

For fixed $\nu$ and $\lambda\to-\infty$, we seek asymptotic expansions of the form
\begin{equation*}
    Q_\pm(\nu|\lambda)\sim\sum_{\sigma=\pm1}(-\lambda)^{-i\sigma\nu/2} \sum_{k=0}^{\infty}\frac{q_{\pm,\sigma}^{(k)}(\nu,\log(-\lambda))}{\lambda^k}\ .
\end{equation*}
The coefficients $q_{\pm,\sigma}^{(k)}$ are polynomials in $\log(-\lambda)$ with $\nu$-dependent coefficients; the dependence on $\alpha$ and $\theta$ is suppressed throughout.

In the following subsections, we construct these series by combining suitable solutions of the TQ equation with $2i$-periodic coefficients. Cancellation of the apparent poles ensures the required analyticity, and the normalization conditions fix the remaining freedom.
\subsection{Small-\texorpdfstring{$\lambda$}{lambda} expansion}\label{app:small-lambda-Q}
\paragraph{Hypergeometric building blocks.}  
We start with two elementary solutions of the TQ equation \eqref{FLZ-TQ}, obtained by replacing $x$ and $z$ with their $\theta$-dependent counterparts:
\begin{equation}\label{Xi_and_Sigma-def}
\resizebox{\textwidth}{!}{$
\begin{aligned}
    \Xi(\nu|\alpha,\theta)&=\left(\nu+\alpha x_\theta\right)\sum_{k=0}^{\infty}\frac{\left(1+\frac{i(\nu+\alpha x_\theta)}{2}\right)_k}{k!(k+1)!}(-iz_\theta)^k=\left(\nu+\alpha x_\theta\right)F\left(\genfrac{}{}{0pt}{1}{1+\frac{i\left(\nu+\alpha x_\theta\right)}{2}}{2}\Biggl|-iz_\theta\right)\ ,
    \\
    \Sigma(\nu|\alpha,\theta)&=1+\sum_{k=1}^{\infty}\frac{\left(\frac{i(\nu+\alpha x_\theta)}{2}\right)_k}{k!(k-1)!}(-iz_\theta)^k\biggl[\psi\left(k+\frac{i(\nu+\alpha x_\theta)}{2}\right)-\psi(k)-\psi(k+1)+\psi\left(\frac{1}{2}\right)+\log16\biggr]\ .
\end{aligned}
$}
\end{equation}
Here $x_\theta$ and $z_\theta$ are defined in \eqref{FLZ-x-z}, $(a)_k$ denotes the Pochhammer symbol, $\psi$ is the digamma function, and  $F\left(\genfrac{}{}{0pt}{1}{a}{b}\big|c\right)$ is the confluent hypergeometric function. The dependence of $\Xi$ and $\Sigma$ on $\lambda$ through $z_\theta$ is left implicit.

The functions \eqref{Xi_and_Sigma-def} satisfy the following reflection identities under $(\nu,\theta)\to(-\nu,-\theta)$:
\begin{equation}\label{Xi-reflection}
    e^{-iz_\theta/2}\Xi(-\nu|\alpha,-\theta)=-e^{iz_\theta/2}\Xi(\nu|\alpha,\theta)\ ,
\end{equation}
and
\begin{equation}\label{Sigma-Xi-relation}
    e^{iz_\theta/2}\Sigma(\nu|\alpha,\theta)-e^{-iz_\theta/2}\Sigma(-\nu|\alpha,-\theta)=\frac{i\pi^3\lambda}{2}\frac{x_\theta}{\tanh\frac{\pi(\nu+\alpha x_\theta)}{2}}\, e^{iz_\theta/2}\Xi(\nu|\alpha,\theta)\ .
\end{equation}
The first identity follows directly from the Kummer transformation of the confluent hypergeometric function.
\paragraph{The modified digamma function.} Following \cite{Litvinov:2024riz}, we modify the second solution by replacing the digamma function in \eqref{Xi_and_Sigma-def} according to
\begin{equation}\label{psi-replacement}
    \psi\left(k+\frac{i(\nu+\alpha x_\theta)}{2}\right)\longmapsto\uppsi_{\alpha,\theta}\big(\nu-2i(k-1)\big)\ , \qquad k=1,2,\ldots\ ,
\end{equation}
where the function $\uppsi_{\alpha,\theta}(\nu)$ satisfies the functional relation
\begin{equation}\label{Psi-equation}
    \uppsi_{\alpha,\theta}(\nu+2i)=\uppsi_{\alpha,\theta}(\nu)+\frac{2i}{\nu+\alpha x_\theta}\ .
\end{equation}
The main idea is to replace the ordinary digamma function with a function that satisfies the same shift relation but possesses better analytic properties. For nonzero $\alpha$, the original digamma function in \eqref{Xi_and_Sigma-def} develops singularities that accumulate near the poles of $x_\theta$. We therefore seek a function $\uppsi_{\alpha,\theta}(\nu)$ that is analytic in the fundamental strip $0\leq\mathrm{Im}\,\nu<2$ and has at most logarithmic growth as $|\mathrm{Re}\,\nu|\to\infty$, uniformly in this strip. Together with regularity on the lower boundary, these conditions reduce the $2i$-periodic ambiguity of \eqref{Psi-equation} to an additive constant. The resulting function admits the integral representation
\begin{equation}\label{psi-alpha-integral-representation}
\begin{aligned}
    \uppsi_{\alpha,\theta}(\nu+i)=-\gamma_E-\log 4+\frac{1}{2}\int_{-\infty-i\epsilon}^{\infty-i\epsilon}\limits d \nu'\,\frac{1-\frac{\theta}{\pi}\tanh\frac{\pi\nu'}{2}}{\nu'+\left(\frac{2\alpha}{\pi}-\frac{\theta}{\pi}\nu'\right)\tanh\frac{\pi\nu'}{2}}\left(\tanh\frac{\pi\nu'}{2}-\tanh\frac{\pi(\nu'-\nu)}{2}\right)\ .
\end{aligned}
\end{equation}
In the parameter region considered here, the only real pole of the integrand is at $\nu'=0$, and the integration contour passes below it. 

The additive constant in \eqref{psi-alpha-integral-representation} is chosen such that
\begin{equation}
    \uppsi_{\alpha,\theta}(i)=\psi\left(\frac{1}{2}\right)=-\gamma_E-\log4\ ,\qquad \uppsi_{0,\theta}(\nu)=\psi\left(1+\frac{i\nu}{2}\right)\ .
\end{equation}
Indeed, for $\alpha=0$ the $\theta$-dependence of the integrand cancels, and the modified function reduces to the ordinary digamma function.

The functional relation \eqref{Psi-equation} also determines the meromorphic continuation of $\uppsi_{\alpha,\theta}(\nu)$ beyond the fundamental strip. In particular, its regularity at $\nu=0$ implies a simple pole at $\nu=2i$, with residue
\begin{equation}
    \underset{\nu=2i}{\operatorname{Res}}\,\uppsi_{\alpha,\theta}(\nu)=\frac{2i}{1+\alpha}\ .
\end{equation}
Additional poles may appear in the lower half-plane at zeros of $\nu+\alpha x_\theta$. In the modified series, these poles are canceled by zeros of the Pochhammer factors in \eqref{Xi_and_Sigma-def}. The remaining apparent poles at $\nu_\pm^*$ are removed below by taking suitable linear combinations.

The modified digamma function also satisfies the reflection identity
\begin{equation}\label{second-psi-relation}
\begin{aligned}
    \uppsi_{\alpha,\theta}(\nu)-\uppsi_{\alpha,-\theta}(-\nu)=2i\left(\frac{\pi}{2(1+\alpha)}\coth\frac{\pi\nu}{2}-\frac{1-\frac{\theta}{\pi}\tanh\frac{\pi\nu}{2}}{\nu+\left(\frac{2\alpha}{\pi}-\frac{\theta}{\pi}\nu\right)\tanh\frac{\pi\nu}{2}}\right)\ .
\end{aligned}
\end{equation}
This identity holds in the parameter region of bound states. Its continuation beyond this region may require additional residue contributions when poles cross the integration contour.

From now on, we use the same notation $\Sigma(\nu|\alpha,\theta)$ for the series obtained after the replacement \eqref{psi-replacement}. Using \eqref{second-psi-relation}, we obtain
\begin{equation}\label{Sigma-Xi-relation-2}
\begin{aligned}
    e^{iz_\theta/2}\Sigma(\nu|\alpha,\theta)-e^{-iz_\theta/2}\Sigma(-\nu|\alpha,-\theta)=\frac{i\pi^2\lambda}{1+\alpha}\frac{1}{1-\frac{\theta}{2}x}\,e^{iz_\theta/2}\Xi(\nu|\alpha,\theta)\ .
\end{aligned}
\end{equation}
\paragraph{Local expansion at the apparent singularities.} The functions $x_\theta$ and $z_\theta$ have poles at
\begin{equation}\label{fake-poles}
    \nu_\pm^*=\ell_\theta\pm i\ ,\qquad\ell_\theta=\frac{1}{\pi}\log\frac{\pi+\theta}{\pi-\theta}\ ,
\end{equation}
where $|\theta|<\pi$. These points will play an important role in the construction of the regular $Q$-functions.

Unlike $x_\theta$ and $z_\theta$, the modified digamma function $\uppsi_{\alpha,\theta}(\nu)$ is analytic at these points. Indeed, regularity at $\nu_+^*$ follows from the integral representation \eqref{psi-alpha-integral-representation}, while regularity at $\nu_-^*$ follows from the functional relation \eqref{Psi-equation}. We can therefore introduce the Taylor expansions
\begin{equation}\label{psi-local-expansion}
    \uppsi_{\alpha,\theta}(\nu)=\sum_{k=0}^{\infty}\uppsi_{k,\theta}^{\pm}(\nu-\nu_\pm^*)^k\ .
\end{equation}
The coefficients can be obtained by expanding the integral representation \eqref{psi-alpha-integral-representation}. In particular, the first few coefficients at $\nu_+^*$ are
\begin{equation}\label{psi-coefficients-even}
\begin{aligned}
    \uppsi_{0,\theta}^{+}&=-\gamma_E-\log4+\frac{\theta}{2\pi}\int_{-\infty-i\epsilon}^{\infty-i\epsilon}\limits d\nu'\,\frac{1}{\nu'+\left(\frac{2\alpha}{\pi}-\frac{\theta}{\pi}\nu'\right)\tanh\frac{\pi\nu'}{2}}\frac{1}{\cosh^2\frac{\pi\nu'}{2}}\ ,
    \\
    \uppsi_{2,\theta}^{+}&=\frac{\pi^2-\theta^2}{8}\int_{-\infty-i\epsilon}^{\infty-i\epsilon}\limits d\nu'\,\frac{1}{\nu'+\left(\frac{2\alpha}{\pi}-\frac{\theta}{\pi}\nu'\right)\tanh\frac{\pi\nu'}{2}}\frac{\tanh\frac{\pi\nu'}{2}-\frac{\theta}{\pi}}{\cosh^2\frac{\pi\nu'}{2}\left(1-\frac{\theta}{\pi}\tanh\frac{\pi\nu'}{2}\right)^2}\ .
\end{aligned}
\end{equation}
Similarly, for the odd coefficients we find
\begin{equation}\label{psi-coefficients-odd}
\resizebox{\textwidth}{!}{$
\begin{aligned}
    \uppsi_{1,\theta}^{+}&=\frac{\pi(\pi^2-\theta^2)}{4}\int_{-\infty-i\epsilon}^{\infty-i\epsilon}\limits d\nu'\,\frac{1-\frac{\theta}{\pi}\tanh\frac{\pi\nu'}{2}}{\nu'+\left(\frac{2\alpha}{\pi}-\frac{\theta}{\pi}\nu'\right)\tanh\frac{\pi\nu'}{2}}\frac{1}{\left(\pi\cosh\frac{\pi\nu'}{2}-\theta\sinh\frac{\pi\nu'}{2}\right)^2}\ ,
    \\
    \uppsi_{3,\theta}^{+}&=\frac{\pi^3(\pi^2-\theta^2)}{48}\int_{-\infty-i\epsilon}^{\infty-i\epsilon}\limits d\nu'\,\frac{1-\frac{\theta}{\pi}\tanh\frac{\pi\nu'}{2}}{\nu'+\left(\frac{2\alpha}{\pi}-\frac{\theta}{\pi}\nu'\right)\tanh\frac{\pi\nu'}{2}}\frac{(\pi^2+\theta^2)\cosh\pi\nu'-2\pi\theta\sinh\pi\nu'-2(\pi^2-\theta^2)}{\left(\pi\cosh\frac{\pi\nu'}{2}-\theta\sinh\frac{\pi\nu'}{2}\right)^4}\ .
\end{aligned}$}
\end{equation}
Higher coefficients can be obtained systematically by differentiating \eqref{psi-alpha-integral-representation}. The contour integrals above can equivalently be expressed as principal-value integrals along the real axis, supplemented by $i\pi$ times the residue at the origin. 

Following \cite{Litvinov:2024riz}, we introduce the integrals $\mathtt{u}_k(\alpha,\theta)$ ($k=1,2,\ldots$), which generalize $\mathtt{u}_{2k-1}(\alpha)$ of the undeformed $\theta=0$ model:
\begin{equation}\label{deformed-u-integrals}
\begin{aligned}
    \mathtt{u}_{2k-1}(\alpha,\theta)
    &=\left(1-\frac{\theta^2}{\pi^2}\right)^k\int_{-\infty}^{\infty}\limits dt\, \frac{\sinh^2t}{t\left(\cosh t-\frac{\theta}{\pi}\sinh t\right)^{2k-1}\left[\alpha\sinh t+t\left(\cosh t-\frac{\theta}{\pi}\sinh t\right)\right]}\ ,
    \\
    \mathtt{u}_{2k}(\alpha,\theta)
    &=\left(1-\frac{\theta^2}{\pi^2}\right)^k\fint_{-\infty}^{\infty}\limits dt\,\frac{\sinh t}{t\left(\cosh t-\frac{\theta}{\pi}\sinh t\right)^{2k}\left[\alpha\sinh t+t\left(\cosh t-\frac{\theta}{\pi}\sinh t\right)\right]}\ .
\end{aligned}
\end{equation}
We will also need
\begin{equation}\label{deformed-u-zero}
    \mathtt{u}_0(\alpha,\theta)=\left(\frac{\theta}{\pi}\right)^2\int_{-\infty}^{\infty}\limits dt\,\frac{t\tanh t}{\left(\alpha\sinh t+t\cosh t\right)^2-(\frac{\theta t}{\pi}\sinh t)^2}\ .
\end{equation}
These integrals satisfy
\begin{equation}
\begin{aligned}
    \mathtt{u}_{2k-1}(\alpha,-\theta)
    &=\mathtt{u}_{2k-1}(\alpha,\theta)\ , \qquad \mathtt{u}_{2k-1}(\alpha,0)=\mathtt{u}_{2k-1}(\alpha)\ , 
    \\
    \mathtt{u}_{2k}(\alpha,-\theta)
    &=-\mathtt{u}_{2k}(\alpha,\theta)\ , \qquad \mathtt{u}_{2k}(\alpha,0)=0\ , \qquad \mathtt{u}_0(\alpha,0)=0\ .
\end{aligned}
\end{equation}
Using the integral representations above, one obtains
\begin{equation}\label{psi-u-relations}
\begin{aligned}
    \uppsi_{0,\theta}^{+}+\uppsi_{0,-\theta}^{+}
    &=-2\gamma_E-\log16+\mathtt{u}_0(\alpha,\theta)\ ,
    \\
    \uppsi_{1,\theta}^{+}-\uppsi_{1,-\theta}^{+}
    &=-\mathrm{Im}\,\zeta\left(2,\frac{1}{2}+\frac{i\ell_\theta}{2}\right)-\frac{\pi\alpha}{2}\mathtt{u}_2(\alpha,\theta)\ ,
    \\
    \uppsi_{2,\theta}^{+}+\uppsi_{2,-\theta}^{+}
    &=\frac{1}{2}\mathrm{Re}\,\zeta\left(3,\frac{1}{2}+\frac{i\ell_\theta}{2}\right)
    +\frac{\pi\alpha\theta}{4}\mathtt{u}_2(\alpha,\theta)
    -\frac{\pi^2\alpha}{4}\mathtt{u}_3(\alpha,\theta)\ .
\end{aligned}
\end{equation}
Here $\zeta(s,z)$ denotes the Hurwitz zeta function.
In particular, at $\theta=0$ we recover the result of
\cite{Litvinov:2024riz}, $\uppsi_{2,0}^{+}=\frac{7}{4}\zeta(3)-\frac{\pi^2\alpha}{8}\mathtt{u}_3(\alpha,0)$.
\paragraph{Regular $Q$-functions.} It is convenient to combine the modified series into
\begin{equation}\label{small-lambda-M-basis}
\begin{aligned}
    M_+(\nu\mid\alpha,\theta)&=e^{iz_\theta/2}\Xi(\nu\mid\alpha,\theta)\ ,
    \\
    M_-(\nu\mid\alpha,\theta)&=\frac{1}{2}\bigl[e^{iz_\theta/2}\Sigma(\nu\mid\alpha,\theta)+e^{-iz_\theta/2}\Sigma(-\nu\mid\alpha,-\theta)\bigr]\ .
\end{aligned}
\end{equation}
By construction,
\begin{equation}\label{small-lambda-M-symmetry}
    M_\pm(-\nu\mid\alpha,-\theta)=\mp M_\pm(\nu\mid\alpha,\theta)\ .
\end{equation}
These functions have the desired symmetry, but not yet the required regularity at $\nu^*_\pm$. Since the Baxter equation is invariant under multiplication of a solution by a $2i$-periodic function of $\nu$, we seek regular linear combinations with periodic coefficients.

Introduce
\begin{equation}\label{eq:small-lambda-tau}
    \tau(\nu,\theta)=\frac{\pi}{2}\frac{\tanh\frac{\pi\nu}{2}}{1-\frac{\theta}{\pi}\tanh\frac{\pi\nu}{2}}=\frac{\pi^2}{4}x_\theta(\nu)\ ,\qquad z_\theta=4\lambda\tau\ .
\end{equation}
The variable $\tau$ is $2i$-periodic and has simple poles at $\nu^*_\pm$. Following \cite{Fateev:2009jf,Litvinov:2024riz} our perturbative ansatz is
\begin{equation}\label{Q-ansatz}
    Q_\pm(\nu\mid\alpha,\theta,\lambda)=A_\pm(\tau\mid\alpha,\theta,\lambda)M_\pm(\nu\mid\alpha,\theta)+B_\pm(\tau\mid\alpha,\theta,\lambda)z_\theta M_\mp(\nu\mid\alpha,\theta)\ ,
\end{equation}
where $A_\pm$ and $B_\pm$ are expanded as
\begin{equation}\label{AB-expansion}
\begin{aligned}
    A_\pm(\tau\mid\alpha,\theta,\lambda)&=1+\sum_{s=1}^{\infty}a_\pm^{(s)}(\tau;\alpha,\theta)\lambda^s\ ,
    \\
    B_\pm(\tau\mid\alpha,\theta,\lambda)&=-\frac{(1\pm1)\alpha}{2\pi^2}\lambda^{-1}+\sum_{s=0}^{\infty}b_\pm^{(s)}(\tau;\alpha,\theta)\lambda^s\ .
\end{aligned}
\end{equation}
The coefficients $a_\pm^{(s)}(\tau)$ and $b_\pm^{(s)}(\tau)$ are polynomials in $\tau$. At the orders computed, the pole-cancellation equations give solutions with the degree bounds
\begin{equation}\label{small-lambda-polynomial-degrees}
\begin{aligned}
    \deg a_\pm^{(s)}&\leq 2s\ ,\qquad \deg b_+^{(s)}\leq 2s+2\ , \qquad \deg b_-^{(s)}\leq 2s\ .
\end{aligned}
\end{equation}
We impose $A_\pm(0|\lambda)=1$ so that $a_\pm^{(s)}(0)=0$ for $s\geq1$.

The combined reflection $(\nu,\theta)\mapsto(-\nu,-\theta)$ sends $\tau\mapsto-\tau$ and $z_\theta\mapsto-z_\theta$. In order to preserve \eqref{FLZ-Q-symmetry}, the coefficients must therefore obey
\begin{equation}
\begin{aligned}
    A_\pm(-\tau\mid\alpha,-\theta,\lambda)&=A_\pm(\tau\mid\alpha,\theta,\lambda)\ ,
    \\
    B_\pm(-\tau\mid\alpha,-\theta,\lambda)&=B_\pm(\tau\mid\alpha,\theta,\lambda)\ .
\end{aligned}
\end{equation}
In particular, if a coefficient is independent of $\theta$, it must be even in $\tau$.

The leading $\lambda^{-1}$ term in $B_+$ is fixed by the normalization at $\lambda=0$. Indeed, using $z_\theta=4\lambda\tau$ and $x_\theta=4\tau/\pi^2$, we find
\begin{equation}\label{small-lambda-Q-zero}
\begin{aligned}
    Q_+(\nu\mid\alpha,\theta,0)&=\nu+\alpha x_\theta-\frac{\alpha}{\pi^2}\frac{z_\theta}{\lambda}=\nu\ ,
    \\
    Q_-(\nu\mid\alpha,\theta,0)&=1\ .
\end{aligned}
\end{equation}

The higher coefficients are determined order by order by requiring the absence of poles at $\nu_\pm^*$. The first coefficients are
\begin{equation}\label{small-lambda-coefficients-plus}
\resizebox{\textwidth}{!}{$
\begin{aligned}
    a_+^{(1)}(\tau)&=-2\left(\ell_\theta+\frac{2\alpha}{\pi^2-\theta^2}\mathrm{Im}\,\zeta\left(2,\frac{1}{2}+\frac{i\ell_\theta}{2}\right)+\frac{\pi\alpha^2}{\pi^2-\theta^2}\mathtt{u}_2(\alpha,\theta)\right)\tau+\frac{4\alpha}{\pi^2}\left(\mathtt{u}_0(\alpha,\theta)-2\right)\tau^2\ ,
    \\
    b_+^{(0)}(\tau)&=\frac{1+\ell_\theta^2}{4}-\frac{2\alpha}{\pi^2-\theta^2}+\frac{2\alpha^2}{(\pi^2-\theta^2)^2}\left[\mathrm{Re}\,\zeta\left(3,\frac{1}{2}+\frac{i\ell_\theta}{2}\right)-\theta\,\mathrm{Im}\,\zeta\left(2,\frac{1}{2}+\frac{i\ell_\theta}{2}\right)-\frac{\pi^2\alpha}{2}\mathtt{u}_3(\alpha,\theta)\right]-\frac{4\alpha^2}{\pi^4}\tau^2\ .
\end{aligned}
$}
\end{equation}
Similarly, for the second solution we obtain
\begin{equation}\label{small-lambda-coefficients-minus}
\begin{aligned}
    a_-^{(1)}(\tau)&=2\left(\ell_\theta+\frac{2\alpha}{\pi^2-\theta^2}\mathrm{Im}\,\zeta\left(2,\frac{1}{2}+\frac{i\ell_\theta}{2}\right)+\frac{\pi\alpha^2}{\pi^2-\theta^2}\mathtt{u}_2(\alpha,\theta)\right)\tau+\frac{8\alpha}{\pi^2}\tau^2\ ,
    \\
    b_-^{(0)}(\tau)&=-\frac{1}{4}\mathtt{u}_0(\alpha,\theta)\ .
\end{aligned}
\end{equation}
The remaining coefficients can be obtained recursively from the same pole-cancellation conditions. At $\theta=0$, our results reproduce those of \cite{Litvinov:2024riz}.
\subsection{Large-\texorpdfstring{$\lambda$}{lambda} expansion}\label{app:large-lambda-Q}
We construct the large-$\lambda$ expansion of the Baxter $Q$-functions by a direct generalization of the method developed in \cite{Fateev:2009jf,Litvinov:2024riz}. Following their construction, we start with the formal solution
\begin{equation}\label{S-ansatz}
    S_\theta(\nu)=(-\lambda)^{-\frac{i\nu}{2}}S_{0,\theta}(\nu) \sum_{k=0}^{\infty}\frac{\left(1+\frac{i}{2}(\nu+\alpha x_\theta)\right)_k\left(\frac{i}{2}(\nu+\alpha x_\theta)\right)_k}{k!}(iz_\theta)^{-k}\ ,
\end{equation}
where $x_\theta$ and $z_\theta$ are defined in \eqref{FLZ-x-z}. This series solves the TQ equation \eqref{FLZ-TQ}, provided that $S_{0,\theta}(\nu)$ satisfies
\begin{equation}\label{shift-eq-forS}
    S_{0,\theta}(\nu+2i)=\frac{2\pi^2x_\theta}{\nu+\alpha x_\theta}S_{0,\theta}(\nu)\ .
\end{equation}
As in the undeformed $\theta=0$ case, we select the solution which is analytic, of subexponential growth as $|\mathrm{Re}\,\nu|\to\infty$, and free of zeros in the strip $0\leq\mathrm{Im}\,\nu\leq2$. In the parameter region under consideration, it admits the integral representation 
\begin{equation}\label{S0-integral-representation}
\begin{aligned}
    S_{0,\theta}(\nu+i)=\exp\left[\frac{i}{4}\int_{\mathbb{R}-i0}dt\,\log\frac{4\pi}{f(t)}\left(\tanh\frac{\pi(t-\nu)}{2}-\tanh\frac{\pi t}{2}\right)\right]\ ,\qquad S_{0,\theta}(i)=1\ ,
\end{aligned}
\end{equation}
with $f(t)$ defined in \eqref{FLZ-Q-f-definition}. The contour passes below the origin, and the branch of the logarithm is fixed by continuation within the parameter region where no additional real zeros cross the contour.

Using \eqref{shift-eq-forS}, we can continue $S_{0,\theta}(\nu)$ to the lower half-plane:
\begin{equation}\label{S0-downshift}
    S_{0,\theta}(\nu-2i)=\frac{\nu-2i+\alpha x_\theta}{2\pi^2x_\theta}S_{0,\theta}(\nu)\ .
\end{equation}
In particular, $S_{0,\theta}(\nu)$ is analytic in the strip $-2\leq\operatorname{Im}\nu\leq2$, apart from a simple pole at $\nu=-2i$.

The complete meromorphic structure follows by iterating \eqref{shift-eq-forS}. To describe it, let $i\nu_j^*(\alpha,\theta)$ denote the nonzero solutions of \eqref{FLZ-Psi-roots} in the upper half-plane. For real $\alpha$ and $\theta$, the corresponding roots in the lower half-plane are $-i\nu_j^*(\alpha,-\theta)$. For generic parameters, with simple nonzero roots, we find
\begin{equation}\label{S-zeros-poles}
\begin{aligned}
    &\text{zeros of order $k$ at:}
    &&\nu=2(k+1)i\ ,
    &&k=1,2,\ldots\ ,
    \\
    &\text{zeros of order $1$ at:}
    &&\nu=-i\nu_j^*(\alpha,-\theta)-2ki\ ,
    &&k=0,1,\ldots\ ,
    \\
    &\text{poles of order $1$ at:}
    &&\nu=i\nu_j^*(\alpha,\theta)+2ki\ ,
    &&k=1,2,\ldots\ ,
    \\
    &\text{poles of order $k$ at:}
    &&\nu=-2ki\ ,
    &&k=1,2,\ldots\ .
\end{aligned}
\end{equation}
Here coincident zeros or poles are counted with their multiplicities. At $\theta=0$, the roots $\nu_j^*(\alpha,0)$ are real and \eqref{S-zeros-poles} reduces to the meromorphic structure found in \cite{Litvinov:2024riz}. The formula is understood in the stable parameter region on Fig. \ref{fig:phase-diagram-alpha-theta}, i.e. where the transcendental equation \eqref{FLZ-Psi-roots} has no additional nonzero real roots. 

Finally, the integral representation implies the reflection relation
\begin{equation}\label{S0-reflection}
    S_{0,\theta}(\nu)S_{0,-\theta}(-\nu)=\frac{\nu+\alpha x_\theta}{2\pi^2x_\theta}\ .
\end{equation}

\paragraph{Local expansions of \texorpdfstring{$S_{0,\theta}$}{S0}.} For the pole-cancellation procedure, we need the expansions of $S_{0,\theta}(\nu)$ near $\nu=0,\pm2i$ and the apparent singularities $\nu_\pm^*$ defined in \eqref{fake-poles}. Using the shift and reflection relations, it is sufficient to consider the expansions near $\nu=0$ and $\nu=\nu_+^*$:
\begin{equation}\label{S0-local-series}
\begin{aligned}
    \log S_{0,\theta}(\nu)=\sum_{k=0}^{\infty}s_k(\alpha,\theta)\nu^k\ , \qquad\log S_{0,\theta}(\nu)=\sum_{k=0}^{\infty}t_k(\alpha,\theta)(\nu-\nu_+^*)^k\ .
\end{aligned}
\end{equation}

The first even-indexed coefficients are
\begin{equation}\label{S0-even-coefficients}
\resizebox{\textwidth}{!}{$
\begin{aligned}
    s_0(\alpha,\theta)={}&-\frac{1}{2}\log\left(\frac{2\pi^2}{1+\alpha}\right)+\frac{i}{\pi}\int_0^\infty\limits dt\,\frac{1}{\sinh2t}\log\frac{\alpha+t\coth t+\frac{\theta t}{\pi}}{\alpha+t\coth t-\frac{\theta t}{\pi}}\ ,
    \\
    s_2(\alpha,\theta)={}&\frac{\pi^2}{24(1+\alpha)}-\frac{\theta^2}{16(1+\alpha)^2}+\frac{i\pi}{8}\fint_0^\infty\limits dt\,\frac{\cosh t}{\sinh^3t}\log\frac{\alpha+t\coth t+\frac{\theta t}{\pi}}{\alpha+t\coth t-\frac{\theta t}{\pi}}\ ,
    \\
    s_4(\alpha,\theta)={}&-\frac{\pi^4(7+2\alpha)}{2880(1+\alpha)^2}+\frac{\theta^2[4\pi^2(1+\alpha)-3\theta^2]}{384(1+\alpha)^4}+
    \frac{i\pi^3}{96}\fint_0^\infty\limits dt\,
    \frac{\cosh t(\sinh^2t+3)}{\sinh^5t}
    \log\frac{\alpha+t\coth t+\frac{\theta t}{\pi}}
    {\alpha+t\coth t-\frac{\theta t}{\pi}}\ .
\end{aligned}
$}
\end{equation}

For the odd-indexed coefficients, we introduce the integrals
\begin{equation}\label{S0-i-integrals}
    \mathtt{i}_{2k-1}(\alpha,\theta)\equiv\fint_{-\infty}^{\infty}\limits dt\,\frac{\sinh2t-2t+\frac{2\theta}{\pi\alpha}t^2}{t\sinh^{2k-1}t\left((\alpha-\frac{\theta t}{\pi})\sinh t+t\cosh t\right)}\ ,\qquad k=1,2,\ldots\ .
\end{equation}
They are even under $\theta\mapsto-\theta$ and reduce to the integrals of \cite{Litvinov:2024riz}:
\begin{equation}
    \mathtt{i}_{2k-1}(\alpha,-\theta)=\mathtt{i}_{2k-1}(\alpha,\theta)\ , \qquad \mathtt{i}_{2k-1}(\alpha,0)=\mathtt{i}_{2k-1}(\alpha)\ .
\end{equation}
The definition is understood for $\alpha\neq0$; at $\alpha=0$ the combinations $\alpha\mathtt{i}_{2k-1}(\alpha,\theta)$ are defined by their finite limits.

The first odd-indexed coefficients are then
\begin{equation}\label{S0-odd-coefficients}
\resizebox{\textwidth}{!}{$
\begin{aligned}
    s_1(\alpha,\theta)={}&-\frac{i}{2}\left(1+\log2\pi+\gamma_E-\frac{1}{2}\log\left(1-\frac{\theta^2}{\pi^2}\right)\right)-\frac{\theta}{4(1+\alpha)}+\frac{i\alpha}{8}\mathtt{i}_1\ ,
    \\
    s_3(\alpha,\theta)={}&\frac{i}{72}\left(2\pi^2+3\zeta(3)\right)+\frac{\pi^2(1+\alpha)\theta-\theta^3}{48(1+\alpha)^3}+\frac{i\pi^2\alpha}{96}\mathtt{i}_3\ ,
    \\
    s_5(\alpha,\theta)={}&-\frac{i}{7200}\left(14\pi^4+45\zeta(5)\right)-\frac{\pi^4(6+\alpha)\theta}{2880(1+\alpha)^3}+\frac{\pi^2\theta^3}{192(1+\alpha)^4}-\frac{\theta^5}{320(1+\alpha)^5}+\frac{i\pi^4\alpha}{1920}\left(3\mathtt{i}_5+\mathtt{i}_3\right)\ .
\end{aligned}
$}
\end{equation}
The arguments $(\alpha,\theta)$ of $\mathtt{i}_{2k-1}$ are suppressed in \eqref{S0-odd-coefficients}.

The coefficients $t_k(\alpha,\theta)$ can be obtained similarly from \eqref{S0-integral-representation}. Unlike in the undeformed case, the even-indexed coefficients do not vanish at $\theta\neq0$. The first two are
\begin{equation}\label{S0-t-even-coefficients}
\begin{aligned}
    t_0(\alpha,\theta)&=-\frac{i\theta}{2\pi^2}\int_{-\infty}^{\infty}\limits dt\,\frac{1}{\cosh t\left(\cosh t-\frac{\theta}{\pi}\sinh t\right)}\log\left(\frac{2\pi^2}{\alpha+t\coth t-\frac{\theta}{\pi}t}\right)\ ,
    \\
    t_2(\alpha,\theta)&=-\frac{i\pi}{8}\int_{-\infty}^{\infty}\limits dt\,\frac{\tanh\left(t-\frac{\pi\ell_\theta}{2}\right)}{\cosh^2\left(t-\frac{\pi\ell_\theta}{2}\right)}\log\left(\frac{2\pi^2}{\alpha+t\coth t-\frac{\theta}{\pi}t}\right)\ .
\end{aligned}
\end{equation}

For the expansion at $\nu_+^*$, we also introduce the even-indexed integrals
\begin{equation}\label{deformed-i-even-integrals}
    \mathtt i_{2k}(\alpha,\theta)\equiv\int_{-\infty}^{\infty}\limits dt\,
    \frac{\left(\sinh t-\frac{\theta}{\pi}\cosh t\right)\left(\sinh 2t-2t-\frac{2\theta}{\pi}\sinh^2t\right)}{t\left(\cosh t-\frac{\theta}{\pi}\sinh t\right)^{2k}\left(\left(\alpha-\frac{\theta}{\pi}t\right)\sinh t+t\cosh t\right)}\ , \qquad k=1,2,\ldots\ .
\end{equation}
These integrals arise by subtracting the $\alpha=0$ contribution in the integral representation of $\log S_{0,\theta}$ and integrating by parts. They are also even under $\theta\mapsto-\theta$ and reduce to the integrals of \cite{Litvinov:2024riz}
\begin{equation}
    \mathtt i_{2k}(\alpha,-\theta)=\mathtt i_{2k}(\alpha,\theta)\ ,\qquad \mathtt i_{2k}(\alpha,0)=\mathtt i_{2k}(\alpha)\ .
\end{equation}
When $|\theta|<\theta_{\rm crit}(\alpha)$, the even-indexed integrals are ordinary convergent integrals: their apparent singularity at $t=0$ is removable. They are also well-defined at $\alpha=0$.

For the odd-indexed coefficients, we find
\begin{equation}\label{S0-t-odd-coefficients}
\begin{aligned}
    t_1(\alpha,\theta)&=-\frac{i}{2}\left[\log2\pi-1-\frac{1}{2}\log\left(1-\frac{\theta^2}{\pi^2}\right)-\mathrm{Re}\,\psi\left(\frac{1}{2}+\frac{i\ell_\theta}{2}\right)+\frac{\theta\ell_\theta}{2}\right]+\frac{i\alpha}{8}\mathtt{i}_2\ ,
    \\
    t_3(\alpha,\theta)&=\frac{i\pi^2}{72}-\frac{i}{12}\mathrm{Re}\,\left[\zeta\left(2,\frac{1}{2}+\frac{i\ell_\theta}{2}\right)-\left(\frac{1}{2}+\frac{i\ell_\theta}{2}\right)\zeta\left(3,\frac{1}{2}+\frac{i\ell_\theta}{2}\right)\right]-\frac{i\pi^2\alpha}{96}\left(1-\frac{\theta^2}{\pi^2}\right)\mathtt{i}_4\ ,
    \\
    t_5(\alpha,\theta)&=-\frac{i\pi^4}{7200}+\frac{i}{80}\mathrm{Re}\,\left[\zeta\left(4,\frac{1}{2}+\frac{i\ell_\theta}{2}\right)-\left(\frac{1}{2}+\frac{i\ell_\theta}{2}\right)\zeta\left(5,\frac{1}{2}+\frac{i\ell_\theta}{2}\right)\right]+
    \\
    &+\frac{i\pi^4\alpha}{1920}\left[3\left(1-\frac{\theta^2}{\pi^2}\right)^2\mathtt{i}_6-\left(1-\frac{\theta^2}{\pi^2}\right)\mathtt{i}_4\right]\ .
\end{aligned}
\end{equation}
Here the arguments $(\alpha,\theta)$ of $\mathtt{i}_{2k}$ are suppressed. The shift relation \eqref{shift-eq-forS} and the reflection identity \eqref{S0-reflection} imply
\begin{equation}\label{S0-t-symmetry}
    t_k(\alpha,\theta)=(-1)^{k+1}t_k(\alpha,-\theta)\ .
\end{equation}
In particular, $t_{2k}(\alpha,0)=0$, while the odd-indexed coefficients at $\theta=0$ reproduce the results of \cite{Litvinov:2024riz}. Higher coefficients can be obtained systematically from \eqref{S0-integral-representation}.
\paragraph{Cancellation of the apparent poles}
The formal solution \eqref{S-ansatz} does not by itself satisfy the analyticity conditions in Section \ref{sec:FLZ-Q} imposed on the Baxter functions: its coefficients contain negative powers of $z_\theta$. It nevertheless provides a useful building block for the asymptotic solution at $\lambda\to-\infty$. Following \cite{Fateev:2009jf,Litvinov:2024riz}, we introduce the two unnormalized solutions
\begin{equation}\label{Q-large-ansatz}
\begin{aligned}
    Q_{\pm}^{(b)}(\nu|\alpha,\theta,\lambda)=&\;T_{\theta}(c^{-1}|\lambda)R_{\theta,\pm}(c|\lambda)S_\theta(\nu)\mp T_{-\theta}(-c^{-1}|\lambda)R_{-\theta,\pm}(-c|\lambda)S_{-\theta}(-\nu)\ ,
\end{aligned}
\end{equation}
where
\begin{equation}\label{large-lambda-c}
    c=i\pi\frac{1-\frac{\theta}{\pi}\tanh\frac{\pi\nu}{2}}{\tanh\frac{\pi\nu}{2}}=\frac{2i}{x_\theta}\ .
\end{equation}
We seek correction factors of the form
\begin{equation}\label{large-lambda-T-R-expansions}
\begin{aligned}
    T_\theta(c^{-1}|\lambda)=1+\sum_{k=1}^{\infty}T_\theta^{(k)}(c^{-1})\lambda^{-k}\ ,\qquad R_{\theta,\pm}(c|\lambda)=1+\sum_{k=1}^{\infty}R_{\theta,\pm}^{(k)}\big(c|\log(-\lambda)\big)\lambda^{-k}\ .
\end{aligned}
\end{equation}
The coefficients are polynomial in $c^{-1}$ and in $(c,\log(-\lambda))$, respectively. The factor $T_\theta$ cancels singularities at $\nu_\pm^*$, while $R_{\theta,\pm}$ enforces regularity at $\nu=0,\pm2i$.

Remarkably, the apparent-pole cancellation conditions are satisfied, through the orders examined, by the same function $T(y|\lambda)$ originally found in \cite{Litvinov:2024riz} for the undeformed 't Hooft model. In particular, no explicit $\theta$-dependence appears in its coefficients, suggesting that the closed-form expression remains unchanged\footnote{Here we retain the original notation from \cite{Litvinov:2024riz}; do not confuse it with \eqref{FLZ-Q-f-definition}.}:
\begin{equation}\label{large-lambda-T-closed}
    T_\theta(y|\lambda)=T(y|\lambda)=\exp\left[\alpha f\left(\frac{\alpha}{\pi^2\lambda}\right)y\right]\ ,
\end{equation}
where
\begin{equation}\label{large-lambda-f}
    f(t)=\frac{\sqrt{1-2t}-1+t(1+\log4)-2t\log(1+\sqrt{1-2t})}{t}=\sum_{n=1}^{\infty}\frac{C_n}{n\,2^n}t^n\ .
\end{equation}
Here $C_n=\frac{1}{n+1}\binom{2n}{n}$ are the Catalan numbers. In particular,
\begin{equation}\label{large-lambda-T-first}
    T(y|\lambda)=1+\frac{\alpha^2y}{2\pi^2\lambda}+\frac{1}{\lambda^2}\left(\frac{\alpha^3y}{4\pi^4}+\frac{\alpha^4y^2}{8\pi^4}\right)+\mathcal O\left(\lambda^{-3}\right)\ .
\end{equation}

Unlike $T(y|\lambda)$, we have not found a closed-form expression for $R_{\theta,\pm}(c|\lambda)$. Nevertheless, its coefficients can be determined recursively from the pole-cancellation conditions. Imposing the convenient auxiliary normalization $R_{\theta,\pm}(0|\lambda)=1$, we obtain
\begin{equation}\label{large-lambda-R-first}
\resizebox{\textwidth}{!}{$
\begin{aligned}
    R_{\theta,\pm}(c|\lambda)&=1\pm\frac{(1+\alpha)c}{4\pi^4}e^{s_0(\alpha,-\theta)-s_0(\alpha,\theta)}\lambda^{-2}\pm\frac{(1+\alpha)c}{24\pi^6}\left[6(c+q_1)e^{s_0(\alpha,-\theta)-s_0(\alpha,\theta)}\mp(1+\alpha)\right]\lambda^{-3}+\mathcal O\left(\frac{\log^2(-\lambda)}{\lambda^{4}}\right)\ ,
    \\
    q_1&=3(1+\alpha)-\frac{i\theta}{1+\alpha}-2\log(-\lambda)-2i\big(s_1(\alpha,\theta)+s_1(\alpha,-\theta)\big)\ .
\end{aligned}
$}
\end{equation}
Higher orders can be obtained recursively.
\paragraph{Normalization of the Baxter functions.} 
As in the unequal-mass problem \cite{Artemev:2025cev}, the solutions $Q^{(b)}_\pm$ constructed in \eqref{Q-large-ansatz} do not generally satisfy the normalization conditions \eqref{normalization-conditions}. The normalized Baxter functions ${Q}_\pm$ are obtained by taking appropriate linear combinations of these solutions.

Let
\begin{equation}\label{large-lambda-u-v-W}
    u_\pm=Q^{(b)}_\pm(0|\alpha,\theta,\lambda)\ ,\qquad v_\pm=\frac{Q^{(b)}_\pm(2i|\alpha,\theta,\lambda)-Q^{(b)}_\pm(-2i|\alpha,\theta,\lambda)}{4i}\ .
\end{equation}
Then
\begin{equation}\label{Q-large-final}
    \begin{pmatrix}
        Q_+(\nu|\lambda)\\
        Q_-(\nu|\lambda)
    \end{pmatrix}
    =\frac{1}{u_+v_--u_-v_+}
    \begin{pmatrix}
        -u_- & u_+\\
        v_- & -v_+
    \end{pmatrix}
    \begin{pmatrix}
        Q^{(b)}_+(\nu|\lambda)\\
        Q^{(b)}_-(\nu|\lambda)
    \end{pmatrix}\ .
\end{equation}
These expressions satisfy \eqref{normalization-conditions} by construction. Their large-$\lambda$ expansions follow directly from those of $Q^{(b)}_\pm$.
\section{Proof of log-derivative relation}\label{app:logD-logQ-proof}
Here we give a direct proof of the local $\log D$--$\log Q$ relation \eqref{FLZ-logD-logQ}. We adapt the notations and methodology of \cite{Litvinov:2026axc}, who studied FLZ integrability in some generality; however, some results need to be rederived for our case. We will work at the physics level of rigor, omitting technical details about operators, domains, etc.

The spectral problem that we study is the one considered in section 9 of \cite{Litvinov:2026axc}, with 
\begin{equation}
    g(u) = u\ ,\quad M(u)\equiv M_\theta(u)=\coth\frac{\pi u}{2}-\frac{\theta}{\pi}\ ,\quad h(u)=i\sqrt{\frac{\pi}{2}}\frac{1}{\sinh\frac{\pi u}{2}}\ , \quad c=\frac{2\alpha}{\pi}\ .
\end{equation}
The integral operators have the same form as in the $\theta=0$ case, with the $\theta$-dependence entering through $f$:
\begin{equation}
    (\hat{K}F)(u)=\int_{-\infty}^{\infty}\limits\frac{dv}{f(v)}\frac{u-v}{\sinh\frac{\pi}{2}(u-v)} F(v)\ , \qquad (\hat{S}F)(u)=\fint_{-\infty}^{\infty}\limits\frac{dv}{f(v)}\frac{1}{\sinh\frac{\pi}{2}(u-v)} F(v)\ .
\end{equation}
One can alternatively write $\hat{K} = [\hat{u}, \hat{S}]$, where $\hat{u}$ is an operator of multiplication by $u$. 

The statement we want to prove is the following: let $\mathbf{Q}_\pm$ be the $Q$-functions normalized by 
\begin{equation}\label{Qbold-norm}
    \mathbf{Q}_+(\nu^*_\pm)=\nu^*_\pm\ ,\qquad \mathbf{Q}_-(\nu^*_\pm)=1\ ,
\end{equation}
then the local relation between spectral determinants and Baxter $Q$-functions holds \eqref{FLZ-logD-logQ}
\begin{equation*}
    \partial_\lambda\log D(\lambda)+\mathcal B(\alpha,\theta)=\frac{2}{\kappa_\theta}\left[\mathbf{Q}_+'(\nu^*_+)-\nu^*_-\mathbf{Q}_-'(\nu^*_+)-\frac{i\alpha}{\pi^2\lambda}\Big(\mathbf{Q}_-'(\nu^*_+)-\mathbf{Q}_-'(\nu^*_-)\Big)\right]\ ,
\end{equation*}
where $\mathcal B(\alpha,\theta)$ is defined in \eqref{FLZ-local-constant}.

Using \eqref{FLZ-Q-inhomogeneous}, first define the functions
\begin{equation}
    \varepsilon_{\pm}=\frac{1}{M_\theta(u)} e_{\pm}=\frac{1}{\sqrt{\kappa_\theta}}\frac{1}{\cosh\frac{\pi(u-\ell_\theta)}{2}} \cdot 
    \begin{cases}
        u\ , &+ \\
        1\ , &-
    \end{cases}\ ,
    \qquad \varepsilon_q = (u-\ell_\theta)\varepsilon_- = \varepsilon_+-\ell_\theta \varepsilon_-\ .
\end{equation}
We will also denote by $\hat{M}^{-1}$ operator of multiplication by $1/M$. Both $\varepsilon_{\pm}^{-1}$ vanish at points $\nu^*_\pm = \pm i + \ell_\theta$; for the first derivative we have
\begin{equation}
    (\varepsilon_-^{-1})' (\nu^*_\pm)=\pm\frac{i\pi}{2}\sqrt{\kappa_\theta}\ . 
\end{equation}
By analytic continuation to $\nu^*_\pm$, during which no poles are crossed, one can express
\begin{equation}\label{KFscpr}
    \begin{aligned}
        (\hat{K}F)(\nu^*_\pm)&=\int_{-\infty}^{\infty}\limits\frac{dv}{f(v)} \frac{\nu^*_\pm-v}{\sinh\frac{\pi}{2}(\nu^*_\pm-v)}F(v)=\int_{-\infty}^{\infty}\limits\frac{dv}{f(v)} \frac{\pm i+\ell_\theta-v}{\sinh\frac{\pi}{2}(\ell_\theta-v\pm i)}F(v)=\\
        &=\int_{-\infty}^{\infty}\limits\frac{dv}{f(v)}\frac{\pm i+\ell_\theta-v}{\pm i\cosh\frac{\pi}{2}(\ell_\theta-v)}F(v)=\sqrt{\kappa_\theta}\Big(\prd{\varepsilon_-}{F}\pm i\prd{\varepsilon_q}{F}\Big)\ .
    \end{aligned}
\end{equation}
The scalar product $\prd{\,}{\,}$ is the one of $L^2(\mathbb{R},du/f(u))$. As in \cite{Litvinov:2026axc} one can prove the following identities
\begin{equation}
    [\hat{M}^{-1},\hat{S}]=\ket{\varepsilon_-}\bra{\varepsilon_-}\ ,\quad[\hat{M}^{-1},\hat{K}]=\ket{\varepsilon_q}\bra{\varepsilon_-}-\ket{\varepsilon_-}\bra{\varepsilon_q}\ ,\quad[\hat{M},\hat{K}]=-\big(\ket{e_+}\bra{e_-}-\ket{e_-}\bra{e_+}\big)
\end{equation}
and also
\begin{equation}
    \hat{S}\hat{f}\varepsilon_-=2\varepsilon_q\ ,\quad\hat{S}\hat{f} \varepsilon_q=\hat{K}\hat{f} \varepsilon_--2\varepsilon_-\ ,\quad \hat{K}\hat{f}\hat{M}^{-1}\hat{S}-\hat{S}\hat{f}\hat{M}^{-1}\hat{K}=2\big(\ket{\varepsilon_-}\bra{\varepsilon_-}+\ket{\varepsilon_q}\bra{\varepsilon_q}\big)\ .
\end{equation}
Using \eqref{KFscpr} for the eigenstates $\Phi_n$ that solve the spectral problem $\frac{\pi\lambda_n}{2}\hat{K}\Phi_n=\Phi_n$, we find that $\Phi_n(\nu^*_\pm)=\frac{\pi\lambda_n}{2} \sqrt{\kappa_\theta} (a_n\pm ib_n)$, with $a$ and $b$ giving overlap of eigenfunctions with $\varepsilon_-$ and $\varepsilon_q$.

Using the identities above and the fact that $\hat{S}$ is antisymmetric, $\hat{S}^T = -\hat{S}$, one can derive the ``normalization factors'' 
\begin{equation}
\begin{aligned}
    \mathcal{N}_n&\equiv\bra{\Phi_n}\hat{K}\ket{\Phi_n}=\frac{2}{\pi \lambda_n}\prd{\Phi_n}{\Phi_n}=2\bra{\Phi_n}\hat{u}\hat{S}\ket{\Phi_n}=2\bra{\Phi_n} (\hat{f}\hat{M}^{-1}-c\hat{M}^{-1})\hat{S}\ket{\Phi_n}=\\
    &=-c\bra{\Phi_n}[\hat{M}^{-1},\hat{S}]\ket{\Phi_n}+\frac{\pi\lambda_n}{2}\bra{\Phi_n}\hat{K}\hat{f}\hat{M}^{-1}\hat{S}-\hat{S} \hat{f}\hat{M}^{-1}\hat{K}\ket{\Phi_n}=\\
    &=-ca_n^2+\pi\lambda_n(a_n^2 + b_n^2)=-\frac{2}{\pi}\left(\alpha a_n^2-\frac{\pi^2\lambda_n}{2}(a_n^2+b_n^2)\right)\ .
\end{aligned}
\end{equation}
Consider now $\mathbf{\Psi}_\pm=\hat{M}(1-\frac{\pi\lambda}{2}\hat{K})^{-1}\,\varepsilon_{\pm}$. First,  they obey
\begin{equation}
\resizebox{\textwidth}{!}{$
\begin{aligned}
    \left(1-\frac{\pi\lambda}{2}\hat{K}\right)\mathbf{\Psi}_\pm=\hat{M} \varepsilon_{\pm}+\frac{\pi\lambda}{2}[\hat{M},\hat{K}]\left(1-\frac{\pi \lambda}{2}\hat{K}\right)^{-1}\,\varepsilon_{\pm}=e_{\pm}-\frac{\pi\lambda}{2}(\ket{e_+}\bra{e_-}-\ket{e_-}\bra{e_+})\left(1-\frac{\pi\lambda}{2}\hat{K}\right)^{-1}\,\varepsilon_{\pm}\ ,
\end{aligned}$}
\end{equation}
i.e. after acting with $(1-\frac{\pi\lambda}{2}\hat{K})$ the result is a linear combination of $e_-$ and $e_+$. It means that the corresponding $Q$-functions $\mathbf{Q}_\pm=\sinh\frac{\pi u}{2} \mathbf{\Psi}_\pm$ can be decomposed in the basis of solutions of TQ equations, studied in the main text and Appendix \ref{app:Baxter-Q}. Second, we can write
\begin{equation}
    \mathbf{Q}_\pm(u)=\frac{\varepsilon_{\pm}}{\varepsilon_-}(u)+\frac{\pi\lambda}{2\varepsilon_-}\frac{\hat{K}}{1-\frac{\pi\lambda}{2}\hat{K}}\varepsilon_{\pm}\ .
\end{equation}
At the points $\nu^*_\pm$ the second term vanishes, while the first one reduces to $1$ or $u$. That means $\mathbf{Q}$ obey normalization conditions \eqref{Qbold-norm}. Finally, one can easily compute derivatives of bold $Q$-functions at the special points; they read
\begin{equation}
\begin{cases}
    \mathbf{Q}_-'(\nu^*_\pm)=\frac{\pi^2\kappa_\theta\lambda}{4}\left(\pm i\bra{\varepsilon_-}(1-\frac{\pi\lambda}{2}\hat{K})^{-1}\ket{\varepsilon_-}-\bra{\varepsilon_q}(1-\frac{\pi \lambda}{2}\hat{K})^{-1}\ket{\varepsilon_-}\right)\ , \\
    \mathbf{Q}_+'(\nu^*_\pm)=1+\frac{\pi^2\kappa_\theta\lambda}{4}\left(\pm i\bra{\varepsilon_-}(1-\frac{\pi\lambda}{2}\hat{K})^{-1}\ket{\varepsilon_+}-\bra{\varepsilon_q}(1-\frac{\pi\lambda}{2}\hat{K})^{-1}\ket{\varepsilon_+}\right)\ .
\end{cases}
\end{equation}
If we compute the RHS of \eqref{FLZ-logD-logQ}, we are left with
\begin{equation}\label{RHS-theta-FLZ}
    \mathcal F(\lambda)\equiv\frac{2}{\kappa_\theta}+\left(\alpha-\frac{\pi^2\lambda}{2}\right)\bra{\varepsilon_-}(1-\tfrac{\pi\lambda}{2}\hat{K})^{-1}\ket{\varepsilon_-}-\frac{\pi^2\lambda}{2}\bra{\varepsilon_q}(1-\tfrac{\pi\lambda}{2}\hat{K})^{-1}\ket{\varepsilon_q}\ .
\end{equation}
But now if we expand the functions $\varepsilon_{q}, \varepsilon_-$ in complete basis $\Phi_n$ we can express these in terms of coefficients $a_n, b_n$:
\begin{align}
    &\bra{\varepsilon_-}(1-\tfrac{\pi\lambda}{2}\hat{K})^{-1}\ket{\varepsilon_-}=\sum\limits_n\frac{a_n^2}{\prd{\Phi_n}{\Phi_n}}\frac{1}{1-\frac{\lambda}{\lambda_n}}=\sum\limits_n\frac{a_n^2}{\frac{\pi\lambda_n}{2}\mathcal{N}_n}\frac{1}{1-\frac{\lambda}{\lambda_n}}\ , \\
    &\bra{\varepsilon_q}(1-\tfrac{\pi\lambda}{2}\hat{K})^{-1}\ket{\varepsilon_q}=\sum\limits_n\frac{b_n^2}{\frac{\pi\lambda_n}{2}\mathcal{N}_n}\frac{1}{1-\frac{\lambda}{\lambda_n}}\ .
\end{align}
Substituting the normalization factor into the spectral expansion gives
\begin{equation}
    \mathcal F(\lambda)=\frac{2}{\kappa_\theta}-\sum_{n=0}^{\infty}\frac{1}{\lambda_n-\lambda}\frac{\alpha a_n^2-\frac{\pi^2\lambda}{2}(a_n^2+b_n^2)}{\alpha a_n^2-\frac{\pi^2\lambda_n}{2}(a_n^2+b_n^2)}\ .
\end{equation}
Each pole at $\lambda=\lambda_n$ has residue $+1$. To determine the remaining contribution, we subtract the value at $\lambda=0$ before summing. The $\lambda$-independent part of each summand cancels, yielding
\begin{equation}
    \mathcal F(\lambda)-\mathcal F(0)=-\sum_{n=0}^{\infty}\left(\frac{1}{\lambda_n-\lambda}-\frac{1}{\lambda_n}\right)=\partial_\lambda\log D(\lambda)-\partial_\lambda\log D(\lambda)\Big|_{\lambda=0}\ .
\end{equation}
Since $\lambda_n\sim\kappa_\theta n/2$, the subtracted series
converges locally uniformly away from the spectrum.

To determine the remaining constant, we evaluate both expressions at $\lambda=0$. In the operator representation of $\mathcal F(\lambda)$ above, the resolvent reduces to the identity. Using $\varepsilon_-=e_-/M_\theta$ and the scalar-product measure $d\nu/f(\nu)$, the change of variables $s=\pi\nu/2$ identifies the remaining norm with the integral $\mathtt j_2$ defined in \eqref{j-int-def}. Thus,
\begin{equation}
    \mathcal F(0)=\frac{2}{\kappa_\theta}+\alpha\braket{\varepsilon_-|\varepsilon_-}=\frac{2}{\kappa_\theta}+\frac{4\alpha}{\pi^2}\mathtt j_2(\alpha,\theta)\ .
\end{equation}

For the spectral determinant, we use the zero-$\lambda$ solutions \eqref{FLZ-Q-zero}, $Q_+(\nu|0)=\nu$, and $Q_-(\nu|0)=1$, for which $Q_-\partial_\nu Q_+-Q_+\partial_\nu Q_-=1$. Substituting them into the integral relation \eqref{FLZ-DQ-integral} gives
\begin{equation}
    \partial_\lambda\log D(\lambda)\Big|_{\lambda=0}=\mathcal C_\theta-\int_{-\infty}^{\infty}\limits d\nu\,\left[\frac{1}{f(\nu)}-\frac{1}{\nu M_\theta(\nu)}\right]=\mathcal C_\theta+\frac{\alpha}{\kappa_\theta}\mathtt u_1(\alpha,\theta)\ .
\end{equation}
In the last step, we used $f(\nu)=2\alpha/\pi+\nu M_\theta(\nu)$ and expressed the convergent subtracted integral through $\mathtt u_1$ using \eqref{deformed-u-integrals}. Consequently, $\mathcal F(0)-\partial_\lambda\log D(\lambda)|_{\lambda=0}$ is precisely $\mathcal B(\alpha,\theta)$ in \eqref{FLZ-local-constant}. Together with the subtracted spectral identity above, this proves \eqref{FLZ-logD-logQ} with the normalization \eqref{FLZ-spectral-determinant}.
\section{'t Hooft-like equation in adjoint QCD\texorpdfstring{$_2$}{}} \label{app:adjoint} 

In this appendix, we clarify the relation of the equation we study to two-dimensional adjoint QCD at large $N$. The relevant background is a fundamental flux tube between external fundamental and antifundamental charges at spatial infinity, corresponding to a non-Abelian $\vartheta$-vacuum \cite{Witten:1978ka}. The Hamiltonian for excitations of this flux tube, generating ordinary time translations (not the lightcone one), was derived in \cite{Dubovsky:2018dlk}. We use the conventions of that paper for the Yang--Mills coupling $g_{\rm adj}$ and fermion mass $m$, denoting $\frac{g_{\rm adj}^2 N}{4} = f_0$. $\ket{k_1, \dots, k_n}$ are single-trace multi-fermion states defined in \cite{Dubovsky:2018dlk}; $u_k$ are basis solutions of the two-dimensional Majorana equation
\begin{equation}
    u_k = e^{-i\pi/4} 
    \begin{pmatrix}
    \sqrt{\frac{\omega_k+k}{2\omega_k}}\\
    i\sqrt{\frac{\omega_k-k}{2\omega_k}}
    \end{pmatrix}\ ,
\end{equation}
with $\omega_k = \sqrt{k^2 + m^2}$. The Hamiltonian then can be presented as follows
\begin{equation*}
    H_{\rm WS}=H_0+H_0^{\rm ren}+\left(H_2^{+2}+H_2^{-2}\right)+H_2^0+\left(H_4^{+2}+H_4^{-2}\right)+H_4^0\ , 
\end{equation*}
where
\begin{equation}\label{0ren}
    \big(H_0+H_0^{\rm ren}\big)\ket{k_1,\dots,k_n}=\sum\limits_{i=1}^n\left(\omega_{k_i}-\frac{4f_0}{\pi}\frac{1}{2\omega_{k_i}}\right)\ket{k_1,\dots,k_n}\ ;
\end{equation}
\begin{equation}\label{2+2}
    H_2^{+2}\ket{k_1,\dots,k_n}=f_0\int_{-\infty}^{\infty}\limits d k\,\frac{m}{2\omega_k^2}\left(\ket{k_1,\dots, k_n,k,-k}+\ket{k,-k,k_1,\dots,k_n}\right)\ ,\qquad H_2^{-2}=H_2^{+2 \dagger}\ ;
\end{equation}
\begin{equation}\label{20}
    H_2^0\ket{k_1,\dots,k_n}=if_0\int\limits_{-\infty}^{\infty}  d q\,\left(\delta'(k_1-q) \ket{q, k_2,\dots, k_n}-\delta'(k_n-q) \ket{k_1,\dots,k_{n-1},q} \right)\ ;
\end{equation}
\begin{equation}\label{4+2}
\resizebox{\textwidth}{!}{$
\begin{aligned}
    H_4^{+2}\ket{k_1,\dots,k_n}=\frac{f_0}{\pi}\sum\limits_{m=1}^n\int\limits_{-\infty}^{\infty}dp_1\fint\limits_{-\infty}^{\infty}\frac{dl}{l^2}(u^\dagger_{k_m-l}u_{k_m})(u^\dagger_{p_1}u^*_{l-p_1})\Big(\ket{k_1,\dots,p_1,l-p_1,k_m-l\dots}-
    \\
    -\ket{k_1,\dots,k_m-l,p_1,l-p_1\dots}\Big)\ ;
\end{aligned}
$}
\end{equation}
\begin{align}
    \resizebox{\width}{!}{$\displaystyle H_4^0\ket{k_1,\dots,k_n}$}
    &\resizebox{0.95\width}{!}{$\displaystyle {}=\frac{f_0}{\pi}\sum\limits_{i=1}^{n-1}\frac{1}{(k_i+k_{i+1})^2}\int\limits_{-\infty}^{\infty}dp\,(u^\dagger_pu^*_{k_i+k_{i+1}-p})(u^T_{k_{i+1}}u_{k_i})\ket{k_1,\dots,p,k_i+k_{i+1}-p,\dots}
    $}
    \label{401}
    \\
    &\resizebox{\width}{!}{$\displaystyle{}-\frac{f_0}{\pi}\sum\limits_{j=1}^{n-1}\fint\limits_{-\infty}^{\infty}\frac{dl}{l^2}\,(u^\dagger_{k_j-l}u_{k_j})(u^\dagger_{k_{j+1}+l}u_{k_{j+1}})\ket{k_1,\dots,k_j-l,k_{j+1}+l,\dots}\ .
    $}
    \label{402}
\end{align}
Note that in \cite{Dubovsky:2018dlk}, $H_0^{\rm ren}$ (the shift, proportional to $f_0$) was omitted.

We will now show that rewriting this equation for two-particle states in the ``infinite momentum frame'' (IMF) brings us to \eqref{tHooft-with-tHeta-gamma} with $\theta=\pi$ and $\gamma=1$. An analogous procedure was performed in \cite{Fonseca:2006au} for Ising Field Theory. For the equation written in the ``center of mass'' frame, we do not expect to find Lorentz-invariant answers after truncating to sector with fixed particle number because of multiparticle corrections. However, in IMF limit, contributions with changing particle number that spoil Lorentz invariance are expected to die out. An ansatz for the two-particle Hamiltonian eigenstate is
\begin{equation*}
    \ket{\psi}=\int_{-\infty}^{\infty}\limits  d p\, \psi(p)\ket{\tfrac{P}{2}-p,\tfrac{P}{2}+p}\ .
\end{equation*}
We parametrize $2p/P = u$ and take a limit $P \to \infty$, looking for eigenstates of the Hamiltonian with energy $E = P + \frac{\Delta^2}{2P}$. The physical meaning of $\Delta^2$ is the square of the total 2-momentum of two particles (or the square of energy in the COM frame). The ``kinetic energy'' operator $(H_0+H_0^{\rm ren}-E)$ acts on this state as ($m_{\rm{ren}}^2 = m^2 - \frac{4f_0}{\pi}$)
\begin{equation*}
\resizebox{\textwidth}{!}{$
\begin{aligned}
    \int\limits_{-\infty}^{\infty} d p\left[\frac{P}{2}(|1-u|+|1+u|-2)+\frac{m_{\rm{ren}}^2}{P}\left(\frac{1}{|1-u|}+\frac{1}{|1+u|}\right)-\frac{\Delta^2}{2P}+\mathcal{O}\left(\frac{1}{P^3}\right)\right]\psi(p)\ket{\tfrac{P}{2}-p,\tfrac{P}{2}+p}\ .
\end{aligned}
$}
\end{equation*}
 We will now consider particle-number-conserving contributions in the interaction Hamiltonian and show that they are of order $1/P$. This means that for consistency in the region $|u|>1$, the wavefunction $\phi(u) \equiv \lim \limits_{P\to \infty} \psi(\frac{Pu}{2})$ should be zero, since the kinetic energy operator is of order $P$ when $|u|>1$. 

Acting with \eqref{20} on the state $\ket{\psi}$ gives 
\begin{equation}
\begin{aligned}
    H_2^0\ket{\psi}={}&if_0\int\limits_{-\infty}^{\infty} d q \int\limits_{-\infty}^{\infty} d p\, \psi(p)\left(\delta'(-p-q)\ket{\tfrac{P}{2}+q,\tfrac{P}{2}+p}-\delta'(p-q)\ket{\tfrac{P}{2}-p,\tfrac{P}{2}+q}\right)= 
    \\
    ={}&if_0\int\limits_{-\infty}^{\infty} d q\,\psi'(q)\ket{\tfrac{P}{2}-q,\tfrac{P}{2}+q};\, \psi'(q)=\frac{d\phi(u)}{du}\frac{2}{P}\ .
\end{aligned}
\end{equation}
So, in the equation for the wavefunction it contributes $\frac{1}{P} 2if_0 \phi'(u)$. 
For \eqref{401} and \eqref{402} we need expressions for spinor bilinears at large positive momenta; up to corrections of order $m/P$ they are as follows
\begin{equation*}
\begin{cases}
    u_p^T u_q = -i\, \Theta (p \cdot q)\ , \\
    u^\dagger_p u_q^* = i\, \Theta (p \cdot q)\ , \\
    u^\dagger_p u_q = \Theta (p \cdot q)\ . \\
\end{cases}
\end{equation*}
where $\Theta$ is the Heaviside theta-function. Now, acting with \eqref{401} and replacing $\Theta(P^2/4-l^2) =\Theta(1-|v|),\,l \equiv Pv/2$, we obtain
\begin{equation}
    \frac{f_0}{\pi}\frac{1}{P^2}\int\limits_{-\infty}^{\infty} d l \left(\int\limits_{-\infty}^{\infty} d p\,\psi(p)\Theta(1-|u|) \right)\Theta(1-|v|)\ket{\tfrac{P}{2}-l,\tfrac{P}{2}+l}\,,
\end{equation}
which contributes a projector term $\frac{1}{P} \frac{f_0}{2\pi} \int \limits_{-1}^1 du\,\phi(u)$ to the equation for wavefunction.

Finally, \eqref{402} acts as
\begin{align}
    &-\frac{f_0}{\pi}\fint_{-\infty}^{\infty}\limits\frac{ d l}{l^2}\int_{-\infty}^{\infty}\limits d p\,\psi(p)\Theta(1- |u+v|)\ket{\tfrac{P}{2}-(p+l),\tfrac{P}{2}+(p+l)}=\{p+l=q\equiv\tfrac{Pw}{2}\}=\\
    &=-\frac{f_0}{\pi}\frac{2}{P}\int_{-\infty}^{\infty}\limits d q\,\Theta(1-|w|)\fint\limits_{-1}^1du\frac{\phi(u)}{(w-u)^2}\ket{\tfrac{P}{2}-q,\tfrac{P}{2}+q}
\end{align}
and it contributes
$-\frac{1}{P}\frac{2f_0}{\pi}\fint\limits_{-1}^1du\,\frac{\phi(u)}{(w-u)^2} $. 
Collecting $1/P$ terms, we get the 't Hooft-like equation 
\begin{equation}
    \left(\frac{m_{\rm{ren}}^2}{1-u^2} - \frac{\Delta^2}{4} + i f_0 \frac{\pd}{\pd u} \right)\phi(u) = \frac{f_0}{\pi} \fint \limits_{-1}^1  d w\,\phi(w) \left( \frac{1}{(w-u)^2} - \frac{1}{4} \right)
\end{equation}
that coincides with \eqref{tHooft-with-tHeta-gamma} with $\theta = \pi$ and $\gamma=1$, after some relabeling of parameters. Namely, changing the variable to $x=\frac{1+u}{2}$ and dividing by $\frac{f_0}{2\pi}$, we obtain
\begin{equation}
\begin{aligned}
    2\pi^2\lambda\phi(x)=\frac{\alpha_{\rm adj}}{x(1-x)}&\phi(x)+i\pi\phi'(x)-\fint_0^1\limits dy\,\frac{\phi(y)}{(y-x)^2}+\int_0^1\limits dy\,\phi(y)\ ,\\
    &\alpha_{\rm adj}=\frac{\pi m_{\rm ren}^2}{2f_0}\ ,\qquad \lambda=\frac{\Delta^2}{4\pi f_0}\ .
\end{aligned}
\end{equation}
However, note that the parton-number-changing contributions can not be omitted and this equation is not exact. First, matrix elements of $H_4^{+2}$ between $n$ and $n+2$ parton states are also of order $1/P$. Without the flux tube similar terms also appear in the adjoint QCD$_2$ lightcone Hamiltonian studied in  \cite{Dalley:1992yy,Bhanot:1993xp}. Second, matrix elements of the external field correction $H_2^{+2}$ are damped in $1/P$, because it requires creating partons with opposite momenta; but they nevertheless can affect the physics of the problem through boundary effects at small lightcone momentum, similarly to $\theta$-renormalization \cite{Burkardt:1997bw} discussed in Appendix \ref{app:dynamicalU1}. 

The equation is a meaningful approximation for large adjoint quark masses $m^2/f_0 \gg 1$, but it fails to be applicable when $m^2/f_0 \sim 1$. A particularly interesting point in the strong coupling regime is $m^2 = \frac{g_{\rm adj}^2 N}{2\pi}$, or $\alpha_{\rm adj} = -1$. Adjoint QCD$_2$ exhibits an accidental supersymmetry at this value of the coupling \cite{Kutasov:1993gq, Popov:2022vud, Klebanov:2025mbu}. It was argued in \cite{Dubovsky:2018dlk} that this supersymmetry is broken in the presence of a fundamental flux tube, which would lead to the emergence of a massless goldstino. It would be interesting to develop an analytic description of the theory near this point.
\section{Special notations}\label{app:notation}
In this appendix we collect definitions of special functions, used in the main text, to make it easier to follow the text.
\begingroup
\noindent
For $|\theta|<\pi$ and $\alpha>\alpha_{\rm crit}(\theta)$ we write
\begin{equation*}
    M_\theta(\nu)=\coth \frac{\pi \nu}{2}-\frac{\theta}{\pi}\ ,\qquad f(\nu) = \frac{2\alpha}{\pi}+\nu M_{\theta}(\nu)\ ,\qquad \kappa_\theta=1-\frac{\theta^2}{\pi^2}\ .
\end{equation*}
Large- and small-$\lambda$ expansions of $Q$-functions at generic point are expressed in terms of the following symbols:
\vspace{8pt}

\noindent
\begin{tabular*}{\linewidth}{@{}l@{\hspace{1.35em}}l@{\extracolsep{\fill}}c@{\extracolsep{0pt}\hspace{1.25em}}c@{\hspace{1.25em}}c@{}}
\noalign{\hrule height .8pt\vskip 3pt}
\makebox[6em][l]{\textbf{Symbol}} & \textbf{Definition}  & \textbf{Defined in} \\
\noalign{\vskip 3pt\hrule height .45pt\vskip 8pt}
    $\uppsi_{\alpha,\theta}(\nu+i)$ & $\psi(\tfrac{1}{2})-\frac{1}{2}\int_{\mathbb R-i0}\frac{d\nu'\,M_\theta(\nu')}{f(\nu')}\left[\tanh\frac{\pi(\nu'-\nu)}{2}-\tanh\frac{\pi\nu'}{2}\right]$ & \eqref{psi-alpha-integral-representation}
    \\
    $\log S_{0,\theta}(\nu+i)$ & $\frac{i}{4}\int_{\mathbb R-i0}\!d\nu'\,\log\frac{4\pi}{f(\nu')}\left[\tanh\frac{\pi(\nu'-\nu)}2-\tanh\frac{\pi \nu'}2\right]$ & \eqref{S0-integral-representation}
    \\
    $\uppsi_{k,\theta}^{\pm}$ & Taylor coefficients of $\uppsi_{\alpha,\theta}$ & \eqref{psi-local-expansion} & \\
    $s_k, t_k$ & Taylor coefficients of $\log S_{0,\theta}$ & \eqref{S0-local-series} & 
    \\
\noalign{\vskip 10pt\hrule height .3pt\vskip 10pt}
\end{tabular*}
\par\vspace{4pt}

\noindent These can be alternatively expressed in terms of integrals
\vspace{8pt}

\noindent
\begin{tabular*}{\linewidth}{@{}l@{\hspace{1.35em}}l@{\extracolsep{\fill}}c@{\extracolsep{0pt}\hspace{0.65em}}c@{\hspace{0.65em}}c@{}}
\noalign{\hrule height .8pt\vskip 3pt}
\makebox[6em][l]{\textbf{Symbol}} & \textbf{Definition} & \textbf{Parity in $\theta$} & \textbf{Defined in} & \textbf{Used in}\\
\noalign{\vskip 3pt\hrule height .45pt\vskip 8pt}
    $\mathtt j_n(\alpha,\theta)$ & $\displaystyle\left(\frac{\pi}{2}\right)^n \fint_{\mathbb R}\frac{d\nu}{\sinh^2 \frac{\pi \nu}{2} M_\theta(\nu)^n f(\nu)}$ & $(-1)^n$ & \eqref{j-int-def} & \eqref{spectral-sums-answer}
    \\
    \noalign{\vskip 10pt\hrule height .3pt\vskip 10pt}
    $\mathtt u_0(\alpha,\theta)$ & $\displaystyle\left(\frac{\theta}{\pi}\right)^2 \int_{\mathbb R}\frac{2\nu\,d\nu}{\sinh(\pi \nu)\,f(\nu) f(-\nu)}$ & Even & \eqref{deformed-u-zero} & \eqref{psi-u-relations}
    \\
    \noalign{\vskip 12pt}
    $\mathtt u_{2k-1}(\alpha,\theta)$ & $\frac{2\displaystyle\kappa_\theta^k}{\pi}\int_{\mathbb R}\frac{d\nu}{\nu \sinh^{2k-2}\frac{\pi \nu}{2} M_\theta(\nu)^{2k-1} f(\nu)}$ & Even & \eqref{deformed-u-integrals} & \eqref{psi-u-relations}
    \\
    \noalign{\vskip 12pt} 
    $\mathtt u_{2k}(\alpha,\theta)$ & $\frac{2\displaystyle\kappa_\theta^k}{\pi}\fint_{\mathbb R}\frac{d\nu}{\nu \sinh^{2k}\frac{\pi \nu}{2} M_\theta(\nu)^{2k} f(\nu)}$ & Odd & \eqref{deformed-u-integrals} & \eqref{psi-u-relations}
    \\
   \noalign{\vskip 10pt\hrule height .3pt\vskip 10pt}
   $\alpha\mathtt i_{2k-1}(\alpha,\theta)$ & $\displaystyle\fint_{\mathbb R}d\nu\,\frac{\frac{2\alpha}{\pi}(\sinh \pi\nu-\pi \nu)+\theta \nu^2}{\nu\,\sinh^{2k}\frac{\pi \nu}{2}\,f(\nu)}$ & Even & \eqref{S0-i-integrals} & \eqref{S0-odd-coefficients}
   \\
    \noalign{\vskip 12pt}
    $\mathtt i_{2k}(\alpha,\theta)$ & $\displaystyle \frac{4}{\pi}\int_{\mathbb R}d\nu\, \frac{(\kappa_\theta - \frac{\theta}{\pi}M_\theta(\nu))(\sinh^2 \frac{\pi \nu}{2} M_\theta(\nu) - \frac{\pi \nu}{2})}{\nu \sinh^{2k}\frac{\pi \nu}{2} M_\theta(\nu)^{2k} f(\nu)}$ & Even & \eqref{deformed-i-even-integrals} & \eqref{S0-t-odd-coefficients}
    \\
\noalign{\vskip 8pt\hrule height .8pt}
\end{tabular*}
\par\vspace{8pt}
\noindent
Finally, in special limits (critical regime and $\theta \to \pi$) the following symbols appear:
\vspace{8pt}

\noindent
\begin{tabular*}{\linewidth}{@{}l@{\hspace{1.35em}}l@{\extracolsep{\fill}}c@{\extracolsep{0pt}\hspace{1.25em}}c@{}}
\noalign{\hrule height .8pt\vskip 3pt}
\makebox[6em][l]{\textbf{Symbol}} & \textbf{Definition} & \textbf{Defined in} & \textbf{Used in}\\
    \noalign{\vskip 6pt}
    $I_b(t)$ & $\displaystyle\frac{\pi}{2 \sinh^2 t\,M_{\theta_{\rm crit}}(\frac{2t}{\pi})^2 f_{\theta_{\rm crit}}(\frac{2t}{\pi})}$ & \eqref{nearcritical-j2-integrand} & \eqref{nearcritical-J2}
    \\
    \noalign{\vskip 12pt}
    $J_2(b)$ & $\displaystyle\int_0^\infty\limits dt\,\left[I_b(\pi b+t)+I_b(\pi b-t)-\frac{\sinh^4\pi b}{2b^2(\pi b\coth\pi b-1)t^2}\right]$ & \eqref{nearcritical-J2} & \eqref{nearcritical-A}
    \\
    \noalign{\vskip 6pt}
    $\mathtt f_n(\alpha)$ & $(-1)^n\displaystyle\int_0^\infty d\nu\Big[\frac{\sinh^{2n-2}\frac{\pi\nu}2\,M_\pi(\nu)^n}{f_\pi(-\nu)}+\frac{(\pi\nu/2\alpha)^n}{\sinh^2\frac{\pi\nu}2\,f_\pi(\nu)}\Big]$ & \eqref{eq:Fn} & \eqref{sp-sums-sing-theta-pi}\\
\noalign{\vskip 8pt\hrule height .8pt}
\end{tabular*}
\par
\endgroup
\bibliographystyle{utphys}
\bibliography{refs.bib}
\end{document}